\documentclass[12pt,a4paper]{article}
\usepackage[utf8]{inputenc}
\usepackage[margin=1in]{geometry}
\usepackage{amsmath,amssymb,amsthm,mathtools,bm}
\usepackage[authoryear,round,sort]{natbib}
\usepackage{setspace}
\usepackage{booktabs}
\usepackage{needspace}
\usepackage{graphicx}
\usepackage{float}
\usepackage[hypcap=false]{caption}
\usepackage{xcolor}
\usepackage[hidelinks]{hyperref}
\hypersetup{pdftitle={Functional Minimax Adaptation for Robust Augmentation of Randomized Trials with External Controls},pdfauthor={Zixuan Yao and Guosheng Yin}}
\newcommand{\Hh}{\mathcal H}
\newcommand{\Gg}{\mathcal G}
\newcommand{\Ff}{\mathcal F}
\newcommand{\Ss}{\mathcal S}
\newcommand{\PG}{P_{\mathcal G}}
\newcommand{\QG}{Q_{\mathcal G}}
\newcommand{\ip}[2]{\langle #1,#2\rangle_{\mathcal H}}
\newcommand{\nH}[1]{\lVert #1\rVert_{\mathcal H}}

\newcommand{\EP}{E_{P_X}}
\newcommand{\EQ}{E_{Q_X}}
\newcommand{\Pn}{\mathbb P_n}
\newcommand{\Qm}{\mathbb Q_m}
\newcommand{\R}{\mathbb R}
\newcommand{\bff}{\mathbf f}
\newcommand{\bfh}{\mathbf h}
\newcommand{\bfz}{\mathbf z}

\newcommand{\bfeps}{\bm\varepsilon}
\newcommand{\bfphi}{\bm\phi}
\newcommand{\bfgamma}{\bm\gamma}
\newcommand{\bfeta}{\bm\eta}
\newcommand{\RCT}{\mathrm{RCT}}
\newcommand{\FM}{\mathrm{FM}}
\DeclareMathOperator{\Var}{Var}
\DeclareMathOperator{\Cov}{Cov}
\DeclareMathOperator{\spanop}{span}
\DeclareMathOperator{\expit}{expit}
\DeclareMathOperator{\logit}{logit}
\DeclareMathOperator{\KL}{KL}

\DeclareMathOperator*{\argmin}{arg\,min}

\newtheoremstyle{original}{\topsep}{\topsep}{\itshape}{}{\bfseries}{.}{.5em}{}
\theoremstyle{original}
\newtheorem{theorem}{Theorem}
\newtheorem{proposition}{Proposition}

\newtheorem{lemma}{Lemma}
\theoremstyle{definition}
\newtheorem{assumption}{Assumption}
\theoremstyle{original}
\newcommand{\dto}{\xrightarrow{d}}
\newcommand{\pto}{\xrightarrow{p}}
\newcommand{\op}{\mathrm{op}}
\title{\bfseries{Functional Minimax Adaptation for Robust
Augmentation of Randomized Trials
with External Controls}}
\author{Zixuan Yao and Guosheng Yin\\
Department of Statistics and Actuarial Science\\
The University of Hong Kong}
\date{}
\begin{document}
\maketitle

\begin{abstract}
External controls can improve the precision of treatment-effect estimation in randomized clinical trials but may introduce bias when conditional control-outcome means differ between sources. Existing approaches often estimate these differences under low-complexity structural assumptions. However, when source differences are of the same order as sampling noise, their functional form may be difficult to estimate reliably while still affecting first-order estimation risk. Building on the theory of oracle-relative adaptation and adaptive estimation of linear functionals, we propose a novel functional adaptive minimax estimator that exploits informative covariate-weighted discrepancy measurements without estimating the entire discrepancy function. Our model allows a structural discrepancy in a specified finite-dimensional space together with possibly infinite-dimensional local misspecification. We use calibration to remove the structural component from the discrepancy measurements and construct a borrowing correction that minimizes worst-case mean squared error relative to classwise minimax oracles. The estimator adapts jointly to the unknown magnitude and functional structure of the residual discrepancy over a specified family of reproducing kernel Hilbert spaces. To address the computational intractability of the infinite-dimensional Gaussian decision problem, we develop joint minimax-gradient measurement selection, which constructs nested finite-dimensional measurement spaces from the gradients of nonlinear oracle and adaptive minimax decisions to approximate the full problem. Implementation combines cross-fitted calibrated discrepancy scores with a finite Gaussian-sieve approximation. Simulations demonstrate improvements over several existing external-control borrowing methods under structured local discrepancies whose functional forms cannot be consistently recovered.

\end{abstract}

\newpage

\section{Introduction}\label{sec:intro}
Data fusion combines information from distinct sources to improve inference for a parameter in a target population. Semiparametric theory characterizes the efficiency gains available under structural assumptions linking the source distributions \citep{Li2023Efficient}. An important application is the augmentation of randomized controlled trials (RCTs) with external controls from historical trials, disease registries, or routine clinical records \citep{Pocock1976Combination,Viele2014Use}. External controls may improve the precision of average treatment effect (ATE) estimation in the trial population, when the randomized control arm has limited size. Under conditional mean agreement, external controls can improve efficiency even when covariate distributions and outcome variances differ between sources \citep{Li2023Improving,Valancius2024Causal}. However, this restriction is not guaranteed in practice, because differences in eligibility criteria, clinical practice, and outcome measurement can persist after adjustment for recorded covariates \citep{Nuno2025External}. Borrowing external controls may therefore reduce sampling variance at the cost of introducing bias, and this trade-off is central to causal effect estimation.

Uncertainty about comparability motivates borrowing rules that adjust for the observed source differences. Much of the literature proceeds by estimating a discrepancy function or a distribution-shift model and using the fitted structure to modify a pooled or augmented estimator \citep{VanDerLaan2026Adaptive,Yang2025Data,Shan2026Beyond,Liu2026Leveraging,Kallus2018Removing}. A parsimonious model can support substantial borrowing when discrepancies are non-negligible but simple. Greater flexibility can accommodate more complicated differences, but the estimated correction is then subject to additional statistical uncertainty. The difficulty of borrowing is therefore determined jointly by discrepancy shape, magnitude, and measurement precision. This is particularly important for weak source differences, which may be small in absolute terms yet large enough to affect the leading-order risk of treatment effect estimation.

To study this regime, we consider departures from a structural discrepancy model on the scale of the trial's sampling uncertainty. At this scale, the squared bias introduced by borrowing can be of the same order as sampling uncertainty and thus affect the first-order risk of treatment effect estimation \citep{Bonhomme2022Minimizing,Armstrong2021Sensitivity}. The data provide only noisy information about the rescaled residual discrepancy function, which generally cannot be consistently estimated. However, correcting the treatment effect estimator requires only a weighted linear functional of this discrepancy, instead of the entire function. Covariate-weighted contrasts between trial and external control outcomes provide noisy measurements of such functionals. While one contrast measures the functional determining borrowing bias directly, restrictions on the discrepancy class can make additional contrasts informative. For example, smoothness can relate discrepancies across covariate regions with different measurement precision, allowing contrasts whose sampling noise is uncorrelated with that of the trial estimator to provide additional information about the borrowing bias. This motivates constructing the borrowing correction from multiple noisy functional measurements without estimating the entire discrepancy function.

We propose a functional adaptive minimax estimator under a model that allows both structural discrepancy and local misspecification. We use calibration to remove the structural component from the discrepancy measurements without estimating it. The covariance between the calibrated measurements and the trial estimator determines the potential variance reduction from external-control borrowing. Since unrestricted discrepancies preclude uniform improvement over trial-only estimation, we specify a family of functional uncertainty classes that impose plausible smoothness and regularity restrictions, such as reproducing kernel Hilbert space (RKHS) balls, with unknown radius and class index. Following \citet{Armstrong2025Misspecification}, we construct a borrowing correction that minimizes the worst-case mean squared error (MSE) ratio relative to the minimax risk of an oracle that knows these class parameters but not the discrepancy function itself. This criterion, known as adaptation regret, quantifies the cost of not knowing the class parameters. Building on minimax estimation of linear functionals \citep{Donoho1994Statistical} and adaptation across parameter spaces \citep{Cai2005Adaptive}, our approach exploits the geometry of these uncertainty classes to identify additional discrepancy measurements that are informative about borrowing bias.

We study the proposed borrowing correction through a Gaussian experiment derived from the joint local asymptotic distribution of the trial estimator and calibrated discrepancy measurements. Extending the minimax adaptation framework of \citet{Armstrong2025Misspecification} to functional discrepancies leads to an infinite-dimensional Gaussian process of noisy discrepancy measurements, making direct computation of the oracle and adaptive minimax decisions generally intractable. We therefore develop joint minimax-gradient measurement selection, which uses finite-prior representations of nonlinear minimax decisions to construct nested finite-dimensional measurement spaces without direct optimization over measurement subspaces. For implementation, we construct cross-fitted calibrated discrepancy scores \citep{Chernozhukov2018DML} and approximate the borrowing correction using a finite Gaussian sieve with analytically evaluated risks. We establish that joint minimax-gradient selection preserves the finite-game oracle risks and adaptation regret with minimal measurement spaces, and that the corresponding risks and regret converge to their full-process counterparts. We further characterize conditions under which additional functional measurements improve adaptation over scalar borrowing and reduce MSE relative to efficient trial-only estimation. Finally, we prove consistency under discrepancy-family misspecification and first-order equivalence to trial-only estimation under fixed discrepancies outside the structural class with nonzero limiting measurement projections.

\section{Related Work}\label{sec:related}
\noindent\textbf{Data fusion.}\quad Semiparametric data fusion theory
characterizes efficiency gains under assumptions linking source distributions
\citep{Li2023Efficient,Li2023Improving,Valancius2024Causal}.
\citet{Yang2020Combining} improve estimation efficiency by exploiting
differences between error-prone estimators that share the same probability limit
across data sources. When source comparability is uncertain, frequentist
approaches regulate the extent of borrowing through test-then-pool and elastic pretesting
procedures \citep{Okada2024Decoupling,Yang2023Elastic} or shrinkage estimators
\citep{Rosenman2023Shrinkage,Rosenman2023DoubleShrinkage}. Bayesian dynamic
borrowing uses robust meta-analytic predictive priors
\citep{Schmidli2014Robust}, mixture priors \citep{Hartley2025Multivariate},
commensurate and power priors \citep{Hobbs2011Hierarchical}, or a power
likelihood \citep{Lin2025Combining} to downweight external data when sources
disagree. A complementary class of bias-correction methods adjusts for
systematic source differences using low-complexity bias or confounding-function
models \citep{Yang2025Data,Kallus2018Removing} or partial regression
\citep{Liu2026Leveraging}. Data-adaptive borrowing includes bias correction via
Adaptive-TMLE \citep{VanDerLaan2026Adaptive}, distribution-shift adjustment with
shrinkage \citep{Shan2026Beyond}, and selective borrowing based on estimated
bias or influence \citep{Gao2025Improving,Yang2025Adaptive}. Despite these developments, local departures
from a working discrepancy model may be
difficult to detect or estimate reliably,
yet still affect first-order risk of ATE estimation under borrowing.
Our approach extends robust, data-adaptive borrowing by
calibrating away structural source differences without estimating them and
exploiting functional minimax adaptation to control risk under the remaining local discrepancies.

\noindent\textbf{Minimax adaptation.}\quad Local misspecification theory studies
departures on the scale of sampling uncertainty, providing minimax adjustments
\citep{Bonhomme2022Minimizing} and robust inference under approximate moment
conditions \citep{Armstrong2021Sensitivity}.
\citet{Armstrong2025Misspecification} study adaptation to an unknown
misspecification bound by comparing the risk of an adaptive estimator with that
of an oracle that knows the bound. \citet{Chen2025Minimax} study minimax rates
and adaptation to unknown confounding bias when combining experimental and
observational data. For linear functionals, minimax theory establishes that
estimation risk and the cost of adaptation depend on the geometry of the
parameter spaces \citep{Donoho1994Statistical,Cai2005Adaptive,Cai2004Minimax}.
Our setting poses a distinct problem of borrowing external information under
nonzero structural source differences and uncertain local misspecification. We
formulate this as a novel functional minimax adaptation problem, integrating
oracle-relative risk comparisons with the geometry of functional uncertainty
classes to study decisions based on multiple noisy discrepancy measurements. We
further develop a decision-sufficient dimension reduction approach to
approximate the infinite-dimensional Gaussian adaptation problem through
finite-dimensional minimax decisions.

\section{Data, Estimand, and Model}\label{sec:model}

\subsection{Data and target population}

We observe a randomized trial
$(X_i,T_i,Y_i)_{i=1}^n$ and an independent
sample of external controls
$(X_b^E,Y_b^E)_{b=1}^m$, with observations
independent and identically distributed
within each source. Here $X$ denotes
pretreatment covariates, $T\in\{0,1\}$
is the randomized treatment assignment,
and $Y$ is the observed outcome. Both
sources record the same endpoint.
For pooled-data notation, let $S=0$
indicate trial membership and $S=1$
indicate external membership. We set
$T=0$ for external observations by convention.
Write $\kappa_n=m/n$ and assume
$\kappa_n\to\kappa\in(0,\infty)$.

Let $P_X$ and $Q_X$ denote the trial and external-control covariate distributions, with corresponding
expectations $\EP$ and $\EQ$.
For $t=0,1$, define the trial conditional
means $\mu_t(x)=E(Y\mid X=x,T=t,S=0)$
and variances
$\sigma_t^2(x)=\Var(Y\mid X=x,T=t,S=0)$.
For external controls, define
$\mu_E(x)=E(Y^E\mid X^E=x)$ and
$\sigma_E^2(x)=\Var(Y^E\mid X^E=x)$.
The trial treatment probability is
$e(x)=\Pr(T=1\mid X=x,S=0)$,
which is usually known by design in RCTs.
Let $\Pn$ and $\Qm$ denote empirical
averages over the trial and external
samples, respectively. We use boldface for
finite-dimensional vectors and matrices. The subscript $n$
indexes the sample size or the local sequence of population
laws introduced in Section~\ref{sec:localmodel}

\subsection{Causal identification}
\label{sec:identification}

For trial participants, let $Y(t)$ denote
the potential outcome under assignment
$t\in\{0,1\}$. Our estimand is the
average treatment effect in the
trial population,
$\tau=E\{Y(1)-Y(0)\}$.
We impose the following assumptions
on the randomized trial \citep{Valancius2024Causal}.

\begin{assumption}[Consistency]\label{ass:consistency}
Treatment assignments have well-defined versions,
there is no interference between participants,
and $Y=TY(1)+(1-T)Y(0)$ almost surely.
The potential outcomes are integrable.
\end{assumption}

\begin{assumption}[Trial randomization and positivity]
\label{ass:randomization}
Within the trial, treatment assignment satisfies
\(
T\perp\!\!\!\perp\{Y(0),Y(1)\}\mid X.
\)
The assignment probability
$e(x)=\Pr(T=1\mid X=x)$ is known,
and $e_-\leq e(X)\leq1-e_-$ almost surely
for some $e_->0$.
\end{assumption}

Under Assumptions~\ref{ass:consistency}--\ref{ass:randomization}, the trial ATE
is identified as
\[
\tau=E\{Y(1)-Y(0)\}
=\EP\{\mu_1(X)-\mu_0(X)\}.
\]
This identification uses only the trial data, and does not require source exchangeability or
conditional outcome-mean agreement,
$\mu_E(x)=\mu_0(x)$, as commonly assumed
in external-control borrowing
\citep{Li2023Improving,Valancius2024Causal}.
Instead, we seek to improve the precision
of trial ATE estimation while allowing
systematic differences between sources
under the structural discrepancy model
introduced in Section~\ref{sec:localmodel}.

For the borrowing construction, we additionally require covariate overlap, which allows external
observations to be reweighted to the trial
covariate distribution.
\begin{assumption}[Source overlap]\label{ass:overlap}
The laws $P_X$ and $Q_X$ are mutually
absolutely continuous. Their density ratio
$q(x)=(dQ_X/dP_X)(x)$ satisfies
$q_-\leq q(X)\leq q_+$ almost surely
for constants $0<q_-\leq q_+<\infty$.
\end{assumption}

\subsection{Structural discrepancy and local misspecification}
\label{sec:localmodel}

Our goal is robust external-control borrowing:
to improve precision while limiting bias when
trial and external controls are not fully
comparable. Existing discrepancy-regression approaches
estimate systematic differences between
trial and external-control outcomes to
adjust external borrowing
\citep{VanDerLaan2026Adaptive,Yang2025Data,Liu2026Leveraging,Shan2026Beyond}.
However, local departures from a fitted
discrepancy model may be difficult to
estimate reliably while still affecting
the first-order risk of borrowing.
We therefore distinguish
systematic source differences from local
model misspecification.

Consider local sequences
with fixed covariate distributions and
trial randomization mechanism. Along these
sequences, the trial ATE remains the
estimand,
$\tau_n=\EP\{\mu_{1,n}(X)-\mu_{0,n}(X)\}$,
while the external--trial control
discrepancy is
$\Delta_n(x)=\mu_{E,n}(x)-\mu_{0,n}(x)$.

\begin{assumption}[Structural discrepancy]
\label{ass:structural}
Let $\Gg\subseteq L^2(P_X)$ be a known linear space of fixed
dimension $k$. For fixed $g\in\Gg$ and $f\in L^2(P_X)$,
\begin{equation}\label{eq:model}
\mu_{E,n}(x)-\mu_{0,n}(x)
=g(x)+n^{-1/2}f(x)+r_n(x)
\end{equation}
for $P_X$-almost every $x$, where
$\|r_n\|_{L^2(P_X)}=o(n^{-1/2})$.
\end{assumption}

The structural component $g$ may be
nonzero and need not be small. For example, $\Gg$ may be
the space of constants or the span of specified covariate functions.
The function $f$ characterizes local misspecification of the structural model.
At the $n^{-1/2}$ scale, this misspecification
can introduce borrowing bias of the same
order as sampling uncertainty
\citep{Bonhomme2022Minimizing,Armstrong2021Sensitivity,Armstrong2025Misspecification}.

We use two complementary strategies for
robust external-control borrowing.
First, we use calibration to remove the
contribution of $g\in\Gg$ from the discrepancy
measurements without estimating $g$.
Second, we use functional uncertainty classes
to characterize plausible local discrepancy
$f$ and adapt the borrowing correction to
unknown discrepancy magnitude and class
specification while controlling worst-case risk.

This protection may nevertheless come at a cost in
precision, since calibration excludes
measurement directions associated with
$\Gg$. Under a correctly specified
finite-dimensional structural model,
efficient regression adjustment may
achieve the same information bound.
Our primary motivation is therefore
robustness: calibration avoids estimating
a potentially complex $g$, while adaptive
minimax borrowing accounts for local discrepancy $f$ without assuming that
the structural model holds exactly.

\section{Proposed Methods}\label{sec:methods}
We construct weighted discrepancy measurements, calibrate them against the fixed structural difference, and use their joint Gaussian limit with the trial estimator to choose a functional minimax borrowing correction.

\subsection{Discrepancy measurements and precision}
\label{sec:geometry}

For a fixed covariate-dependent contrast weight
function $a$, define the population discrepancy
$D_n(a)=\EP\{a(X)\Delta_n(X)\}$.
To estimate this quantity, we use the same
fitted trial-control regression in both sources:
\begin{equation}\label{eq:contrast}
\widehat D_n(a;\widehat\mu_0)=\frac1m\sum_{b=1}^m\frac{a(X_b^E)\{Y_b^E-\widehat\mu_0(X_b^E)\}}{q(X_b^E)}-\frac1n\sum_{i=1}^n\frac{(1-T_i)a(X_i)\{Y_i-\widehat\mu_0(X_i)\}}{1-e(X_i)}.
\end{equation}
The factor $1/q$ reweights external observations
to the trial covariate distribution, while
$1/\{1-e(X)\}$ accounts for randomized
control assignment. For fixed $a$ and the
true $q$, conditioning on independent training
data $\mathcal T$ gives
$E\{\widehat D_n(a;\widehat\mu_0)\mid\mathcal T\}
=D_n(a)$, since the common fitted regression
cancels in expectation (Appendix~\ref{app:discrepancy-mean}).
Section~\ref{sec:calibration} constructs the
calibrated discrepancy measurements using
estimated density ratios and empirical
calibration weights, and Proposition~\ref{prop:nuisance}
establishes their asymptotic validity.

To characterize measurement precision,
Appendix~\ref{app:measurement-variance} shows that the
limiting variance of the centered outcome-noise
component of $\sqrt n\,\widehat D_n(a;\mu_{0,n})$
is $\EP\{a(X)^2d(X)\}$, where
\begin{equation}\label{eq:d}
d(x)=\frac{\sigma_0^2(x)}{1-e(x)}+\frac{\sigma_E^2(x)}{\kappa q(x)}.
\end{equation}
The two terms represent trial- and
external-control outcome noise, respectively,
with the latter accounting for the relative
sample size and density ratio. 

To characterize the discrepancy signal and its noise
covariance through a common inner product on discrepancy
functions, we parameterize the contrast weight as $a=u/d$,
where we refer to $u$ as the measurement direction. Since any admissible $a$ can be written as $u/d$, this parameterization does not restrict the measurements. Define the separable Hilbert space $\Hh=L^2(P_X,d^{-1})$
with the weighted inner product
$\ip{u}{w}=\EP\{u(X)w(X)/d(X)\}$.
Under Assumption~\ref{ass:calibration}, $d$ is bounded
above and away from zero, so the $\Hh$ and $L^2(P_X)$
norms are equivalent.

For theoretical analysis, we define the oracle
root-$n$ scaled discrepancy measurement (or score)
using the true nuisance functions:
\begin{equation}\label{eq:Zn}
Z_n(u)=\sqrt n\,\widehat D_n(u/d;\mu_{0,n}).
\end{equation}
Its mean is
$E\{Z_n(u)\}=\sqrt n\,\ip{u}{\Delta_n}$,
and the centered outcome-noise components
of $Z_n(u)$ and $Z_n(w)$ have limiting
covariance $\ip{u}{w}$, as derived in
Appendix~\ref{app:noise}. Thus, the
inner product describes both the measured
discrepancy and its noise covariance.

\subsection{Empirical calibration}\label{sec:calibration}

Under \eqref{eq:model}, the mean of
\eqref{eq:Zn} is
$\sqrt n\,\ip{u}{g}+\ip{u}{f}+o(1)$.
Since $g$ is fixed, its contribution can
dominate the local discrepancy signal.
To remove this contribution, let $\PG$
denote the orthogonal projection onto
$\Gg$ in $\Hh$, and define $\QG=I-\PG$.
For each candidate measurement direction
$v_j$, the projected direction
$\widetilde u_j=\QG v_j$ is orthogonal
to every $g\in\Gg$, leaving the limiting
mean $\ip{\widetilde u_j}{f}$.
However, population orthogonality
does not eliminate sampling fluctuations
from $g$. We therefore use empirical
calibration to remove its contribution
from the observed scores.

Let $\bfphi(x)=(\phi_1(x),\ldots,\phi_k(x))^\top$ collect a
basis of $\Gg$.
Conditional on independent training data,
treat the candidate directions $v_j$ and
fitted nuisance functions as fixed.
To approximate the weighted projection
using external evaluation covariates, define
$\widehat\omega_b
=1/\{\widehat q(X_b^E)\widehat d(X_b^E)\}$
and $\bfphi_b=\bfphi(X_b^E)$.
For each $v_j$, we estimate its projection
coefficients by weighted least squares:
\[
\widehat{\bfgamma}_j
=\arg\min_{\bfgamma\in\R^k}
\frac1m\sum_{b=1}^m\widehat\omega_b
\{v_j(X_b^E)-\bfphi_b^\top\bfgamma\}^2.
\]
When the empirical Gram matrix is nonsingular,
the solution is
\begin{equation}\label{eq:calibration}
\begin{aligned}
\widehat{\mathbf M}
&=\frac1m\sum_{b=1}^m
  \widehat\omega_b\bfphi_b\bfphi_b^\top,\\
\widehat{\bfgamma}_j
&=\widehat{\mathbf M}^{-1}
  \left\{\frac1m\sum_{b=1}^m
  \widehat\omega_b\bfphi_bv_j(X_b^E)\right\},\\
\widehat a_j(x)
&=\frac{v_j(x)-\bfphi(x)^\top
  \widehat{\bfgamma}_j}{\widehat d(x)}.
\end{aligned}
\end{equation}

The normal equations imply
the exact empirical balance condition
\begin{equation}\label{eq:balance}
\Qm\!\left\{
\frac{\widehat a_j(X^E)\bfphi(X^E)}
{\widehat q(X^E)}
\right\}=\mathbf0.
\end{equation}
For $g(x)=\mathbf t^\top\bfphi(x)\in\Gg$, it follows that
\[
\sqrt n\,\Qm\!\left(\frac{\widehat a_jg}{\widehat q}\right)
=\sqrt n\,\mathbf t^\top
  \Qm\!\left(\frac{\widehat a_j\bfphi}{\widehat q}\right)=0.
\]

Let $\widehat D_n(a;\widehat\mu_0,\widehat q)$
denote \eqref{eq:contrast} with $q$
replaced by $\widehat q$. The calibrated
discrepancy scores are
\begin{equation}\label{eq:calibrated-score}
\widehat Z_n(v_j)
=\sqrt n\,\widehat D_n(\widehat a_j;
\widehat\mu_0,\widehat q).
\end{equation}
Theorem~\ref{thm:score} gives their joint limit with the trial
estimator, and Proposition~\ref{prop:nuisance} covers fitted nuisance
functions and candidate directions.

The calibrated score also admits an equivalent
pooled-data representation. Let $S=1$ indicate
external-source membership and set $T=0$
for external observations. In the pooled
sample, the probability of trial membership
is $\alpha(x)=\{1+\kappa q(x)\}^{-1}$,
so $\Pr(T=1\mid X=x)=e(x)\alpha(x)$.
Among pooled controls, the probability of
external membership is
$p(x)=\kappa q(x)/\{1-e(x)+\kappa q(x)\}$.
Define the variance weight
$D_{\mathrm{pool}}(x)
=p(x)\sigma_0^2(x)+\{1-p(x)\}\sigma_E^2(x)$.
Using the evaluation-fold sample ratio
$\kappa_n=m/n$ consistently in the fitted
quantities, the calibrated score can be
expressed as
\begin{equation}\label{eq:pooled-score}
\widehat Z_n(v_j)=\frac1{\sqrt n}\sum_{i:T_i=0}\frac{\widehat d(X_i)\widehat a_j(X_i)\{S_i-\widehat p(X_i)\}\{Y_i-\widehat\mu_0(X_i)\}}{\widehat D_{\mathrm{pool}}(X_i)}.
\end{equation}
The equivalence with
\eqref{eq:calibrated-score} is established in
Appendix~\ref{app:pooled}.

\subsection{Gaussian borrowing experiment}\label{sec:gaussian}

To connect the calibrated discrepancy measurements
to treatment-effect estimation, consider the trial-only 
efficient influence function (EIF) \citep{Hahn1998Role},
\begin{equation}\label{eq:if}
\varphi_{\RCT}=\mu_1(X)-\mu_0(X)-\tau+\frac{T\{Y-\mu_1(X)\}}{e(X)}-\frac{(1-T)\{Y-\mu_0(X)\}}{1-e(X)}.
\end{equation}
Let $\widehat\tau_{\RCT}$ denote the cross-fitted
augmented inverse probability weighted (AIPW)
estimator, with asymptotic variance
$V=E(\varphi_{\RCT}^2)$. The trial-only estimator
and the two-source discrepancy measurements
contain sampling errors from the same trial-control
observations. Subtracting a suitably weighted
discrepancy measurement can therefore cancel part
of this shared noise and reduce variance.
Appendix~\ref{app:trial-covariance} shows that their
asymptotic covariance for a contrast weight $a$
is $\EP\{a(X)h(X)\}$, where
$h(x)=\sigma_0^2(x)/\{1-e(x)\}$.
Under the parameterization $a=u/d$, this
covariance becomes $\ip{h}{u}$.

We introduce $h_{\Gg}=\QG h$,
$H_{\Gg}=\nH{h_{\Gg}}^2$, and
$v_{\Gg}=V-H_{\Gg}$. Assume
$V-\nH{h}^2>0$, so that $v_{\Gg}>0$.
If $H_{\Gg}=0$, the calibrated measurements
have no covariance with the trial-estimator
noise, and we use trial-only estimation. For $H_{\Gg}>0$, structural calibration gives
the limiting measurement mean $\ip{f}{u}$,
while Appendix~\ref{app:noise} establishes
the measurement-noise covariance $\ip{u}{w}$
and its covariance $\ip{h_{\Gg}}{u}$ with
the trial estimator, for $u,w\in\Gg^\perp$. 

To analyze estimation of the trial ATE on the
root-$n$ scale, consider the local sequence
$\tau_n=\tau+\theta/\sqrt n$, where $\tau$
is a reference value and $\theta\in\R$
is the local parameter. Typically, we consider a fixed trial ATE with $\theta=0$, but a nonzero value is also allowed for generality. Estimating $\theta$
in the Gaussian experiment corresponds to
estimating the true trial ATE $\tau_n$
in the original problem.
Let $Z_{\Gg}(u)$ denote the limiting calibrated
discrepancy measurement under \eqref{eq:model}, and let $U$ denote the limit of
$\sqrt n(\widehat\tau_{\RCT}-\tau)$.
Their joint distribution is represented
by the infinite-dimensional Gaussian experiment,
\begin{equation}\label{eq:gaussian}
\begin{aligned}
Z_{\Gg}(u)&=\ip{f}{u}+W(u),\qquad u\in\Gg^\perp,\\
U&=\theta+W(h_{\Gg})+\sqrt{v_{\Gg}}\,\xi,
\end{aligned}
\end{equation}
where $W$ is a centered Gaussian process with
$\Cov\{W(u),W(w)\}=\ip{u}{w}$, and
$\xi\sim N(0,1)$ is independent of $W$.
Theorem~\ref{thm:score} establishes the
corresponding joint Gaussian limit for any
admissible fixed collection of measurements.

Under the exact structural model, $f=0$,
subtracting $Z_{\Gg}(u)$ introduces no bias.
For any $u\in\Gg^\perp$, its variance is
\[
\begin{aligned}
\Var\{U-Z_{\Gg}(u)\}
=V-2\ip{h_{\Gg}}{u}+\nH{u}^2=v_{\Gg}+\nH{u-h_{\Gg}}^2.
\end{aligned}
\]
Thus $h_{\Gg}$ is the variance-minimizing
calibrated direction, reducing variance
from $V$ to $v_{\Gg}$. In the special case
of conditional mean agreement with $\Gg=\{0\}$, we have
$h_{\Gg}=h$, and the resulting borrowing adjustment with
contrast weight $h/d$ recovers the efficient influence
function of \cite{Li2023Improving}, as established in
Appendix~\ref{app:efficient-borrowing}. 

Under local misspecification, however, we should account for borrowing bias. When $f\ne0$,
subtracting this measurement instead gives 
\begin{equation}\label{eq:noise-removal}
U-Z_{\Gg}(h_{\Gg})=\theta-\ip{h_{\Gg}}{f}+\sqrt{v_{\Gg}}\,\xi.
\end{equation}
This removes the
shared sampling noise but introduces the
unknown bias $-\ip{h_{\Gg}}{f}$ in estimating $\theta$. Robust external-control borrowing therefore reduces to estimating the linear functional $\beta(f)=\ip{h_{\Gg}}{f}$ from the discrepancy process $Z_{\Gg}$.  We later refer to $h_{\Gg}$ as the
borrowing-bias direction because it defines the
linear functional determining borrowing bias.

\subsection{Discrepancy functional classes}
\label{sec:residual-classes}

Without restrictions on the local discrepancy $f$,
borrowing cannot uniformly improve worst-case risk
over trial-only estimation. We therefore consider
structured uncertainty classes, as in minimax
estimation of linear functionals
\citep{Donoho1994Statistical,Cai2005Adaptive}:
\[
\Ff_{\rho,s}=\rho C_s^{1/2}B_{\Hh},
\]
where $B_{\Hh}$ is the closed unit ball of
$\Hh$ and each $C_s:\Hh\to\Hh$ is a bounded,
self-adjoint, positive linear operator. The radius $\rho\geq0$ controls the
magnitude of residual discrepancy, while $s\in\Ss$
indexes alternative restrictions on its functional
variation. Both parameters are unknown. The family
is specified in advance, with $\Ss$ finite or
compact and $s\mapsto C_s$ continuous in operator
norm when $\Ss$ is compact.

One motivation is that local differences between
trial and external-control outcome regressions
may vary smoothly with covariates. RKHS restrictions
provide a flexible nonparametric way to express
such regularity and have been used to control
worst-case bias in causal estimation
\citep{Kallus2020Generalized,Hirshberg2021Augmented}.
For an RKHS $\mathcal K_s$ with kernel $k_s$
and continuous inclusion
$\iota_s:\mathcal K_s\to\Hh$, take
$C_s=\iota_s\iota_s^*$. Then
$\Ff_{\rho,s}=\rho\iota_s(B_{\mathcal K_s})$,
where $B_{\mathcal K_s}$ is its closed unit ball
\citep{VanDerVaart2008Reproducing}, and
\[
(C_su)(x)=\int k_s(x,x')\frac{u(x')}{d(x')}\,dP_X(x').
\]
The RKHS classes impose regularity restrictions on
the local discrepancy. For example,
Mat\'ern kernels allow different smoothness
and length-scale specifications, representing
alternative assumptions about how $f$ varies
with covariates. Other positive-operator classes can express different forms of local uncertainty, and Appendix~\ref{app:binary} gives a binary-outcome example.

Since the calibrated measurements depend on
$\QG f$, the relevant uncertainty class is the
projected image
$\QG\Ff_{\rho,s}=\{\QG f:f\in\Ff_{\rho,s}\}$. We denote $C_s^{\Gg}:\Gg^\perp\to\Gg^\perp$
by $C_s^{\Gg}u=\QG C_su$ for
$u\in\Gg^\perp$. Equivalently,
$C_s^{\Gg}=\left.\QG C_s\QG\right|_{\Gg^\perp}$,
where the restriction notation indicates that
the operator acts on $\Gg^\perp$. The projected class satisfies
\begin{equation}\label{eq:image}
\QG\Ff_{\rho,s}=\rho(C_s^{\Gg})^{1/2}B_{\Gg^\perp},
\end{equation}
as shown in the proof of Lemma~\ref{prop:configuration-consistency}.

\subsection{Functional adaptive minimax estimation}
\label{sec:adaptation}

In the infinite-dimensional Gaussian experiment \eqref{eq:gaussian}, the bias introduced by calibrated borrowing is determined by $\beta(f)=\ip{h_{\Gg}}{f}$. We estimate this functional using a decision $\delta(Z_{\Gg})$ and form the estimator $\widehat\theta_\delta=U-Z_{\Gg}(h_{\Gg})+\delta(Z_{\Gg})$. By \eqref{eq:noise-removal}, the MSE is
\begin{equation}\label{eq:functional-risk}
R_f(\delta)=v_{\Gg}+E_f\{\delta(Z_{\Gg})-\beta(f)\}^2,
\end{equation}
where $E_f$ denotes expectation in the Gaussian experiment under discrepancy $f$. The risk depends on $f$ but not on $\theta$. Setting $\delta=0$ gives full borrowing under the working assumption $f=0$, with risk $v_{\Gg}+\beta(f)^2$. Setting $\delta(Z_{\Gg})=Z_{\Gg}(h_{\Gg})$ cancels the borrowing adjustment and recovers trial-only estimation with risk $V$. Note that both the law of $Z_{\Gg}$ and the bias $\beta(f)$ depend on $f$ only through $\QG f$, so $R_f(\delta)=R_{\QG f}(\delta)$.

Since the local discrepancy $f$ is unknown and cannot generally be consistently estimated, we seek a decision that controls worst-case MSE over the functional uncertainty class $\Ff_{\rho,s}$. If $(\rho,s)$ were known, the natural benchmark would be the classwise minimax risk. In practice, however, both parameters are unknown, and minimizing worst-case MSE over unrestricted radii would favor trial-only estimation. We therefore seek a single decision that minimizes its worst-case risk relative to the classwise oracle benchmarks. Following \citet{Armstrong2025Misspecification}, we define
\begin{equation}\label{eq:oracle}
\begin{aligned}
r_{\rho,s}
&=\inf_\delta\sup_{f\in\Ff_{\rho,s}}R_f(\delta),\\
A
&=\inf_\delta\sup_{\rho\geq0,\ s\in\Ss}
\sup_{f\in\Ff_{\rho,s}}
\frac{R_f(\delta)}{r_{\rho,s}}.
\end{aligned}
\end{equation}
Here $r_{\rho,s}$ is the minimax risk of an oracle that knows $(\rho,s)$ but not $f$, while $A$ is the optimal worst-case adaptation regret, which measures the largest MSE ratio relative to the classwise oracle risk. 

Although $\beta(f)$ is scalar, its optimal estimation need not depend solely on the direct measurement $Z_{\Gg}(h_{\Gg})$. The functional restrictions imposed by $C_s^{\Gg}$ can link the borrowing-bias direction to other discrepancy directions, allowing additional measurements to inform $\beta(f)$ even when their noise is uncorrelated with the trial estimation error. This motivates formulating the functional minimax problem using the full Gaussian process instead of restricting the decision to a scalar contrast.

\subsection{Joint minimax-gradient measurement selection}
\label{sec:selection}

Direct computation of \eqref{eq:oracle} is generally intractable because the Gaussian process and discrepancy classes may be infinite-dimensional. We therefore seek finite-dimensional measurement spaces that preserve the information required by the oracle and adaptive minimax decisions. Our approach first approximates the functional uncertainty classes by finite sets of candidate discrepancy functions, computes the corresponding minimax decisions, and then selects the measurement directions on which these decisions depend. We refer to this as a joint minimax-gradient construction.

\paragraph{Finite discrepancy classes.}
At approximation level $j\geq1$, let $\mathcal R_j\subset[0,\infty)$ and $\mathcal S_j\subset\Ss$ be finite grids, with $0\in\mathcal R_j$. For each $s\in\Ss$, we specify a finite symmetric set $\mathcal E_j(s)\subseteq(C_s^{\Gg})^{1/2}B_{\Gg^\perp}$ containing zero. Define
\begin{equation}\label{eq:configuration-generation}
\Ff_{\rho,s}^{(j)}=\{r\nu:r\in\mathcal R_j\cap[0,\rho],\ \nu\in\mathcal E_j(s)\}\subseteq\QG\Ff_{\rho,s}.
\end{equation}
These finite sets comprise candidate calibrated discrepancy functions and are progressively enlarged to approximate the projected uncertainty classes. For RKHS classes, the candidate functions are constructed from kernel sections, as described in Appendix~\ref{app:impl-kernels}.

The corresponding oracle minimax risks and optimal adaptation regret are
\begin{equation}\label{eq:finite-games}
\begin{aligned}
r_{\rho,s}^{(j)}&=\inf_\delta\max_{\nu\in\Ff_{\rho,s}^{(j)}}R_\nu(\delta),\\
A^{(j)}&=\inf_\delta\max_{\substack{\rho\in\mathcal R_j\\s\in\mathcal S_j}}\max_{\nu\in\Ff_{\rho,s}^{(j)}}\frac{R_\nu(\delta)}{r_{\rho,s}^{(j)}}.
\end{aligned}
\end{equation}
We denote the corresponding minimax decisions by $\delta_{\rho,s}^{(j)}$ and $\delta_{\mathrm{ad}}^{(j)}$, respectively.

\paragraph{Nonlinear minimax decisions.}
At approximation level $j$, we enumerate the distinct elements of the finite classes $\Ff_{\rho,s}^{(j)}$, $(\rho,s)\in\mathcal R_j\times\mathcal S_j$, as $\nu_1,\ldots,\nu_N$, and define $\mathcal W_j=\spanop\{\nu_1,\ldots,\nu_N\}$. Under each candidate calibrated discrepancy $\nu_i$, the Gaussian process has mean $E_{\nu_i}\{Z_{\Gg}(u)\}=\ip{\nu_i}{u}$. The corresponding borrowing bias and likelihood ratio relative to the law under zero calibrated discrepancy are
\[
\beta_i=\beta(\nu_i)=\ip{h_{\Gg}}{\nu_i},\qquad
L_i(Z_{\Gg})=\exp\{Z_{\Gg}(\nu_i)-\nH{\nu_i}^2/2\}.
\]
Since $\mathcal W_j$ contains every candidate calibrated discrepancy $\nu_i$, the finite oracle and adaptive minimax games can be solved using only $\{Z_{\Gg}(u):u\in\mathcal W_j\}$.

We compute the minimax decisions through least-favorable priors \citep{Kempthorne1987Numerical,Armstrong2025Misspecification,MontielOlea2026Approximate}. For each oracle game, the least-favorable prior is obtained from its class-specific minimax problem. For the adaptive game, we define $r_i$ as the smallest oracle risk $r_{\rho,s}^{(j)}$ among the grid classes containing $\nu_i$. The adaptive criterion in \eqref{eq:finite-games} is then equivalently $\inf_\delta\max_i R_{\nu_i}(\delta)/r_i$.

Set $r_i=1$ in an oracle game. For prior probabilities $\pi_i$, the posterior decision and its observation gradient are
\begin{equation}\label{eq:joint-gradient}
\begin{aligned}
\delta_{\bm\pi}(Z_{\Gg})&=\sum_i\omega_i(Z_{\Gg})\beta_i,
&\omega_i(Z_{\Gg})&=\frac{(\pi_i/r_i)L_i(Z_{\Gg})}{\sum_{i'}(\pi_{i'}/r_{i'})L_{i'}(Z_{\Gg})},\\
\nabla\delta_{\bm\pi}(Z_{\Gg})&=\sum_i\omega_i(Z_{\Gg})\{\beta_i-\delta_{\bm\pi}(Z_{\Gg})\}\nu_i.
\end{aligned}
\end{equation}
Maximizing the concave weighted Bayes risk $\sum_i(\pi_i/r_i)R_{\nu_i}(\delta_{\bm\pi})$ over the prior probabilities yields a least-favorable prior whose Bayes decision is minimax. This maximization can be performed using conditional-gradient methods \citep{Jaggi2013Revisiting}.

Here $\nabla\delta_{\bm\pi}(Z_{\Gg})\in\mathcal W_j$ denotes the
gradient of the Bayes decision with respect to the Gaussian
observations, as defined in \eqref{eq:W-gradient}.
The expression in \eqref{eq:joint-gradient} identifies this
gradient as the posterior covariance between the borrowing
bias and the candidate discrepancy function
\citep{Dytso2023Conditional}. For a continuously differentiable
decision, the span of its gradients over all possible
observations is the smallest linear measurement space
sufficient to evaluate that decision \citep{Zahm2020Gradient}.
This motivates selecting measurement directions directly
from the minimax decision gradients.

\paragraph{Selecting informative measurements.}
Because adaptation regret is normalized by class-specific
oracle risks, preserving the adaptive minimax decision alone
need not preserve its oracle benchmarks. We therefore select
measurement directions jointly from the oracle and adaptive
minimax decision gradients.

We initialize $\mathcal V_0=\spanop\{u_1\}$, where
$u_1=h_{\Gg}/\sqrt{H_{\Gg}}$, so that the measurement
$Z_{\Gg}(h_{\Gg})$ is available to remove the shared sampling
error $W(h_{\Gg})$ from the trial estimator.
Let $\widehat\delta_{\rho,s}^{(j)}$ and
$\widehat\delta_{\mathrm{ad}}^{(j)}$ denote the computed
finite-prior minimax decisions. Define
\begin{equation}\label{eq:joint-space}
\mathcal V_j
=\mathcal V_{j-1}
+\spanop\!\left\{
\nabla\widehat\delta_{\rho,s}^{(j)}(Z_{\Gg}),
\nabla\widehat\delta_{\mathrm{ad}}^{(j)}(Z_{\Gg}):
(\rho,s)\in\mathcal R_j\times\mathcal S_j
\right\}.
\end{equation}
Here the span is taken over the decision gradients evaluated
at all possible realizations of the Gaussian
process $\{Z_{\Gg}(u):u\in\mathcal W_j\}$.
These gradient spans can be computed algebraically from
the support points of the least-favorable priors using
\eqref{eq:pair-generators}--\eqref{eq:algebraic-gradient-span}.

\paragraph{Empirical calibration of selected measurements.} We then apply the empirical calibration procedure in Section~\ref{sec:calibration} to the selected measurement directions. Although these directions are orthogonal to $\mathcal G$ in population, sampling fluctuations from the fixed structural discrepancy $g$ can still contribute $O_p(1)$ noise to the root-$n$-scaled measurements, invalidating the covariance structure of the Gaussian experiment. Empirical calibration eliminates the contribution of $\mathcal G$ through the exact balance condition~\eqref{eq:balance}.

\subsection{Computing the borrowing correction}
\label{sec:correction}

Fix a selected $K$-dimensional measurement space $\mathcal V\subseteq\Gg^\perp$ with orthogonal projection $\Pi$. Let $u_1,\ldots,u_K$ be an orthonormal basis of $\mathcal V$, with $u_1=h_{\Gg}/\sqrt{H_{\Gg}}$. Write $\mathbf Z=(Z_{\Gg}(u_\ell))_{\ell=1}^K$, $\bff=(\ip{f}{u_\ell})_{\ell=1}^K$, and $\bfh=(\ip{h}{u_\ell})_{\ell=1}^K=(\sqrt{H_{\Gg}},0,\ldots,0)^\top$. The selected finite-dimensional Gaussian experiment is
\begin{equation}\label{eq:finite}
\mathbf Z=\bff+\bfeps,\qquad U=\theta+\bfh^\top\bfeps+\sqrt{v_{\Gg}}\,\xi,
\end{equation}
where $\bfeps\sim N_K(\mathbf0,I_K)$ and $\xi\sim N(0,1)$ are independent, and $v_{\Gg}=V-\|\bfh\|^2$.
As $f$ ranges over $\Ff_{\rho,s}$, its measurement mean $\bff$ ranges over the ellipsoid,
\[
\Ff_{\rho,s}^{\Pi}
=\left\{
(\ip{f}{u_\ell})_{\ell=1}^K:
f\in\Ff_{\rho,s}
\right\}
=\rho\mathbf C_{s,\Pi}^{1/2}B_{\R^K},
\]
where $\mathbf C_{s,\Pi}
=(\ip{u_\ell}{C_s^{\Gg}u_{\ell'}})_{\ell,\ell'=1}^K$.

Since $\mathcal V$ contains $h_{\Gg}$, we have $Z_{\Gg}(h_{\Gg})=\bfh^\top \mathbf Z$. Restricting the estimator $U-Z_{\Gg}(h_{\Gg})+\delta(Z_{\Gg})$ from Section~\ref{sec:adaptation} to the selected measurements therefore gives $U-\bfh^\top \mathbf Z+\delta(\mathbf Z)$. We parameterize its net borrowing adjustment by $c(\bfz)=\bfh^\top\bfz-\delta(\bfz)$, so that the estimator becomes $U-c(\mathbf Z)$. Its risk is
\begin{equation}\label{eq:risk}
R_{\bff}(c)=v_{\Gg}+E_{\bff}\{\bfh^\top(\mathbf Z-\bff)-c(\mathbf Z)\}^2.
\end{equation}
Here $c=0$ yields trial-only estimation, while $c(\bfz)=\bfh^\top\bfz$ gives full calibrated borrowing.

Let $r_{\rho,s}(\Pi)$ and $A(\Pi)$ denote the criteria in \eqref{eq:oracle} with decisions restricted to $\mathbf Z$. For positive-definite $\mathbf C_{s,\Pi}$, the smallest radius containing $\bff$ is $\rho_s(\bff)=(\bff^\top\mathbf C_{s,\Pi}^{-1}\bff)^{1/2}$. Since the oracle risk is nondecreasing in radius,
\begin{equation}\label{eq:profiling}
J_{\Ss}(c;\Pi):=\sup_{\rho\geq0,\ s\in\Ss}\sup_{\bff\in\Ff_{\rho,s}^{\Pi}}\frac{R_{\bff}(c)}{r_{\rho,s}(\Pi)}=\sup_{\bff\in\R^K}\sup_{s\in\Ss}\frac{R_{\bff}(c)}{r_{\rho_s(\bff),s}(\Pi)}.
\end{equation}

At $\bff=\mathbf0$, the optimal correction $c(\bfz)=\bfh^\top\bfz$
has risk $v_{\Gg}$. This linear rule remains asymptotically minimax for
each $s$ as $\rho\downarrow0$. Over unrestricted radii, however, any
fixed nonzero linear correction has unbounded worst-case risk when
the class matrices are positive definite. To allow a linear response
near zero while reducing borrowing at large observed discrepancies,
we use the Gaussian sieve
$c_{\bfeta}(\bfz)=\sum_{j=1}^J\eta_jg_{\bm\Lambda_j,\bm\alpha_j}(\bfz)$ with
\[
 g_{\bm\Lambda,\bm\alpha}(\bfz)
   =(\bm\alpha^\top\bfz)\exp(-\bfz^\top\bm\Lambda\bfz/2),
 \qquad \bm\Lambda\succ0.
\]
Each basis function is odd, has gradient $\bm\alpha$ at zero, and
vanishes as $\|\bfz\|\to\infty$. This choice of basis functions allows us to evaluate the risk $R_{\bff}(c_{\bfeta})$ in closed form. 

Write $\bm\Sigma_{\bm\Lambda}=(I_K+\bm\Lambda)^{-1}$ and $\chi_{\bm\Lambda}(\bff)=|I_K+\bm\Lambda|^{-1/2}\exp\{-\bff^\top(I_K-\bm\Sigma_{\bm\Lambda})\bff/2\}$. Gaussian integration gives
\begin{equation}\label{eq:gaussian-moments}
\begin{aligned}
E_{\bff}\{\bfh^\top(\mathbf Z-\bff)g_{\bm\Lambda,\bm\alpha}(\mathbf Z)\}&=\chi_{\bm\Lambda}(\bff)\{\bfh^\top\bm\Sigma_{\bm\Lambda}\bm\alpha-(\bm\alpha^\top\bm\Sigma_{\bm\Lambda}\bff)\bfh^\top(I_K-\bm\Sigma_{\bm\Lambda})\bff\},\\
E_{\bff}\{g_{\bm\Lambda,\bm\alpha}(\mathbf Z)g_{\bm\Gamma,\bm\beta}(\mathbf Z)\}&=\chi_{\bm\Lambda+\bm\Gamma}(\bff)\{\bm\alpha^\top\bm\Sigma_{\bm\Lambda+\bm\Gamma}\bm\beta+(\bm\alpha^\top\bm\Sigma_{\bm\Lambda+\bm\Gamma}\bff)(\bm\beta^\top\bm\Sigma_{\bm\Lambda+\bm\Gamma}\bff)\}.
\end{aligned}
\end{equation}
Let $\ell_j(\bff)$ and $\Omega_{jj'}(\bff)$ denote the first and pairwise second moments in \eqref{eq:gaussian-moments}. Expanding the risk yields
\begin{equation}\label{eq:quadratic-risk}
R_{\bff}(c_{\bfeta})=V-2\bm\ell(\bff)^\top\bfeta+\bfeta^\top\bm\Omega(\bff)\bfeta,
\end{equation}
which is convex in $\bfeta$ because $\bm\Omega(\bff)$ is positive semidefinite.

Let $\widehat r_{\rho,s}(\Pi)$ denote the numerically evaluated nonlinear oracle risks in the selected experiment. For a finite constraint set $\mathcal D\subset\R^K\times\Ss$, we solve
\begin{equation}\label{eq:program}
\min_{\bfeta,\zeta}\ \zeta+\lambda\|\bfeta\|^2\quad\text{subject to}\quad R_{\bff}(c_{\bfeta})\leq\zeta\,\widehat r_{\rho_s(\bff),s}(\Pi),\quad(\bff,s)\in\mathcal D,
\end{equation}
where $\lambda>0$ is a regularization hyperparameter.

Let $\widehat{\mathbf Z}_n=(\widehat Z_n(u_\ell))_{\ell=1}^K$ denote the calibrated score vector in the selected orthonormal coordinates, and let $\widehat c$ be the correction from \eqref{eq:program} with fitted Gaussian quantities. In the local parameterization $\theta=\sqrt n(\tau_n-\tau)$, the Gaussian estimator $U-c(\mathbf Z)$ corresponds to $U_n-\widehat c(\widehat{\mathbf Z}_n)$, where $U_n=\sqrt n(\widehat\tau_{\RCT}-\tau)$. On the treatment-effect scale, our functional minimax (FM) estimator takes the form
\[
\widehat\tau_{\FM}=\tau+n^{-1/2}\{U_n-\widehat c(\widehat{\mathbf Z}_n)\}=\widehat\tau_{\RCT}-n^{-1/2}\widehat c(\widehat{\mathbf Z}_n),
\]
The correction regulates external-control borrowing using the selected discrepancy measurements without estimating $f$.

\section{Theoretical Justification}\label{sec:theory}

\subsection{Validity of the calibrated measurements}\label{sec:score-theory}

Let $u_1,\ldots,u_K\in\Gg^\perp$ be orthonormal in
$\Hh$, with $u_1=h_{\Gg}/\sqrt{H_{\Gg}}$, and let
$\widehat{\mathbf Z}_n$ denote the corresponding
calibrated discrepancy scores.

\begin{theorem}[Calibrated score limit]\label{thm:score}
Suppose Assumptions~\ref{ass:consistency}--\ref{ass:structural}
and~\ref{ass:calibration} hold, $q$ and $d$ are known, and $H_{\Gg}>0$.
For every fixed $g\in\Gg$ and $f\in\Hh$,
\begin{equation}\label{eq:joint-limit}
 \begin{pmatrix}
   \sqrt n(\widehat\tau_{\RCT}-\tau_n)\\
   \widehat{\mathbf Z}_n
 \end{pmatrix}
 \dto
 \begin{pmatrix}
   \bfh^\top\bfeps+\sqrt{v_{\Gg}}\,\xi\\
   \bff+\bfeps
 \end{pmatrix},
\end{equation}
where $\bff$, $\bfh$, and $v_{\Gg}$ are as in \eqref{eq:finite}, and
$\bfeps\sim N_K(\mathbf0,I_K)$ and $\xi\sim N(0,1)$ are independent.
\end{theorem}
Exact balance in \eqref{eq:balance} removes the structural component
$g$ from the scores. The local discrepancy $f$ determines their limiting
mean $\bff=(\ip{f}{u_\ell})_{\ell=1}^K$, while $\bfh^\top\bfeps$
represents the sampling noise shared with the trial estimator.
Proposition~\ref{prop:nuisance}
extends this result to estimated directions and nuisance functions. 
Together, these results provide the asymptotic justification for
the Gaussian borrowing experiments and the associated minimax
risk calculations.

\subsection{Measurement selection and functional approximation}
\label{sec:selection-theory}

Let $\Pi$ be the orthogonal projection onto a finite-dimensional
measurement space $\mathcal V\subseteq\Gg^\perp$ containing $h_{\Gg}$.
Denote by $r_{\rho,s}^{(j)}(\Pi)$ and $A^{(j)}(\Pi)$ the oracle
minimax risk and optimal adaptation regret in \eqref{eq:finite-games}
when decisions are restricted to measurements in $\mathcal V$.

\begin{proposition}[Joint minimax-gradient selection]
\label{prop:finite-selection}
Suppose the grids and classes in \eqref{eq:finite-games}
are finite and nonempty and $v_{\Gg}>0$.
Each minimax decision is unique up to Gaussian null sets
and is given by \eqref{eq:joint-gradient} under any
least-favorable prior.

Let $\mathcal V_j^*$ be the space in \eqref{eq:joint-space}
constructed using the exact minimax decisions
$\delta_{\rho,s}^{(j)}$ and $\delta_{\mathrm{ad}}^{(j)}$.
For any finite-dimensional space
$\mathcal V_{j-1}\subseteq\mathcal V\subseteq\Gg^\perp$,
\[
\mathcal V_j^*\subseteq\mathcal V
\quad\Longleftrightarrow\quad
\begin{cases}
r_{\rho,s}^{(j)}(\Pi)=r_{\rho,s}^{(j)},
&(\rho,s)\in\mathcal R_j\times\mathcal S_j,\\
A^{(j)}(\Pi)=A^{(j)}.
\end{cases}
\]
Moreover, $\mathcal V_j^*$ is independent of the
choice of least-favorable priors.
\end{proposition}
Proposition~\ref{prop:finite-selection} establishes that
$\mathcal V_j^*$ is the smallest extension of $\mathcal V_{j-1}$
that preserves both the oracle risks and adaptation regret of
the finite games. We next establish convergence of these criteria
to their counterparts in the original infinite-dimensional Gaussian
experiment \eqref{eq:gaussian} as the approximation level increases. Let $\Pi_j$
denote the orthogonal projection onto $\mathcal V_j$ in
\eqref{eq:joint-space}.

\begin{theorem}[Convergence of minimax approximations]
\label{thm:selection-limit}
Suppose Assumptions~\ref{ass:resolution} and~\ref{ass:numerical} hold
and $H_{\Gg},v_{\Gg}>0$. Then
\begin{equation}\label{eq:unrestricted-convergence}
\lim_{j\to\infty}\sup_{\rho\ge0,\ s\in\Ss}
\{r_{\rho,s}(\Pi_j)-r_{\rho,s}\}=0,
\qquad
\lim_{j\to\infty}A^{(j)}
=\lim_{j\to\infty}A(\Pi_j)=A.
\end{equation}
\end{theorem}
Theorem~\ref{thm:selection-limit} establishes uniform convergence
of the oracle risks over all discrepancy radii and class indices,
as well as convergence of the optimal adaptation regret.
Note that here the limit $j\to\infty$ concerns the refinement of the
Gaussian minimax approximation, whereas Theorem~\ref{thm:score}
establishes the joint asymptotic distribution as $n\to\infty$
at a fixed approximation level $j$.

\section{Simulation Study}\label{sec:simulation}

\subsection{Simulation setup}

We simulate a randomized trial with \(n=900\) participants and the external sample contains \(m=5{,}400\) controls. We assign treatment in the trial using the propensity score \(e(x)=\operatorname{expit}(\alpha+x)\), where $\alpha$ is chosen such that \(E\{e(X)\}=0.70\). We consider two settings: (i) without covariate shift, where \(P_X=Q_X=N(0,1)\), and (ii) with covariate shift, where \(P_X=N(0,1)\) and \(Q_X=N(0.5,1)\). 

The conditional outcome means are generated by
\[
\begin{aligned}
\mu_0(x)&=0.5+0.5x,\quad
\mu_1(x)=\mu_0(x)+1+0.25x,\quad\\
\mu_{E,n}(x)&=\mu_0(x)+0.5(1+x)+\frac{\gamma}{\sqrt n}x^2.
\end{aligned}
\]
Thus, the discrepancy consists of a linear structural component \(g(x)=0.5(1+x)\) and a quadratic local misspecification \(f(x)=\gamma x^2\), where \(\gamma\) controls the magnitude of the misspecification. The true ATE for the trial population is \(1\). We then generate independent Gaussian outcome noises with conditional variance \(0.5^2+x^2\), allowing the precision of discrepancy measurements and the potential efficiency gains from borrowing to vary across covariate values. 

\subsection{Estimators}\label{sec:sim-estimators}

We compare the proposed functional minimax estimator with trial-only augmented inverse probability weighting (RCT-AIPW), partial regression \citep{Liu2026Leveraging}, adaptive targeted maximum likelihood estimation \citep[A-TMLE;][]{VanDerLaan2026Adaptive}, beyond exchangeability \citep[BE;][]{Shan2026Beyond}, and influence borrowing \citep[IB;][]{Yang2025Adaptive}. Our method uses a linear working model for the structural discrepancy and Matérn kernels to specify the residual discrepancy classes in the minimax criterion. For each radius \(\rho\in(0,\infty)\), we consider four kernels indexed by \(s=(\nu,\ell)\in\mathcal{S}=\{1.5,2.5\}\times\{2,4\}\), where \(\nu\) denotes smoothness and \(\ell\) denotes length scale.
We also specify linear working models for the discrepancy in partial regression and A-TMLE, and similarly apply affine calibration to the control outcomes in BE and IB. 

We consider three ablations of the proposed estimator: restricting the measurements to the borrowing-bias direction (referred to as scalar minimax), omitting structural calibration, and omitting adaptation across discrepancy classes. All estimators use the known treatment assignment probability, with the remaining nuisances estimated by local polynomial regression with five-fold cross-fitting. Further implementation details are provided in Appendix~\ref{app:estimator-details}.

\subsection{Results}\label{sec:simulation-results}

\begin{figure}
  \centering
  \includegraphics[width=\linewidth]{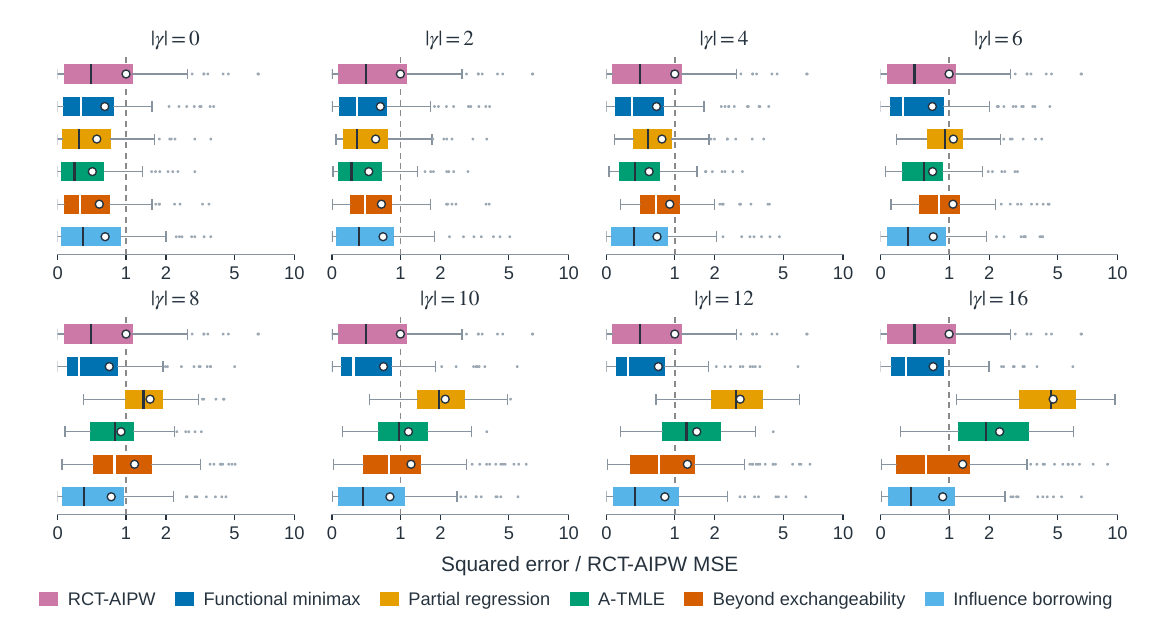}
  \caption{Estimator comparison on simulations without covariate shift over 100 Monte Carlo replications. Boxplots show squared errors standardized by the MSE of the RCT-AIPW estimator, where circles mark the mean.}\label{fig:comparison}
\end{figure}

Without covariate shift, all five borrowing estimators achieve lower empirical MSE than RCT-AIPW when the linear discrepancy model is correct (\(\gamma=0\)). BE and partial regression yield the largest gains, and the slightly smaller gain for functional minimax is consistent with a modest cost of adaptation (Figure~\ref{fig:comparison}). As \(\gamma\) increases, the MSEs of partial regression, BE, and A-TMLE increase and exceed that of RCT-AIPW at \(\gamma=12\), while functional minimax and IB maintain lower MSE than RCT-AIPW throughout the range considered. Functional minimax is the most robust to increasing misspecification, achieving the lowest MSE among all estimators at moderate to large values of \(\gamma\). The bias--variance decomposition in Figure~\ref{fig:bias-variance} shows that the increase in MSE for partial regression, BE, and A-TMLE is largely attributable to increasing bias, whereas the bias of functional minimax and IB remains relatively stable. Similar patterns are observed under covariate shift, with functional minimax again achieving the best overall MSE performance across the range of \(\gamma\) (Figure~\ref{fig:comparison-shift}).

\begin{figure}[p]
  \centering
  \includegraphics[width=\linewidth]{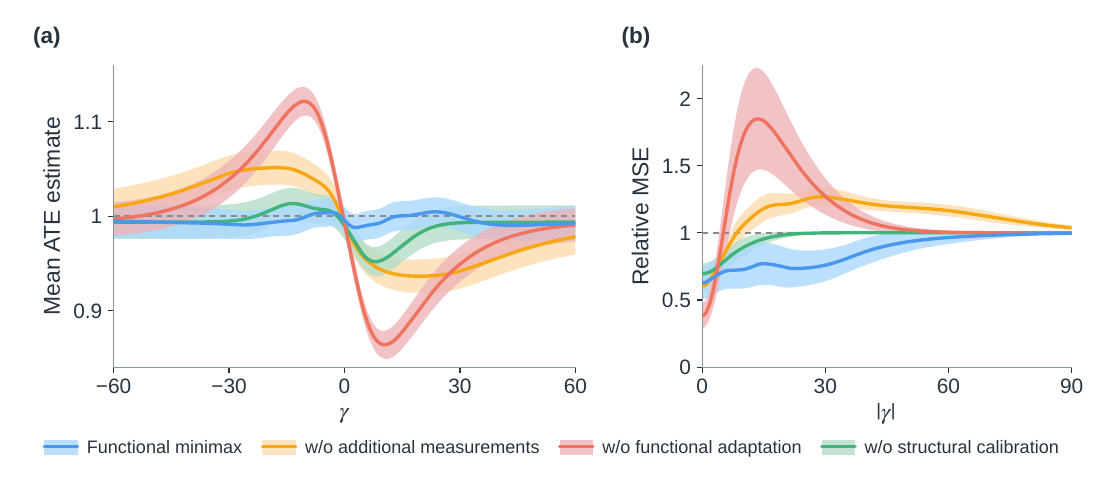}
  \caption{Ablation study on simulations without covariate shift over 200 Monte Carlo replications. (a) Mean ATE estimates, where dashed line is the true ATE. (b) MSE relative to RCT-AIPW. Bands are 95\% Monte Carlo intervals.}\label{fig:ablation}
\end{figure}

In the ablation study, the estimator without structural calibration loses much of the MSE gain over RCT-AIPW at \(\gamma=0\), when the trial and external control means differ linearly in \(X\) (Figure~\ref{fig:ablation}(b)). The estimator without adaptation across discrepancy classes has the lowest MSE near \(\gamma=0\), consistent with a cost of adaptation. As $\gamma$ grows, however, its MSE exceeds that of RCT-AIPW even under moderate discrepancy. Figure~\ref{fig:ablation}(a) shows that, in this range, scalar minimax overestimates the ATE for negative \(\gamma\) and underestimates it for positive \(\gamma\). Adding the auxiliary measurements reduces both biases and lowers MSE relative to scalar minimax. At large values of \(\gamma\), all four MSE curves approach the trial-only benchmark in Figure~\ref{fig:ablation}(b), demonstrating shrinkage of the borrowing corrections toward zero. The advantage of functional minimax adaptation under moderate misspecification persists with covariate shift (Figure~\ref{fig:ablation-shift}).

\begin{figure}[p]
  \centering
  \includegraphics[width=\linewidth]{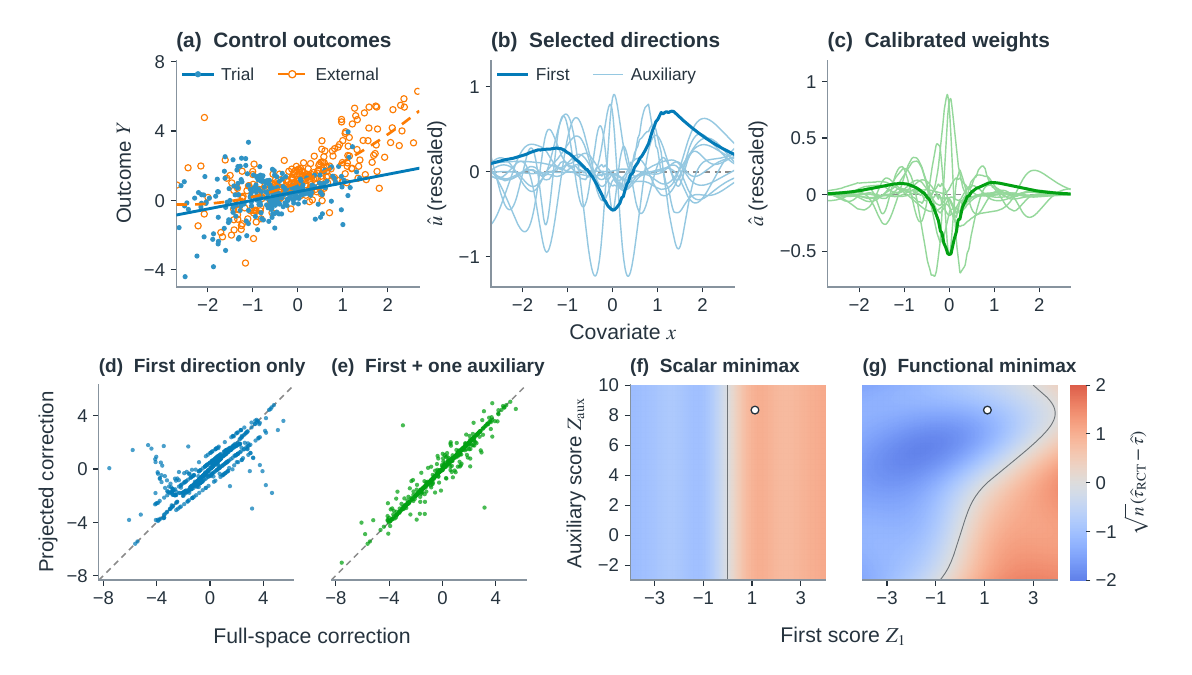}
  \caption{Illustration of functional minimax borrowing at \(\gamma=6\). (a)--(c) Simulated control outcomes, selected directions, and calibrated weights. (d)--(e) Full-space correction vs corrections based on the borrowing-bias direction only and on the borrowing-bias direction augmented by one auxiliary direction. (f)--(g) Scalar and functional minimax correction surfaces, with observed scores marked by circles.}\label{fig:mechanism}
\end{figure}

Figure~\ref{fig:mechanism} provides an illustration of functional minimax borrowing in a simulated dataset with moderate discrepancy (\(\gamma=6\)). The calibrated weights cancel the linear structural discrepancy and detect the quadratic component by contrasting the center with the tails (Figure~\ref{fig:mechanism}(a)--(c)). In Figure~\ref{fig:mechanism}(d), the correction based on the borrowing-bias score alone differs substantially from the full-space correction computed over the candidate discrepancy grid (Appendix~\ref{app:impl-games}). Adding the leading auxiliary score brings the points close to the diagonal in Figure~\ref{fig:mechanism}(e), suggesting that the selected scores are approximately sufficient for the borrowing decision in this experiment. At the observed scores in Figure~\ref{fig:mechanism}(f)--(g), scalar minimax lowers the trial-only estimate, while functional minimax increases it.

\section{Real Data Application}\label{sec:application}

We use the Kidney Action Team acute kidney injury trial (KAT-AKI) as the target randomized trial \citep{Aklilu2024KAT,Wilson2026Data}. KAT-AKI randomized 4,003 adults hospitalized with acute kidney injury, assigning 2,004 to usual care alone and 1,999 to usual care plus patient-specific management recommendations from the kidney action team~\citep{Aklilu2024KAT,Wilson2026Data}. The team delivered these recommendations to treating clinicians through the electronic health record. The 2,971 patients assigned to usual care in the earlier Electronic Alerts for Acute Kidney Injury Amelioration trial (ELAIA-1) serve as external controls~\citep{Wilson2021ELAIA,Wilson2020Randomized}.

We estimate the intention-to-treat risk difference in death by day 14 during the hospital admission. We adjust for patient covariates including age, sex, log baseline serum creatinine, chronic kidney disease, heart failure, diabetes, and hypertension. As in the simulations, we compare functional minimax with RCT-AIPW, partial regression, A-TMLE, BE, and IB. All six estimators use the known treatment randomization probability of 0.5 and five-fold cross-fitted local polynomial outcome regressions.

For the proposed estimator, we consider not prespecifying a structural model for the difference in mortality risk between the trial and external controls, because our preliminary analysis of covariate-adjusted risks does not show evidence of a significant constant or linear discrepancy. We therefore apply the proposed functional minimax adaptation without structural calibration, which preserves measurement directions that may improve precision while allowing the estimator to directly adjust borrowing in response to the observed discrepancy.

\begin{table}[!htbp]
\centering
\caption{Estimated risk differences for 14-day in-hospital mortality in KAT-AKI.
The 95\% confidence intervals and variances are based on 100
stratified bootstrap resamples.}
\label{tab:aki}
\begin{tabular}{@{}lccc@{}}
\toprule
Estimator & Risk diff. (\%) & 95\% C.I. & Variance  \\
\midrule
RCT difference in means & \(0.32\) & \([-1.15,\,1.92]\) & \(0.67\) \\
RCT-AIPW & \(0.43\) & \([-1.03,\,1.91]\) & \(0.66\) \\
Functional minimax & \(0.50\) & \([-1.02,\,1.76]\) & \(0.57\) \\
Partial regression & \(0.40\) & \([-1.22,\,1.87]\) & \(0.68\) \\
Adaptive TMLE & \(0.30\) & \([-1.12,\,1.83]\) & \(0.66\) \\
Beyond exchangeability & \(0.44\) & \([-1.05,\,1.87]\) & \(0.66\) \\
Influence borrowing & \(0.48\) & \([-1.10,\,1.93]\) & \(0.66\) \\
\bottomrule
\end{tabular}
\end{table}

Table~\ref{tab:aki} summarizes the estimated risk differences, bootstrap intervals, and variances. The point estimates are similar across methods, at 0.32 percentage points for the unadjusted RCT analysis and 0.43 for RCT-AIPW, with estimates ranging from 0.30 to 0.50 for the methods that borrow external controls. All 95\% intervals include zero, which does not provide significant evidence of a treatment effect on 14-day in-hospital mortality. Covariate adjustment using RCT-AIPW shows little improvement in precision over the unadjusted difference in outcome means. Functional minimax achieves the largest precision gain among the borrowing estimators, reducing bootstrap variance by about 13\% relative to RCT-AIPW, with a similar point estimate of 0.50 percentage points. A-TMLE, BE, and IB have bootstrap variances close to that of RCT-AIPW, and partial regression has a slightly larger variance.

A possible explanation is that the conditional control-outcome discrepancy in this application is weak relative to sampling uncertainty, making its functional structure difficult to estimate reliably. The variability introduced by estimating source adjustments or selecting external controls may therefore offset the efficiency gains from borrowing. Functional minimax addresses this by constructing the borrowing
correction directly from noisy discrepancy measurements, allowing it to adapt
to features of the unknown discrepancy that are informative about borrowing bias. The observed precision gain is consistent with the motivation of the proposed method to exploit external information more effectively under weak discrepancies.

\section{Conclusion}\label{sec:conclusion}
We present a functional minimax framework for borrowing external controls in randomized trials under uncertainty about source comparability. The proposed method combines structural calibration with adaptation to the unknown magnitude and functional structure of the residual discrepancy. By directly targeting the linear functional that determines borrowing bias, it exploits external information without requiring estimation of the entire discrepancy function. We also develop joint minimax-gradient measurement selection to approximate the infinite-dimensional Gaussian decision problem with theoretical guarantees. The simulation results demonstrate favorable MSE performance and greater robustness to increasing misspecification compared to existing external-control borrowing methods. These findings show that functional minimax adaptation is useful when source discrepancies are difficult to estimate reliably but still affect the first-order risk of treatment effect estimation.

\section*{Acknowledgments}
We used OpenAI's ChatGPT (versions 6--6.2) to assist with code development for the simulation study and clinical data analysis, drafting parts of the proofs, and editing the language of the manuscript. We reviewed the mathematical arguments and numerical results and take full responsibility for the methods, findings, and interpretations presented in this paper.

\bibliographystyle{abbrvnat}
\bibliography{references}

\clearpage\appendix
\setcounter{figure}{0}
\renewcommand{\thefigure}{S\arabic{figure}}
\renewcommand{\theHfigure}{appendix.\arabic{figure}}
\numberwithin{equation}{section}
\renewcommand{\theHequation}{\thesection.\arabic{equation}}
\setcounter{theorem}{0}
\renewcommand{\thetheorem}{\thesection.\arabic{theorem}}
\renewcommand{\theHtheorem}{\thesection.\arabic{theorem}}
\setcounter{proposition}{0}
\setcounter{assumption}{0}
\numberwithin{lemma}{section}
\setcounter{corollary}{0}
\renewcommand{\thecorollary}{\thesection.\arabic{corollary}}
\renewcommand{\theHcorollary}{\thesection.\arabic{corollary}}
\renewcommand{\thelemma}{\thesection.\arabic{lemma}}
\renewcommand{\theHlemma}{\thesection.\arabic{lemma}}
\renewcommand{\theproposition}{\thesection.\arabic{proposition}}
\renewcommand{\theHproposition}{\thesection.\arabic{proposition}}
\renewcommand{\theassumption}{\thesection.\arabic{assumption}}
\renewcommand{\theHassumption}{\thesection.\arabic{assumption}}
\section{Technical Derivations}\label{app:derivations}

\subsection{Discrepancy measurements}
\label{app:noise}

\subsubsection{Mean of the two-source discrepancy}
\label{app:discrepancy-mean}

We first establish the conditional expectation
of the discrepancy estimator in
\eqref{eq:contrast}. Let $a$ be a fixed
contrast weight and condition on independent
training data $\mathcal T$, so that
$\widehat\mu_0$ is treated as fixed. We assume the true
density ratio $q=dQ_X/dP_X$ and the known
randomization probability $e$ are used.
The effects of estimating $q$ and constructing
empirical calibration weights are addressed
in the proofs of Theorem~\ref{thm:score} and Proposition~\ref{prop:nuisance}.

For the external-control contribution,
$E(Y^E\mid X^E=x)=\mu_{E,n}(x)$.
Taking conditional expectations and using
the change-of-measure identity gives
\[
\begin{aligned}
\quad E\!\left[
\left.
\frac1m\sum_{b=1}^m
\frac{a(X_b^E)\{Y_b^E-\widehat\mu_0(X_b^E)\}}
     {q(X_b^E)}
\right|\mathcal T\right]
&=\EQ\!\left[
\frac{a(X)}{q(X)}
E\{Y^E-\widehat\mu_0(X)\mid X,\mathcal T\}
\right]\\
&=\EQ\!\left[
\frac{a(X)}{q(X)}
\{\mu_{E,n}(X)-\widehat\mu_0(X)\}
\right]\\
&=\EP\!\left[
a(X)\{\mu_{E,n}(X)-\widehat\mu_0(X)\}
\right].
\end{aligned}
\]

For the trial-control contribution,
$P(T=0\mid X)=1-e(X)$ and
$E(Y\mid X,T=0)=\mu_{0,n}(X)$.
Conditional randomization therefore gives
\[
\begin{aligned}
 E\{(1-T)[Y-\widehat\mu_0(X)]
  \mid X,\mathcal T\}=\{1-e(X)\}
  \{\mu_{0,n}(X)-\widehat\mu_0(X)\}.
\end{aligned}
\]
Substituting this identity into the
trial-control sample average yields
\[
\begin{aligned}
E\!\left[
\left.
\frac1n\sum_{i=1}^n
\frac{(1-T_i)a(X_i)\{Y_i-\widehat\mu_0(X_i)\}}
     {1-e(X_i)}
\right|\mathcal T\right]&=\EP\!\left[
\frac{a(X)}{1-e(X)}
E\{(1-T)[Y-\widehat\mu_0(X)]
  \mid X,\mathcal T\}
\right]\\
&=\EP\!\left[
\frac{a(X)}{1-e(X)}
\{1-e(X)\}
\{\mu_{0,n}(X)-\widehat\mu_0(X)\}
\right]\\
&=\EP\!\left[
a(X)\{\mu_{0,n}(X)-\widehat\mu_0(X)\}
\right].
\end{aligned}
\]

Combining the two contributions in
\eqref{eq:contrast}, we obtain
\[
\begin{aligned}
E\{\widehat D_n(a;\widehat\mu_0)\mid\mathcal T\}
&=\EP\{a(\mu_{E,n}-\widehat\mu_0)\}
 -\EP\{a(\mu_{0,n}-\widehat\mu_0)\}\\
 &=\EP\{a(\mu_{E,n}-\mu_{0,n})\}=\EP(a\Delta_n)=D_n(a).
\end{aligned}
\]
Thus, using the same fitted regression in
both sources eliminates its estimation
error in expectation, even if
$\widehat\mu_0\ne\mu_{0,n}$.

\subsubsection{Measurement variance and precision weighting}
\label{app:measurement-variance}
We derive the covariance of the centered discrepancy measurements
and their covariance with the trial-only estimator. These quantities
determine the measurement precision and the shared sampling noise
that can be exploited for borrowing. We first treat the trial-control
regression $\mu_{0,n}$ and density ratio $q$ as known (the effects
of estimating these quantities are addressed in the proofs of Theorem~\ref{thm:score} and Proposition~\ref{prop:nuisance}).  Let $\varepsilon_{E,n}=Y^E-\mu_{E,n}(X^E)$, $\varepsilon_{0,n}=Y-\mu_{0,n}(X)$, $\varepsilon_{E}=Y^E-\mu_{E}(X^E)$ and $\varepsilon_{0}=Y-\mu_{0}(X)$. Since $Y^E-\mu_{0,n}(X^E)=\Delta_n(X^E)+\varepsilon_{E,n}$, for a deterministic weight \(a\), we can decompose
\[
\begin{aligned}
\sqrt n\widehat D_n(a;\mu_{0,n})
={}&\sqrt n\Qm\left(\frac{a\Delta_n}{q}\right)+\sqrt n\Qm\left(\frac{a\varepsilon_{E,n}}{q}\right)
-\sqrt n\Pn\left\{\frac{(1-T)a\varepsilon_{0,n}}{1-e}\right\}.
\end{aligned}
\]
 The last two terms capture the centered outcome noise from the external and trial-control samples, respectively. We denote them by
 $N_{n,E}(a)=\sqrt n\,\Qm(a\varepsilon_{E,n}/q)$ and $N_{n,0}(a)=\sqrt n\,\Pn\{(1-T)a\varepsilon_{0,n}/(1-e)\}$. The centered outcome-noise component is $N_n(a)=N_{n,E}(a)-N_{n,0}(a)$.

For deterministic weights $a_1$ and $a_2$, independence
across external observations gives
\[
\begin{aligned}
\Cov\{N_{n,E}(a_1),N_{n,E}(a_2)\}&=\frac{n}{m^2}\sum_{b=1}^m
\Cov\left\{
\frac{a_1(X_b^E)\varepsilon_{E,n,b}}{q(X_b^E)},
\frac{a_2(X_b^E)\varepsilon_{E,n,b}}{q(X_b^E)}
\right\}\\
&=\frac nm E\left\{
\frac{a_1(X^E)a_2(X^E)\varepsilon_{E,n}^2}
{q(X^E)^2}
\right\}\\
&=\frac nm E\left\{
\frac{a_1(X^E)a_2(X^E)}{q(X^E)^2}
E(\varepsilon_{E,n}^2\mid X^E)
\right\}\\
&=\frac nm\EQ\left\{
\frac{a_1(X)a_2(X)\sigma_{E,n}^2(X)}
{q(X)^2}
\right\}\\
&=\frac nm\EP\left\{
\frac{a_1(X)a_2(X)\sigma_{E,n}^2(X)}
{q(X)}
\right\}\\
&\longrightarrow
\EP\left\{
\frac{a_1(X)a_2(X)\sigma_E^2(X)}
{\kappa q(X)}
\right\}.
\end{aligned}
\]

For the trial sample, $(1-T)^2=1-T$ and conditional randomization yield
\[
\begin{aligned}
\Cov\{N_{n,0}(a_1),N_{n,0}(a_2)\}&=\frac1n\sum_{i=1}^n
E\left\{
\frac{(1-T_i)^2a_1(X_i)a_2(X_i)
\varepsilon_{0,n,i}^2}
{\{1-e(X_i)\}^2}
\right\}\\
&=\EP\left[
\frac{a_1(X)a_2(X)}{\{1-e(X)\}^2}
E\{(1-T)\varepsilon_{0,n}^2\mid X\}
\right]\\
&=\EP\left\{
\frac{a_1(X)a_2(X)}{\{1-e(X)\}^2}
\{1-e(X)\}\sigma_{0,n}^2(X)
\right\}\\
&=\EP\left\{
\frac{a_1(X)a_2(X)\sigma_{0,n}^2(X)}
{1-e(X)}
\right\}\\
&\longrightarrow
\EP\left\{
\frac{a_1(X)a_2(X)\sigma_0^2(X)}
{1-e(X)}
\right\}.
\end{aligned}
\]

Since the trial and external samples are independent,
their cross-covariances vanish. Consequently,
\[
\begin{aligned}
\lim_{n\to\infty}\Cov\{N_n(a_1),N_n(a_2)\}
&=\lim_{n\to\infty}\bigl[\Cov\{N_{n,E}(a_1),N_{n,E}(a_2)\}
 +\Cov\{N_{n,0}(a_1),N_{n,0}(a_2)\}\bigr]\\
&=\EP\!\left[a_1(X)a_2(X)\left\{\frac{\sigma_0^2(X)}{1-e(X)}+
                 \frac{\sigma_E^2(X)}{\kappa q(X)}\right\}\right]\\
&=\EP\{a_1(X)a_2(X)d(X)\},
\end{aligned}
\]
which establishes the variance factor $d$ in \eqref{eq:d}.

Consider the parameterization $a=u/d$ introduced in
Section~\ref{sec:geometry}.
Since any admissible weight $a$ can be represented by $u=ad$, this
parameterization does not restrict the available measurements
or require knowledge of the unknown discrepancy function.
Moreover, it provides a common inner-product representation
for the discrepancy signal and its noise covariance.
Specifically, in $\Hh=L^2(P_X,d^{-1})$, with
$\ip{u}{w}=\EP(uw/d)$,
\[
D_n(u/d)=\ip{u}{\Delta_n},
\quad
\Cov\{N_n(u/d),N_n(w/d)\}
\longrightarrow \ip{u}{w}.
\]
Thus, orthonormal measurement directions yield asymptotically
uncorrelated noise terms with unit limiting variance.

\subsubsection{Covariance with the trial-only estimator}
\label{app:trial-covariance}
We next derive the covariance between the discrepancy noise
and the trial-only estimator. Independence between the two
sources and across trial observations gives
\[
\begin{aligned}
&\Cov\left\{
\frac1{\sqrt n}\sum_{i=1}^n\varphi_{\RCT,i},
N_n(a)
\right\}
=-\Cov\left\{
\frac1{\sqrt n}\sum_{i=1}^n\varphi_{\RCT,i},
N_{n,0}(a)
\right\}\\
&=-\frac1n\sum_{i=1}^n
\Cov\left\{
\varphi_{\RCT,i},
\frac{(1-T_i)a(X_i)\varepsilon_{0,i}}
{1-e(X_i)}
\right\}\\
&=-E\left\{
\varphi_{\RCT}
\frac{(1-T)a(X)\varepsilon_0}{1-e(X)}
\right\}\\
&=-E\left[
\left\{
\mu_1(X)-\mu_0(X)-\tau
+\frac{T\varepsilon_1}{e(X)}
-\frac{(1-T)\varepsilon_0}{1-e(X)}
\right\}
\frac{(1-T)a(X)\varepsilon_0}{1-e(X)}
\right]\\
&=-\underbrace{
E\left\{
\frac{\{\mu_1(X)-\mu_0(X)-\tau\}(1-T)a(X)\varepsilon_0}
{1-e(X)}
\right\}}_{=:I_1}\\
&\quad-\underbrace{
E\left\{
\frac{T(1-T)a(X)\varepsilon_1\varepsilon_0}
{e(X)\{1-e(X)\}}
\right\}}_{=:I_2}
+\underbrace{
E\left\{
\frac{(1-T)^2a(X)\varepsilon_0^2}
{\{1-e(X)\}^2}
\right\}}_{=:I_3}.
\end{aligned}
\]

For the first term, since $E(\varepsilon_0\mid X,T=0)=0$,
\[
\begin{aligned}
I_1
&=E\left\{
\frac{\{\mu_1(X)-\mu_0(X)-\tau\}(1-T)a(X)\varepsilon_0}
{1-e(X)}
\right\}\\
&=\EP\left[
\frac{\{\mu_1(X)-\mu_0(X)-\tau\}a(X)}
{1-e(X)}
E\{(1-T)\varepsilon_0\mid X\}
\right]\\
&=\EP\left[
\frac{\{\mu_1(X)-\mu_0(X)-\tau\}a(X)}
{1-e(X)}
\{1-e(X)\}E(\varepsilon_0\mid X,T=0)
\right]\\
&=\EP\left[
\{\mu_1(X)-\mu_0(X)-\tau\}a(X)
E(\varepsilon_0\mid X,T=0)
\right]=0.
\end{aligned}
\]

For the second term, $T(1-T)=0$ gives
\[
\begin{aligned}
I_2
&=-E\left\{
\frac{T(1-T)a(X)\varepsilon_1\varepsilon_0}
{e(X)\{1-e(X)\}}
\right\}=0.
\end{aligned}
\]

For the third term, $(1-T)^2=1-T$ gives
\[
\begin{aligned}
I_3
&=E\left\{
\frac{(1-T)^2a(X)\varepsilon_0^2}
{\{1-e(X)\}^2}
\right\}=E\left\{
\frac{(1-T)a(X)\varepsilon_0^2}
{\{1-e(X)\}^2}
\right\}\\
&=E\left[
E\left\{
\left.
\frac{(1-T)a(X)\varepsilon_0^2}
{\{1-e(X)\}^2}
\right|X
\right\}
\right]\\
&=\EP\left[
\frac{a(X)}{\{1-e(X)\}^2}
E\{(1-T)\varepsilon_0^2\mid X\}
\right]\\
&=\EP\left[
\frac{a(X)}{\{1-e(X)\}^2}
\{1-e(X)\}
E(\varepsilon_0^2\mid X,T=0)
\right]\\
&=\EP\left\{
\frac{a(X)\sigma_0^2(X)}
{1-e(X)}
\right\}=\EP\{a(X)h(X)\},
\end{aligned}
\]
where $h(x)=\sigma_0^2(x)/\{1-e(x)\}$.

Combining the three contributions yields
\[
\begin{aligned}
\Cov\left\{
\frac1{\sqrt n}\sum_{i=1}^n\varphi_{\RCT,i},
N_n(a)
\right\}=\EP\{a(X)h(X)\}.
\end{aligned}
\]
Taking $a=u/d$ gives
\[
\begin{aligned}
\EP\{a(X)h(X)\}
=\EP\left\{\frac{u(X)h(X)}{d(X)}\right\}=\ip{h}{u}.
\end{aligned}
\]
Thus, the same inner product characterizes the discrepancy
signal, the measurement-noise covariance, and the covariance
with the trial-only estimator.

\subsubsection{Connection with efficient external-control borrowing}
\label{app:efficient-borrowing}

To connect the discrepancy measurements with existing
semiparametric efficiency theory, consider a fixed distribution
satisfying conditional mean agreement ($\mu_0=\mu_E$) without
structural calibration ($\Gg=\{0\}$). Subtracting $Z_{\Gg}(u)$
from $U$ introduces no bias, so minimizing MSE
reduces to minimizing variance. By the preceding
covariance calculations,
\[
\begin{aligned}
\Var\{U-Z_{\Gg}(u)\}
&=\Var(U)-2\Cov\{U,Z_{\Gg}(u)\}+\Var\{Z_{\Gg}(u)\}\\
&=V-2\ip{h}{u}+\nH{u}^2\\
&=V-\nH{h}^2+\{\nH{u}^2-2\ip{h}{u}+\nH{h}^2\}\\
&=V-\nH{h}^2+\nH{u-h}^2.
\end{aligned}
\]
Thus the minimum variance is $V-\nH{h}^2$, attained
at $u=h$. The corresponding optimal contrast weight is
\[
\begin{aligned}
a^*(x)
&=\frac{h(x)}{d(x)}
=\frac{\sigma_0^2(x)/\{1-e(x)\}}
{\sigma_0^2(x)/\{1-e(x)\}+\sigma_E^2(x)/\{\kappa q(x)\}}\\
&=\frac{\kappa q(x)\sigma_0^2(x)}
{\kappa q(x)\sigma_0^2(x)+\{1-e(x)\}\sigma_E^2(x)}\\
&=\frac{\kappa q(x)r(x)}
{1-e(x)+\kappa q(x)r(x)},
\end{aligned}
\]
where $r(x)=\sigma_0^2(x)/\sigma_E^2(x)$ is the
conditional variance ratio,
assuming $\sigma_E^2(x)>0$.

Under conditional mean agreement, $\varepsilon_E=Y^E-\mu_0(X^E)$, so by \eqref{eq:contrast} and the asymptotic linear representation
of $\widehat\tau_{\RCT}$,
\[
\begin{aligned}
&\quad\sqrt n\{\widehat\tau_{\RCT}-\widehat D_n(a;\mu_0)-\tau\}\\
&=\sqrt n\,\Pn(\varphi_{\RCT})
-\sqrt n\,\Qm\left(\frac{a\varepsilon_E}{q}\right)
+\sqrt n\,\Pn\left\{\frac{(1-T)a\varepsilon_0}{1-e}\right\}
+o_p(1)\\
&=\sqrt n\,\Pn\left\{
\mu_1-\mu_0-\tau+\frac{T\varepsilon_1}{e}
-\frac{(1-T)(1-a)\varepsilon_0}{1-e}
\right\}
-\sqrt n\,\Qm\left(\frac{a\varepsilon_E}{q}\right)+o_p(1)\\
&=\frac{1}{\sqrt n}\sum_{i=1}^{n+m}\Bigg[
(1-S_i)\left\{\mu_1(X_i)-\mu_0(X_i)-\tau
+\frac{T_i\varepsilon_{1,i}}{e(X_i)}\right\}\\
&\qquad-\left\{
\frac{(1-S_i)(1-T_i)\{1-a(X_i)\}}{1-e(X_i)}
+\frac{S_i a(X_i)}{\kappa_n q(X_i)}
\right\}\varepsilon_{0,i}\Bigg]+o_p(1)\\
&=\frac{\sqrt n}{n+m}\sum_{i=1}^{n+m}\varphi_{a,i}+o_p(1).
\end{aligned}
\]
Since $\kappa_n\to\kappa$ and
$n/(n+m)\to\Pr(S=0)=(1+\kappa)^{-1}$, the corresponding
pooled-data influence function is
\[
\begin{aligned}
\varphi_a
=\frac{1}{\Pr(S=0)}\Bigg[
&(1-S)\left\{\mu_1(X)-\mu_0(X)-\tau
+\frac{T\{Y-\mu_1(X)\}}{e(X)}\right\}\\
&-\left\{
\frac{(1-S)(1-T)\{1-a(X)\}}{1-e(X)}
+\frac{Sa(X)}{\kappa q(X)}
\right\}\{Y-\mu_0(X)\}
\Bigg].
\end{aligned}
\]

Substituting the variance-minimizing contrast weight
$a^*$ gives
\[
\begin{aligned}
\frac{1-a^*(x)}{1-e(x)}
&=\frac{1}{1-e(x)}
\left\{1-\frac{\kappa q(x)r(x)}
{1-e(x)+\kappa q(x)r(x)}\right\}
=\frac{1}{1-e(x)+\kappa q(x)r(x)},\\
\frac{a^*(x)}{\kappa q(x)}
&=\frac{1}{\kappa q(x)}
\frac{\kappa q(x)r(x)}{1-e(x)+\kappa q(x)r(x)}
=\frac{r(x)}{1-e(x)+\kappa q(x)r(x)}.
\end{aligned}
\]
Recall that the conditional trial-membership probability is
$\alpha(x)=\{1+\kappa q(x)\}^{-1}$, so that
$\kappa q(x)=\{1-\alpha(x)\}/\alpha(x)$. Hence
\[
\begin{aligned}
&\quad\frac{(1-S)(1-T)\{1-a^*(X)\}}{1-e(X)}
+\frac{Sa^*(X)}{\kappa q(X)}\\&=\frac{(1-S)(1-T)}{1-e(X)+\kappa q(X)r(X)}
+\frac{Sr(X)}{1-e(X)+\kappa q(X)r(X)}\\
&=\frac{(1-S)(1-T)+Sr(X)}
{1-e(X)+\kappa q(X)r(X)}\\
&=\frac{\alpha(X)\{(1-S)(1-T)+Sr(X)\}}
{\alpha(X)\{1-e(X)\}+\{1-\alpha(X)\}r(X)}.
\end{aligned}
\]
Consequently,
\[
\begin{aligned}
\varphi_{a^*}
=\frac{1}{\Pr(S=0)}\Bigg[
&(1-S)\left\{\mu_1(X)-\mu_0(X)-\tau
+\frac{T\{Y-\mu_1(X)\}}{e(X)}\right\}\\
&-\frac{\alpha(X)\{(1-S)(1-T)+Sr(X)\}}
{\alpha(X)\{1-e(X)\}+\{1-\alpha(X)\}r(X)}
\{Y-\mu_0(X)\}
\Bigg],
\end{aligned}
\]
which coincides with the efficient influence function in
Proposition~1 of \cite{Li2023Improving}. 
The corresponding efficiency bound on the root-$n$ scale is
$\Pr(S=0)E(\varphi_{a^*}^2)=V-\EP(h^2/d)=V-\nH{h}^2$.
Thus, under conditional mean agreement, the uncalibrated
variance-minimizing discrepancy adjustment recovers
semiparametrically efficient external-control borrowing.

\subsection{Equivalence of the two-source and pooled scores}\label{app:pooled}
Substitute $p(x)=\kappa q(x)/\{1-e(x)+\kappa q(x)\}$ into the definition of $D_{\mathrm{pool}}$:
\[
\begin{aligned}
D_{\mathrm{pool}}(x)&=p(x)\sigma_0^2(x)+\{1-p(x)\}\sigma_E^2(x)\\
&=\frac{\kappa q(x)\sigma_0^2(x)+\{1-e(x)\}\sigma_E^2(x)}{1-e(x)+\kappa q(x)}\\
&=\frac{\{1-e(x)\}\kappa q(x)}{1-e(x)+\kappa q(x)}
  \left\{\frac{\sigma_0^2(x)}{1-e(x)}+\frac{\sigma_E^2(x)}{\kappa q(x)}\right\}\\
&=\frac{\{1-e(x)\}\kappa q(x)}{1-e(x)+\kappa q(x)}d(x).
\end{aligned}
\]
The external and trial coefficients therefore satisfy, respectively,
\[
\begin{aligned}
\frac{1-p(x)}{D_{\mathrm{pool}}(x)}
&=\frac{1-e(x)}{1-e(x)+\kappa q(x)}
  \frac{1-e(x)+\kappa q(x)}{\{1-e(x)\}\kappa q(x)d(x)}
 =\frac1{\kappa q(x)d(x)},\\
\frac{p(x)}{D_{\mathrm{pool}}(x)}
&=\frac{\kappa q(x)}{1-e(x)+\kappa q(x)}
  \frac{1-e(x)+\kappa q(x)}{\{1-e(x)\}\kappa q(x)d(x)}
 =\frac1{\{1-e(x)\}d(x)}.
\end{aligned}
\]

Fix $j$ and abbreviate held-out evaluations by $\widehat u_i=\widehat d(X_i)\widehat a_j(X_i)$, $\widehat p_i=\widehat p(X_i)$, $\widehat\mu_i=\widehat\mu_0(X_i)$, and $\widehat D_i=\widehat D_{\mathrm{pool}}(X_i)$. Splitting the pooled sum by source gives
\[
\begin{aligned}
&\quad\frac1{\sqrt n}\sum_{i:T_i=0}\frac{\widehat u_i(S_i-\widehat p_i)(Y_i-\widehat\mu_i)}{\widehat D_i}\\
&=\frac1{\sqrt n}\left\{\sum_{b=1}^m\frac{\widehat u_b^E(1-\widehat p_b^E)(Y_b^E-\widehat\mu_b^E)}{\widehat D_b^E}
       -\sum_{i=1}^n\frac{(1-T_i)\widehat u_i\widehat p_i(Y_i-\widehat\mu_i)}{\widehat D_i}\right\}\\
&=\frac1{\sqrt n}\left\{\sum_{b=1}^m\frac{\widehat a_j(X_b^E)(Y_b^E-\widehat\mu_b^E)}{\kappa_n\widehat q(X_b^E)}
       -\sum_{i=1}^n\frac{(1-T_i)\widehat a_j(X_i)(Y_i-\widehat\mu_i)}{1-e(X_i)}\right\}\\
&=\sqrt n\,\widehat D_n(\widehat a_j;\widehat\mu_0,\widehat q)
 =\widehat Z_n(v_j).
\end{aligned}
\]
Thus \eqref{eq:pooled-score} and \eqref{eq:calibrated-score} are identical, including after a common linear transformation. 

\subsection{Gaussian risk and the linear oracle}\label{app:linear-oracle}
In \eqref{eq:finite}, set $\delta(\mathbf Z)=\bfh^\top \mathbf Z-c(\mathbf Z)$. Independence and centering of $\xi$ give
\[
\begin{aligned}
E_{\bff}\{U-c(\mathbf Z)-\theta\}^2
&=E_{\bff}\{\bfh^\top\bfeps+\sqrt{v_{\Gg}}\,\xi-c(\mathbf Z)\}^2\\
&=E_{\bff}\{\bfh^\top\bfeps-c(\mathbf Z)\}^2
 +v_{\Gg} E(\xi^2)+2\sqrt{v_{\Gg}}\,
 E_{\bff}\!\left[\{\bfh^\top\bfeps-c(\mathbf Z)\}\xi\right]\\
&=v_{\Gg}+E_{\bff}\{\bfh^\top\bfeps-c(\mathbf Z)\}^2\\
&=v_{\Gg}+E_{\bff}\{\bfh^\top(\mathbf Z-\bff)-c(\mathbf Z)\}^2\\
&=v_{\Gg}+E_{\bff}\{\delta(\mathbf Z)-\bfh^\top\bff\}^2.
\end{aligned}
\]
This establishes \eqref{eq:risk}.

For a linear rule $\delta(\mathbf Z)=\mathbf a^\top \mathbf Z$,
\[
\begin{aligned}
R_{\bff}(c)
&=v_{\Gg}+\underbrace{\|\mathbf a\|^2}_{\text{Variance}}
  +\underbrace{\{(\mathbf a-\bfh)^\top\bff\}^2}_{\text{Squared bias}}.
\end{aligned}
\]
Writing $\mathbf C=\mathbf C_{s,\Pi}$, the maximum
squared bias over $\Ff_{\rho,s}^\Pi$ is
\[
\begin{aligned}
\sup_{\bff\in\Ff_{\rho,s}^\Pi}
\{(\mathbf a-\bfh)^\top\bff\}^2
&=\rho^2\sup_{\|\mathbf t\|\leq1}
\{(\mathbf a-\bfh)^\top\mathbf C^{1/2}\mathbf t\}^2\\
&=\rho^2\sup_{\|\mathbf t\|\leq1}
\{\mathbf t^\top\mathbf C^{1/2}(\mathbf a-\bfh)\}^2\\
&=\rho^2\|\mathbf C^{1/2}(\mathbf a-\bfh)\|^2\\
&=\rho^2(\mathbf a-\bfh)^\top\mathbf C(\mathbf a-\bfh).
\end{aligned}
\]
The third equality follows from Cauchy--Schwarz,
with equality attained when $\mathbf t$ is proportional
to $\mathbf C^{1/2}(\mathbf a-\bfh)$, provided this vector
is nonzero. 

It follows that the worst-case risk is $v_{\Gg}+\|\mathbf a\|^2+\rho^2(\mathbf a-\bfh)^\top\mathbf C(\mathbf a-\bfh)$. Write $\mathbf A_\rho=I_K+\rho^2\mathbf C$ and $\mathbf a_* =\mathbf A_\rho^{-1}\rho^2\mathbf C\bfh$. Completion of the square gives
\[
\begin{aligned}
\|\mathbf a\|^2+\rho^2(\mathbf a-\bfh)^\top\mathbf C(\mathbf a-\bfh) &=\mathbf a^\top\mathbf A_\rho\mathbf a-2\mathbf a^\top\rho^2\mathbf C\bfh+\rho^2\bfh^\top\mathbf C\bfh\\
&=(\mathbf a-\mathbf a_*)^\top\mathbf A_\rho(\mathbf a-\mathbf a_*)
  +\rho^2\bfh^\top\mathbf C\bfh-\bfh^\top\rho^2\mathbf C\mathbf A_\rho^{-1}\rho^2\mathbf C\bfh\\
&=(\mathbf a-\mathbf a_*)^\top\mathbf A_\rho(\mathbf a-\mathbf a_*)
  +\bfh^\top\rho^2\mathbf C\mathbf A_\rho^{-1}\bfh\\
&=(\mathbf a-\mathbf a_*)^\top\mathbf A_\rho(\mathbf a-\mathbf a_*)
  +\|\bfh\|^2-\bfh^\top\mathbf A_\rho^{-1}\bfh.
\end{aligned}
\]
The penultimate equality uses commutation of $\mathbf C$ and $\mathbf A_\rho^{-1}$, and the last uses $\rho^2\mathbf C\mathbf A_\rho^{-1}=I_K-\mathbf A_\rho^{-1}$. Minimization over $\mathbf a$ gives $r_{\rho,s}^{\mathrm{lin}}(\Pi)
=V-\bfh^\top(I_K+\rho^2\mathbf C_{s,\Pi})^{-1}\bfh$.

\subsection{Gaussian integration for the correction sieve}
\label{app:gaussian-integration}

The correction sieve in Section~\ref{sec:correction}
requires the cross moments between the trial-estimator
noise and the basis functions, as well as their
pairwise second moments. We derive these quantities
using Gaussian integration.

Let $\varphi_K$ be the standard Gaussian density and
$\bm\Sigma_{\bm\Lambda}=(I_K+\bm\Lambda)^{-1}$. Completing the
square gives
\[
\begin{aligned}
(\bfz-\bff)^\top(\bfz-\bff)
      +\bfz^\top\bm\Lambda\bfz&=\bfz^\top(I_K+\bm\Lambda)\bfz
  -2\bff^\top\bfz+\bff^\top\bff\\
&=\bfz^\top\bm\Sigma_{\bm\Lambda}^{-1}\bfz
  -2\bff^\top\bfz+\bff^\top\bff\\
&=(\bfz-\bm\Sigma_{\bm\Lambda}\bff)^\top
  \bm\Sigma_{\bm\Lambda}^{-1}
  (\bfz-\bm\Sigma_{\bm\Lambda}\bff)
  +\bff^\top\bff-\bff^\top\bm\Sigma_{\bm\Lambda}\bff\\
&=(\bfz-\bm\Sigma_{\bm\Lambda}\bff)^\top
  \bm\Sigma_{\bm\Lambda}^{-1}
  (\bfz-\bm\Sigma_{\bm\Lambda}\bff)
  +\bff^\top(I_K-\bm\Sigma_{\bm\Lambda})\bff.
\end{aligned}
\]

Let $\varphi_{\bm\Sigma_{\bm\Lambda}}$ denote the density
of $N_K(\mathbf0,\bm\Sigma_{\bm\Lambda})$ (recall that $\mathbf Z\sim N_K(\mathbf f,I_K)$), and let
$\widetilde{\mathbf Z}_{\bm\Lambda}\sim
N_K(\bm\Sigma_{\bm\Lambda}\bff,\bm\Sigma_{\bm\Lambda})$.
Since
$|\bm\Sigma_{\bm\Lambda}|^{1/2}
=|I_K+\bm\Lambda|^{-1/2}$,
the completed square yields
\begin{equation}\label{eq:gaussian-tilting}
\begin{aligned}
E_{\bff}\{F(\mathbf Z)e^{-\mathbf Z^\top\bm\Lambda \mathbf Z/2}\}
&=\int F(\bfz)e^{-\bfz^\top\bm\Lambda\bfz/2}
  \varphi_K(\bfz-\bff)\,d\bfz\\
&=(2\pi)^{-K/2}\int F(\bfz)
  e^{-\{(\bfz-\bff)^\top(\bfz-\bff)
  +\bfz^\top\bm\Lambda\bfz\}/2}\,d\bfz\\
&=(2\pi)^{-K/2}
  e^{-\bff^\top(I_K-\bm\Sigma_{\bm\Lambda})\bff/2}
  \int F(\bfz)
  e^{-(\bfz-\bm\Sigma_{\bm\Lambda}\bff)^\top
  \bm\Sigma_{\bm\Lambda}^{-1}
  (\bfz-\bm\Sigma_{\bm\Lambda}\bff)/2}\,d\bfz\\
&=|\bm\Sigma_{\bm\Lambda}|^{1/2}
  e^{-\bff^\top(I_K-\bm\Sigma_{\bm\Lambda})\bff/2}
  \int F(\bfz)
  \varphi_{\bm\Sigma_{\bm\Lambda}}
  (\bfz-\bm\Sigma_{\bm\Lambda}\bff)\,d\bfz\\
&=|I_K+\bm\Lambda|^{-1/2}
  e^{-\bff^\top(I_K-\bm\Sigma_{\bm\Lambda})\bff/2}
  E\{F(\widetilde{\mathbf Z}_{\bm\Lambda})\}\\
&=\chi_{\bm\Lambda}(\bff)
  E\{F(\widetilde{\mathbf Z}_{\bm\Lambda})\},
\end{aligned}
\end{equation}
where
$\chi_{\bm\Lambda}(\bff)
=|I_K+\bm\Lambda|^{-1/2}
\exp\{-\bff^\top(I_K-\bm\Sigma_{\bm\Lambda})\bff/2\}$.

For the first identity in \eqref{eq:gaussian-moments},
take
$F(\bfz)=\bfh^\top(\bfz-\bff)\bm\alpha^\top\bfz$.
Since
$E(\widetilde{\mathbf Z}_{\bm\Lambda})=\bm\Sigma_{\bm\Lambda}\bff$
and
$E(\widetilde{\mathbf Z}_{\bm\Lambda}\widetilde{\mathbf Z}_{\bm\Lambda}^\top)
=\bm\Sigma_{\bm\Lambda}+
\bm\Sigma_{\bm\Lambda}\bff\bff^\top\bm\Sigma_{\bm\Lambda}$,
\[
\begin{aligned}
E_{\bff}\{\bfh^\top(\mathbf Z-\bff)
  g_{\bm\Lambda,\bm\alpha}(\mathbf Z)\}&=E_{\bff}\{\bfh^\top(\mathbf Z-\bff)
  (\bm\alpha^\top \mathbf Z)e^{-\mathbf Z^\top\bm\Lambda \mathbf Z/2}\}\\
&=\chi_{\bm\Lambda}(\bff)\,\bfh^\top
  E\{(\widetilde{\mathbf Z}_{\bm\Lambda}-\bff)
  \widetilde{\mathbf Z}_{\bm\Lambda}^\top\}\bm\alpha\\
&=\chi_{\bm\Lambda}(\bff)\,\bfh^\top
  \{E(\widetilde{\mathbf Z}_{\bm\Lambda}
  \widetilde{\mathbf Z}_{\bm\Lambda}^\top)
  -\bff E(\widetilde{\mathbf Z}_{\bm\Lambda})^\top\}
  \bm\alpha\\
&=\chi_{\bm\Lambda}(\bff)\,\bfh^\top
  \{\bm\Sigma_{\bm\Lambda}
  +\bm\Sigma_{\bm\Lambda}\bff\bff^\top\bm\Sigma_{\bm\Lambda}
  -\bff(\bm\Sigma_{\bm\Lambda}\bff)^\top\}\bm\alpha\\
&=\chi_{\bm\Lambda}(\bff)
  \{\bfh^\top\bm\Sigma_{\bm\Lambda}\bm\alpha
  -(\bm\alpha^\top\bm\Sigma_{\bm\Lambda}\bff)
  \bfh^\top(I_K-\bm\Sigma_{\bm\Lambda})\bff\}.
\end{aligned}
\]

For the second identity, applying
\eqref{eq:gaussian-tilting} and using
$E(WW^\top)=\Cov(W)+E(W)E(W)^\top$ gives
\[
\begin{aligned}
E_{\bff}\{g_{\bm\Lambda,\bm\alpha}(\mathbf Z)
  g_{\bm\Gamma,\bm\beta}(\mathbf Z)\}&=E_{\bff}\{(\bm\alpha^\top \mathbf Z)
  (\bm\beta^\top \mathbf Z)
  e^{-\mathbf Z^\top(\bm\Lambda+\bm\Gamma)\mathbf Z/2}\}\\
&=\chi_{\bm\Lambda+\bm\Gamma}(\bff)\,\bm\alpha^\top
  E(\widetilde{\mathbf Z}_{\bm\Lambda+\bm\Gamma}
  \widetilde{\mathbf Z}_{\bm\Lambda+\bm\Gamma}^\top)\bm\beta\\
&=\chi_{\bm\Lambda+\bm\Gamma}(\bff)\,\bm\alpha^\top
  \{\bm\Sigma_{\bm\Lambda+\bm\Gamma}
  +\bm\Sigma_{\bm\Lambda+\bm\Gamma}\bff\bff^\top
  \bm\Sigma_{\bm\Lambda+\bm\Gamma}\}\bm\beta\\
&=\chi_{\bm\Lambda+\bm\Gamma}(\bff)
  \{\bm\alpha^\top\bm\Sigma_{\bm\Lambda+\bm\Gamma}\bm\beta
  +(\bm\alpha^\top\bm\Sigma_{\bm\Lambda+\bm\Gamma}\bff)
  (\bm\beta^\top\bm\Sigma_{\bm\Lambda+\bm\Gamma}\bff)\}.
\end{aligned}
\]
These calculations establish
\eqref{eq:gaussian-moments}.

Finally, write
$c_{\bfeta}(\mathbf Z)=\sum_{j=1}^J\eta_jg_j(\mathbf Z)$,
and define
\[
\begin{aligned}
\ell_j(\bff)
&=E_{\bff}\{\bfh^\top(\mathbf Z-\bff)g_j(\mathbf Z)\},\\
\Omega_{jj'}(\bff)
&=E_{\bff}\{g_j(\mathbf Z)g_{j'}(\mathbf Z)\}.
\end{aligned}
\]
Using the risk identity \eqref{eq:risk},
$E_{\bff}\{(\mathbf Z-\bff)(\mathbf Z-\bff)^\top\}=I_K$,
and $c_{\bfeta}(\mathbf Z)=\sum_j\eta_jg_j(\mathbf Z)$,
we obtain
\[
\begin{aligned}
R_{\bff}(c_{\bfeta})
&=v_{\Gg}+
  E_{\bff}\{\bfh^\top(\mathbf Z-\bff)-c_{\bfeta}(\mathbf Z)\}^2\\
&=v_{\Gg}+E_{\bff}\{\bfh^\top(\mathbf Z-\bff)\}^2
  -2E_{\bff}\{\bfh^\top(\mathbf Z-\bff)c_{\bfeta}(\mathbf Z)\}
  +E_{\bff}\{c_{\bfeta}(\mathbf Z)^2\}\\
&=v_{\Gg}+\bfh^\top
  E_{\bff}\{(\mathbf Z-\bff)(\mathbf Z-\bff)^\top\}\bfh
  -2E_{\bff}\{\bfh^\top(\mathbf Z-\bff)c_{\bfeta}(\mathbf Z)\}
  +E_{\bff}\{c_{\bfeta}(\mathbf Z)^2\}\\
&=v_{\Gg}+\|\bfh\|^2
  -2E_{\bff}\left\{\bfh^\top(\mathbf Z-\bff)
  \sum_j\eta_jg_j(\mathbf Z)\right\}
  +E_{\bff}\left\{\left(\sum_j\eta_jg_j(\mathbf Z)\right)^2\right\}\\
&=V
  -2E_{\bff}\left\{\sum_j\eta_j
  \bfh^\top(\mathbf Z-\bff)g_j(\mathbf Z)\right\}
  +E_{\bff}\left\{\sum_{j,j'}
  \eta_j\eta_{j'}g_j(\mathbf Z)g_{j'}(\mathbf Z)\right\}\\
&=V
  -2\sum_j\eta_j
  E_{\bff}\{\bfh^\top(\mathbf Z-\bff)g_j(\mathbf Z)\}
  +\sum_{j,j'}\eta_j\eta_{j'}
  E_{\bff}\{g_j(\mathbf Z)g_{j'}(\mathbf Z)\}\\
&=V-2\sum_j\eta_j\ell_j(\bff)
  +\sum_{j,j'}\eta_j\eta_{j'}\Omega_{jj'}(\bff)\\
&=V-2\bm\ell(\bff)^\top\bfeta
  +\bfeta^\top\bm\Omega(\bff)\bfeta,
\end{aligned}
\]
where $V=v_{\Gg}+\|\bfh\|^2$.
This proves \eqref{eq:quadratic-risk}.

Moreover, for every $\mathbf t\in\R^J$,
\[
\begin{aligned}
\mathbf t^\top\bm\Omega(\bff)\mathbf t
&=\sum_{j,j'}t_jt_{j'}
  E_{\bff}\{g_j(\mathbf Z)g_{j'}(\mathbf Z)\}=E_{\bff}\left\{
  \left(\sum_jt_jg_j(\mathbf Z)\right)^2
  \right\}\geq0.
\end{aligned}
\]
Thus $\bm\Omega(\bff)$ is positive semidefinite,
and the risk in \eqref{eq:quadratic-risk} is
convex in $\bfeta$.

\subsection{KL-based discrepancy class for binary outcomes}\label{app:binary}
For binary outcomes, we may use Kullback--Leibler (KL) divergence to bound local misspecification from the reference external-outcome distribution, which provides an alternative to RKHS-based restrictions that does not require smoothness of $f$ \citep{Bonhomme2022Minimizing,Rieder1994Robust}.
Let $p_E(x)=\mu_0(x)+g(x)$ denote the reference external-control outcome probability, bounded away from zero and one.
Holding the trial law fixed, consider the
local logit perturbation
\begin{equation}\label{eq:binary-tilt}
p_{E,n}(x)=\expit\!\left\{\logit p_E(x)+\frac{\rho s_E(x)}{\sqrt n}\right\},
\end{equation}
where $s_E$ is bounded and
$\EQ\{p_E(X)[1-p_E(X)]s_E(X)^2\}\leq1$.
This constraint bounds the Fisher information
of the perturbation direction, so that $\rho$ controls
the magnitude of the local misspecification. The resulting
local discrepancy class has operator
\begin{equation}\label{eq:kl-operator}
(C_{\KL}u)(x)=\frac{p_E(x)\{1-p_E(x)\}}{q(x)d(x)}u(x).
\end{equation}
The calculations below give the local mean and KL expansions and establish
$\Ff_\rho^{\KL}=\rho C_{\KL}^{1/2}B_{\Hh}$.

We derive the local discrepancy class induced by
the binary-outcome perturbation \eqref{eq:binary-tilt},
and establish the KL-information interpretation of the
operator $C_{\KL}$ in \eqref{eq:kl-operator}.

Let $v_E(x)=p_E(x)\{1-p_E(x)\}$ and
$t_n(x)=\rho s_E(x)/\sqrt n$. For fixed $\rho$
and bounded $s_E$, Taylor expansion of
\eqref{eq:binary-tilt} gives
\[
\begin{aligned}
p_{E,n}(x)-p_E(x)
&=\expit\{\logit p_E(x)+t_n(x)\}-p_E(x)\\
&=v_E(x)t_n(x)+O\{t_n(x)^2\}\\
&=n^{-1/2}\rho v_E(x)s_E(x)+O(n^{-1}).
\end{aligned}
\]
Since $p_E=\mu_0+g$ and the trial law is fixed,
comparison with \eqref{eq:model} identifies
$f(x)=\rho v_E(x)s_E(x)$, with the fixed
structural discrepancy $g$ unchanged.

The constraint $\EQ(v_Es_E^2)\leq1$ has a
Fisher-information interpretation. Consider the
path
$p_{E,\lambda}(x)=
\expit\{\logit p_E(x)+\lambda s_E(x)\}$.
For a binary external outcome $Y^E$, its conditional
log-likelihood is
$\ell_\lambda(y,x)
=y\log p_{E,\lambda}(x)
+(1-y)\log\{1-p_{E,\lambda}(x)\}$.
Since
$\partial_\lambda p_{E,\lambda}
=s_Ep_{E,\lambda}(1-p_{E,\lambda})$,
the score at $\lambda=0$ and its Fisher information
are
\[
\begin{aligned}
\dot\ell_0(y,x)
&=s_E(x)\{y-p_E(x)\},\\
I_E(s_E)
&=\EQ\!\left[
  E\{\dot\ell_0(Y^E,X)^2\mid X\}\right]\\
&=\EQ\{v_E(X)s_E(X)^2\}.
\end{aligned}
\]
The score constraint therefore defines a
unit Fisher-information ball for the perturbation
direction $s_E$, so that $\rho$ determines the
size of the local misspecification. As shown below,
this normalization bounds the limiting
KL divergence by $\rho^2/2$ and
induces a corresponding uncertainty class for $f$.

To calculate the KL divergence, fix $x$, write
$t=t_n(x)$, and define
$b_x(t)=\log\{1-p_E(x)+p_E(x)e^t\}$.
By the logit perturbation \eqref{eq:binary-tilt},
\[
\begin{aligned}
p_{E,n}(x)
&=\frac{p_E(x)e^t}{1-p_E(x)+p_E(x)e^t}
 =p_E(x)e^{t-b_x(t)},\\
1-p_{E,n}(x)
&=\frac{1-p_E(x)}{1-p_E(x)+p_E(x)e^t}
 =\{1-p_E(x)\}e^{-b_x(t)}.
\end{aligned}
\]
Taking logarithms gives
$\log\{p_{E,n}(x)/p_E(x)\}=t-b_x(t)$ and
$\log[\{1-p_{E,n}(x)\}/\{1-p_E(x)\}]=-b_x(t)$.

Differentiating $b_x(t)$ yields
\[
\begin{aligned}
b_x'(t)
&=\frac{p_E(x)e^t}
       {1-p_E(x)+p_E(x)e^t},\\
b_x''(t)
&=\frac{p_E(x)\{1-p_E(x)\}e^t}
       {\{1-p_E(x)+p_E(x)e^t\}^2}.
\end{aligned}
\]
Thus $b_x'(t)=p_{E,n}(x)$ when $t=t_n(x)$,
and $b_x(0)=0$, $b_x'(0)=p_E(x)$,
and $b_x''(0)=v_E(x)$. Taylor expansion
around $t=0$ gives
\[
\begin{aligned}
b_x'(t)
&=b_x'(0)+b_x''(0)t+O(t^2)=p_E(x)+v_E(x)t+O(t^2),\\
b_x(t)
&=b_x(0)+b_x'(0)t+\tfrac12b_x''(0)t^2
  +O(|t|^3)=p_E(x)t+\tfrac12v_E(x)t^2+O(|t|^3).
\end{aligned}
\]

Substituting the log probability ratios and
Taylor expansions into the Bernoulli KL divergence,
we obtain
\[
\begin{aligned}
&\quad\KL\{\mathrm{Bern}(p_{E,n}(x)),\mathrm{Bern}(p_E(x))\}\\
&=p_{E,n}(x)\log\frac{p_{E,n}(x)}{p_E(x)}
 +\{1-p_{E,n}(x)\}\log\frac{1-p_{E,n}(x)}{1-p_E(x)}\\
&=p_{E,n}(x)\{t-b_x(t)\}
 -\{1-p_{E,n}(x)\}b_x(t)\\
&=t b_x'(t)-b_x(t)\\
&=t\{p_E(x)+v_E(x)t+O(t^2)\}
 -\{p_E(x)t+\tfrac12v_E(x)t^2+O(|t|^3)\}\\
&=\tfrac12v_E(x)t^2+O(|t|^3).
\end{aligned}
\]

Because $t_n(x)=O(n^{-1/2})$ uniformly,
the remainder is $O(n^{-3/2})$.
Consequently,
\[
\begin{aligned}
n\EQ\{\KL(\mathrm{Bern}(p_{E,n}),\mathrm{Bern}(p_E))\}
&=\frac{\rho^2}{2}\EQ(v_Es_E^2)+O(n^{-1/2})\\
&\longrightarrow\frac{\rho^2}{2}I_E(s_E)
 \leq\frac{\rho^2}{2}.
\end{aligned}
\]

We now express the Fisher-information constraint directly
in terms of the local discrepancy $f$. For $\rho>0$, substituting
$s_E=f/(\rho v_E)$ gives
$\EQ(f^2/v_E)=\rho^2\EQ(v_Es_E^2)\leq\rho^2$.
To write this restriction in the Hilbert space
$\Hh=L^2(P_X,d^{-1})$, recall that
$q=dQ_X/dP_X$ and that $C_{\KL}$ in
\eqref{eq:kl-operator} is multiplication by
$v_E/(qd)$. By the weighted Hilbert-space norm and
change of measure,
\[
\begin{aligned}
\nH{C_{\KL}^{-1/2}f}^2
&=\EP\!\left\{\frac1{d(X)}
  \frac{q(X)d(X)f(X)^2}{v_E(X)}\right\}\\
&=\EP\!\left\{\frac{q(X)f(X)^2}{v_E(X)}\right\}\\
&=\EQ\!\left\{\frac{f(X)^2}{v_E(X)}\right\}
 =\rho^2\EQ(v_Es_E^2)\leq\rho^2.
\end{aligned}
\]
For $\rho>0$, setting
$w=\rho^{-1}C_{\KL}^{-1/2}f$ gives
$\nH w\leq1$ and $f=\rho C_{\KL}^{1/2}w$.
Since bounded scores are dense in the
corresponding weighted $L^2$ ball, the closure
of the admissible local directions is
$\Ff_\rho^{\KL}=\rho C_{\KL}^{1/2}B_{\Hh}$;
at $\rho=0$ it reduces to $\{0\}$.

\subsection{Selected RKHS ellipsoids}
\label{app:selected-ellipsoids}

Let $u_1,\ldots,u_K$ be an orthonormal basis of
$\mathcal V\subseteq\Gg^\perp$, with orthogonal projection
$\Pi$. Since $Q_{\Gg}u_i=u_i$, the entries of the selected
class matrix can be expressed using the kernel integral
representation of $C_s$ as
\[
\begin{aligned}
(\mathbf C_{s,\Pi})_{ii'}
&=\ip{u_i}{C_s^{\Gg}u_{i'}}
=\ip{Q_{\Gg}u_i}{C_sQ_{\Gg}u_{i'}}
=\ip{u_i}{C_su_{i'}}\\
&=\int_{\mathcal X}
\frac{u_i(x)(C_su_{i'})(x)}{d(x)}\,dP_X(x)\\
&=\int_{\mathcal X}\frac{u_i(x)}{d(x)}
\left\{\int_{\mathcal X}
\frac{k_s(x,x')u_{i'}(x')}{d(x')}\,dP_X(x')
\right\}dP_X(x)\\
&=\iint_{\mathcal X\times\mathcal X}
\frac{u_i(x)k_s(x,x')u_{i'}(x')}
{d(x)d(x')}\,dP_X(x)\,dP_X(x')\\
&=\iint_{\mathcal X\times\mathcal X}
\frac{u_i(x)k_s(x,x')u_{i'}(x')}
{q(x)d(x)q(x')d(x')}\,dQ_X(x)\,dQ_X(x')\\
&=E_{Q_X\otimes Q_X}\left[
\frac{u_i(X)k_s(X,X')u_{i'}(X')}
{q(X)d(X)q(X')d(X')}\right],
\end{aligned}
\]
Since $C_s^{\Gg}$ is positive
semidefinite, so is $\mathbf C_{s,\Pi}$.

By the ellipsoid representation
$\Ff_{\rho,s}^{\Pi}
=\rho\mathbf C_{s,\Pi}^{1/2}B_{\R^K}$,
we have the equivalence
\[
\bff\in\Ff_{\rho,s}^{\Pi}
\quad\Longleftrightarrow\quad
\bff\in\operatorname{ran}(\mathbf C_{s,\Pi}),\qquad
\bff^\top\mathbf C_{s,\Pi}^{\dagger}\bff\le\rho^2,
\]
where $\dagger$ denotes the Moore--Penrose pseudoinverse.
Thus, the smallest admissible radius is
\(
\rho_s(\bff)
=\sqrt{\bff^\top\mathbf C_{s,\Pi}^{\dagger}\bff}.
\)
When $\mathbf C_{s,\Pi}\succ0$, the pseudoinverse reduces to the ordinary inverse.
Since $r_{\rho,s}(\Pi)$ is nondecreasing in $\rho$,
the smallest admissible radius maximizes the
oracle-relative risk over all admissible radii
for each fixed $(\bff,s)$, establishing
\eqref{eq:profiling}.

\section{Estimation and Computation}
\label{app:implementation}

\subsection{Cross-fitting and nuisance estimation}\label{app:impl-nuisance}
We split the trial and external samples separately into $R$ folds. Let $\mathbb P_r$
and $\mathbb Q_r$ denote empirical averages over the $n_r$ trial observations
$(X,T,Y)$ and $m_r$ external controls $(X^E,Y^E)$ in evaluation fold $r$.
The index $-r$ denotes the complementary training observations. Write
$p_r=n_r/n$ and choose folds so that $p_r$ and $m_r/m$ have the same positive
limit. The nuisance functions are fitted on the training observations.

For each group $A\in\{0,1,E\}$, we may fit the conditional mean
$\widehat\mu_{A,r}$ and second moment $\widehat m_{2,A,r}$ by kernel ridge
regression for continuous outcomes. For binary outcomes, we may fit the mean by
kernel logistic regression. We then use variances
\[
 \widehat\sigma_{A,r}^2(x)=
 \begin{cases}
 [\widehat m_{2,A,r}(x)-\widehat\mu_{A,r}(x)^2]_+, & \text{continuous outcome},\\
 \widehat\mu_{A,r}(x)\{1-\widehat\mu_{A,r}(x)\}, & \text{binary outcome}.
 \end{cases}
\]

On the unweighted pooled training sample, we fit the
external-membership probability $\widehat p_{E,r}(x)$ by kernel logistic
regression. With training sample ratio $\kappa_{-r}=(m-m_r)/(n-n_r)$, the
density ratio estimate is $\widehat q_r(x)=\kappa_{-r}^{-1}\widehat p_{E,r}(x)/
\{1-\widehat p_{E,r}(x)\}$. For known
trial treatment probability $e(x)$, we compute the fitted functions
\[
 \widehat h_r(x)=\frac{\widehat\sigma_{0,r}^2(x)}{1-e(x)},
 \qquad
 \widehat d_r(x)=\widehat h_r(x)+
       \frac{\widehat\sigma_{E,r}^2(x)}{\kappa_{-r}\widehat q_r(x)}.
\]

Write $\widehat m_r(x)=\widehat\mu_{1,r}(x)-\widehat\mu_{0,r}(x)$. The
trial variance entering the training-fold Gaussian experiment is estimated by
\[
 \widehat V_r=\operatorname{Var}_{\mathbb P_{-r}}\{\widehat m_r(X)\}
      +\mathbb P_{-r}\!\left[
         \frac{\widehat\sigma_{1,r}^2(X)}{e(X)}
        +\frac{\widehat\sigma_{0,r}^2(X)}{1-e(X)}\right].
\]

The trial-only estimate is
$\widehat\tau_{\mathrm{RCT}}=\sum_r p_r\mathbb P_r\{\widehat\psi_r(X,T,Y)\}$,
with held-out contribution
\[
 \widehat\psi_r(X,T,Y)=\widehat m_r(X)
   +\frac{T\{Y-\widehat\mu_{1,r}(X)\}}{e(X)}
   -\frac{(1-T)\{Y-\widehat\mu_{0,r}(X)\}}{1-e(X)} .
\]

\subsection{Kernel-based configurations}
\label{app:impl-kernels}

On the external training sample, define
\[
\widehat{\mathbf M}_{-r}
=\mathbb Q_{-r}\left[
\frac{\boldsymbol\phi(X^E)\boldsymbol\phi(X^E)^\top}
{\widehat q_r(X^E)\widehat d_r(X^E)}
\right].
\]
When $\widehat{\mathbf M}_{-r}$ is nonsingular, the
training-fold empirical projection onto
$\mathcal G^\perp$ is
\[
(\widehat Q_{-r}w)(x)
=w(x)-\boldsymbol\phi(x)^\top\widehat{\mathbf M}_{-r}^{-1}
\mathbb Q_{-r}\left[
\frac{\boldsymbol\phi(X^E)w(X^E)}
{\widehat q_r(X^E)\widehat d_r(X^E)}
\right].
\]
In particular, we compute $\widehat h_{\mathcal G,r}
=\widehat Q_{-r}\widehat h_r$.

To approximate the projected discrepancy classes
$Q_{\mathcal G}\mathcal F_{\rho,s}$ in the Gaussian minimax
games, we use linear combinations of kernel sections,
whose span over $\mathcal X$ is dense in $\mathcal K_s$
by the reproducing property. 

At approximation level $j$,
we choose $p=p_j$ distinct landmarks $x_1,\ldots,x_p$,
common to the kernels $k_s$. Define
$\mathbf k_{s,p}(x)=(k_s(x,x_\ell))_{\ell=1}^p$ and
$\mathbf K_{s,p}=(k_s(x_\ell,x_{\ell'}))_{\ell,\ell'=1}^p$.
Suppose $\mathbf K_{s,p}\succ0$, with Cholesky factorization
$\mathbf K_{s,p}=\mathbf L_{s,p}\mathbf L_{s,p}^\top$.
Since $\mathbf K_{s,p}$ is the RKHS Gram matrix of the
kernel sections, $\boldsymbol\psi_{s,p}
=\mathbf L_{s,p}^{-1}\mathbf k_{s,p}$ forms an orthonormal
basis for their span in $\mathcal K_s$. In this basis,
the unit RKHS norm constraint reduces to $\|\mathbf z\|\le1$.
For $\mathbf z\in B_{\mathbb R^p}$, define the population
and fitted projected configurations
\begin{equation}\label{eq:impl-kernel-configurations}
\begin{aligned}
\nu_{s,p}(\mathbf z)
&=Q_{\mathcal G}\{
\boldsymbol\psi_{s,p}(\cdot)^\top\mathbf z\},\qquad
\widehat\nu_{s,p,r}(\mathbf z)
=\widehat Q_{-r}\{
\boldsymbol\psi_{s,p}(\cdot)^\top\mathbf z\}.
\end{aligned}
\end{equation}

We choose finite kernel and radius grids $\mathcal S_j$ and
$\mathcal R_j\subset[0,\infty)$, and a finite symmetric
coefficient grid $\mathcal Z_j\subseteq B_{\mathbb R^p}$,
with $0\in\mathcal R_j$ and $\mathbf0\in\mathcal Z_j$.
For each $(\rho,s)\in\mathcal R_j\times\mathcal S_j$, construct
the finite discrepancy class
\begin{equation}\label{eq:impl-configurations}
\widehat{\mathcal F}_{\rho,s}^{(j)}
=\left\{
t\,\widehat\nu_{s,p,r}(\mathbf z):
t\in\mathcal R_j\cap[0,\rho],\
\mathbf z\in\mathcal Z_j
\right\}.
\end{equation}
The restriction $t\in\mathcal R_j\cap[0,\rho]$
ensures that the RKHS radius constraint is satisfied
and the finite classes are nested in $\rho$.

\subsection{Joint minimax-gradient selection}
\label{app:impl-games}

For each fold $r$, enumerate the distinct configurations in the
union of the classes in \eqref{eq:impl-configurations} as
$\widehat\nu_1,\ldots,\widehat\nu_N$. The fitted Gram matrix and values
of the borrowing-bias functional are
\[
\Gamma_{ii'}
=\mathbb Q_{-r}\left[
\frac{\widehat\nu_i(X^E)\widehat\nu_{i'}(X^E)}
{\widehat q_r(X^E)\widehat d_r(X^E)}\right],
\qquad
\beta_i
=\mathbb Q_{-r}\left[
\frac{\widehat h_{\Gg,r}(X^E)\widehat\nu_i(X^E)}
{\widehat q_r(X^E)\widehat d_r(X^E)}\right].
\]

Since measurements orthogonal to the configuration span
contain no information about the candidate discrepancies,
we consider the observation vector
\(
\mathbf Z
=\bigl(Z_{\mathcal G}(\widehat \nu_1),\ldots,
Z_{\mathcal G}(\widehat \nu_N)\bigr)^\top
\). Under discrepancy $f=\widehat\nu_i$, we have $\mathbf Z\sim
N(\bm\Gamma_{\cdot i},\bm\Gamma)$, where $\bm\Gamma_{\cdot i}$
is the $i$th column of $\bm\Gamma$.

Let $\bm\pi=(\pi_1,\ldots,\pi_N)^\top$ be a prior probability
vector with $\pi_i=\Pr_{\bm\pi}(f=\widehat\nu_i)$. For positive
risk normalizers $r_i$ specified below, define
$a_{\bm\pi i}=(\pi_i/r_i)\exp(-\Gamma_{ii}/2)$.
The corresponding Bayes rule is
\[
\delta_{\bm\pi}(\mathbf z)
=\frac{\sum_i a_{\bm\pi i}e^{z_i}\beta_i}
       {\sum_i a_{\bm\pi i}e^{z_i}}.
\]
The risk under discrepancy $f=\widehat\nu_i$ is
\[
R_i(\delta_{\bm\pi})
=\widehat v_{\Gg,r}
+E_i\left[\{\delta_{\bm\pi}(\mathbf Z)-\beta_i\}^2\right],
\]
where
\[
\widehat v_{\Gg,r}
=\widehat V_r-\mathbb Q_{-r}\left[
\frac{\widehat h_{\Gg,r}(X^E)^2}
{\widehat q_r(X^E)\widehat d_r(X^E)}\right].
\]

For each $(\rho,s)\in\mathcal R_j\times\mathcal S_j$,
we set $r_i=1$ and solve the oracle game over priors supported
on $\widehat{\Ff}_{\rho,s}^{(j)}$, obtaining
\[
\bm\pi_{\rho,s}^*
\in\arg\max_{\bm\pi}\sum_i\pi_i R_i(\delta_{\bm\pi}),
\qquad
\widehat r_{\rho,s}^{(j)}
=\sum_i(\bm\pi_{\rho,s}^*)_i R_i(\delta_{\bm\pi_{\rho,s}^*}).
\]

For the adaptive game, set
\[
r_i=\min_{(\rho,s):\,\widehat\nu_i\in
\widehat{\Ff}_{\rho,s}^{(j)}}
\widehat r_{\rho,s}^{(j)}
\]
and solve
\[
\bm\pi_{\mathrm{ad}}^*
\in\arg\max_{\bm\pi}\sum_i\frac{\pi_i}{r_i}R_i(\delta_{\bm\pi}),
\]
where the maximization is over the probability simplex
on all $N$ configurations. 

For each least-favorable prior $\bm\pi_{\rho,s}^*$ and
$\bm\pi_{\mathrm{ad}}^*$, compute the gradient generators
\[
g_{\bm\pi,b}
=\sum_{\substack{i<i'\\\widehat\nu_i+\widehat\nu_{i'}=b}}
a_{\bm\pi i}a_{\bm\pi i'}(\beta_i-\beta_{i'})
(\widehat\nu_i-\widehat\nu_{i'}),
\]
where $b$ ranges over the distinct configuration pair sums.
By Proposition~\ref{prop:finite-selection}, these generators
span the gradient space of the corresponding decision rule.
Starting from $\widehat{\mathcal V}_{0,r}
=\operatorname{span}\{\widehat h_{\Gg,r}\}$,
update the selected measurement space by
\[
\widehat{\mathcal V}_{j,r}
=\widehat{\mathcal V}_{j-1,r}
+\operatorname{span}\left\{
g_{\bm\pi_{\rho,s}^*,b},\,g_{\bm\pi_{\mathrm{ad}}^*,b}:
(\rho,s)\in\mathcal R_j\times\mathcal S_j,\ 
b\text{ a configuration pair sum}
\right\}.
\]

Apply weighted Gram--Schmidt orthonormalization to a
spanning set of $\widehat{\mathcal V}_{j,r}$, starting
with $\widehat h_{\Gg,r}$, to obtain orthonormal measurement directions
$\widehat u_{r,1},\ldots,\widehat u_{r,K}$ satisfying
\[
\widehat u_{r,1}
=\frac{\widehat h_{\Gg,r}}
{\sqrt{\widehat V_r-\widehat v_{\Gg,r}}},
\qquad
\mathbb Q_{-r}\left[
\frac{\widehat u_{r,i}(X^E)\widehat u_{r,i'}(X^E)}
{\widehat q_r(X^E)\widehat d_r(X^E)}
\right]=\mathbf1\{i=i'\}.
\]

\subsection{Empirical calibration and measurement scores}\label{app:impl-scores}
Since orthogonality to $\Gg$ on the training sample does
not guarantee exact balance on the evaluation sample,
we recalibrate the selected measurement directions using
the external evaluation covariates. Define
\[
\widehat{\mathbf M}_r
=\mathbb Q_r\left[
\frac{\bfphi(X^E)\bfphi(X^E)^\top}
{\widehat q_r(X^E)\widehat d_r(X^E)}\right],
\]
and, when this matrix is nonsingular, set
\[
(\widehat Q_rw)(x)
=w(x)-\bfphi(x)^\top\widehat{\mathbf M}_r^{-1}
\mathbb Q_r\left[
\frac{\bfphi(X^E)w(X^E)}
{\widehat q_r(X^E)\widehat d_r(X^E)}\right].
\]

For each training-selected measurement direction $\widehat u_{r,i}$, let
$\widehat a_{r,i}(x)=(\widehat Q_r\widehat u_{r,i})(x)/\widehat d_r(x)$.
The calibration normal equations give
\[
\mathbb Q_r\left[
\frac{\widehat a_{r,i}(X^E)\bfphi(X^E)}
{\widehat q_r(X^E)}\right]=\mathbf0,
\]
which removes the external-sample contribution of every fixed
$g\in\Gg$ exactly. Stack the weights in $\widehat{\mathbf a}_r(x)$.
The held-out discrepancy scores are
\[
\begin{aligned}
\widehat{\mathbf Z}_r=\sqrt{n_r}\,\biggl\{
&\mathbb Q_r\left[
\frac{\widehat{\mathbf a}_r(X^E)
\{Y^E-\widehat\mu_{0,r}(X^E)\}}
{\widehat q_r(X^E)}\right]-\mathbb P_r\left[
\frac{(1-T)\widehat{\mathbf a}_r(X)
\{Y-\widehat\mu_{0,r}(X)\}}
{1-e(X)}\right]\biggr\}.
\end{aligned}
\]
Pool the aligned scores as
$\widehat{\mathbf Z}_n=\sum_r\sqrt{p_r}\,\widehat{\mathbf Z}_r$.

\subsection{Adaptive correction and final estimator}
\label{app:impl-correction}

Using the representation of $\mathbf C_{s,\Pi}$ in
Appendix~\ref{app:selected-ellipsoids}, define
$(\mathbf U_r)_{bi}=\widehat u_{r,i}(X_b^E)$ and
$(\mathbf K_{s,r})_{bb'}=k_s(X_b^E,X_{b'}^E)$
on the external evaluation fold $r$.
Let $\mathbf W_r$ be diagonal with entries
$(\mathbf W_r)_{bb}
=\{m_r\widehat q_r(X_b^E)\widehat d_r(X_b^E)\}^{-1}$.
The cross-fitted estimates of the Gaussian experiment
parameters are
\[
\begin{aligned}
\widehat{\mathbf C}_s
&=\sum_r p_r\mathbf U_r^\top\mathbf W_r
\mathbf K_{s,r}\mathbf W_r\mathbf U_r,\\
\widehat{\bfh}
&=\left(\sqrt{\sum_r p_r\mathbb Q_r\left[
\frac{\widehat h_{\Gg,r}(X^E)^2}
{\widehat q_r(X^E)\widehat d_r(X^E)}\right]},
0,\ldots,0\right)^\top,\\
\widehat V_n
&=\sum_r p_r\mathbb P_r\left[
\{\widehat\psi_r(X,T,Y)-\widehat\tau_{\RCT}\}^2
\right].
\end{aligned}
\]

We choose a finite grid $\mathcal Z_j^\Pi$ in the Euclidean
unit ball $B_{\R^K}$ and construct the constraint set in
\eqref{eq:program} as
\[
\mathcal D
=\left\{
(\rho\widehat{\mathbf C}_s^{1/2}\bfz,s):
(\rho,s)\in\mathcal R_j\times\mathcal S_j,\ 
\bfz\in\mathcal Z_j^\Pi
\right\}.
\]
For each $(\bff,s)\in\mathcal D$, the smallest admissible
radius is $\rho_s(\bff)
=(\bff^\top\widehat{\mathbf C}_s^\dagger\bff)^{1/2}$.
Following Appendix~\ref{app:impl-games}, we compute the
oracle risk $\widehat r_{\rho_s(\bff),s,n}(\Pi)$ by
least-favorable-prior optimization over the finite class
$\rho_s(\bff)\widehat{\mathbf C}_s^{1/2}\mathcal Z_j^\Pi$
in the Gaussian experiment \eqref{eq:finite}, with estimated parameters $\widehat{\bfh}$ and
$\widehat V_n$.

Using the Gaussian sieve in Section~\ref{sec:correction},
write $c_{\bfeta}(\bfz)=\bfeta^\top\mathbf b(\bfz)$,
where $b_l(\bfz)=(\bm\alpha_l^\top\bfz)
\exp(-\bfz^\top\bm\Lambda_l\bfz/2)$ with $\bm\Lambda_l\succ0$.
For $\mathbf Z=\bff+\bfeps$ and
$\bfeps\sim N_K(\mathbf0,I_K)$, compute
\[
\widehat{\bm\ell}_n(\bff)
=E\{\mathbf b(\mathbf Z)\widehat{\bfh}^\top\bfeps\},
\qquad
\widehat{\bm\Omega}_n(\bff)
=E\{\mathbf b(\mathbf Z)\mathbf b(\mathbf Z)^\top\}
\]
using the closed-form expressions in
\eqref{eq:gaussian-moments}.
The fitted counterpart of \eqref{eq:program} is
\[
\widehat{\bfeta}\in\argmin_{\bfeta}
\left\{
\max_{(\bff,s)\in\mathcal D}
\frac{\widehat V_n-2\bfeta^\top\widehat{\bm\ell}_n(\bff)
+\bfeta^\top\widehat{\bm\Omega}_n(\bff)\bfeta}
{\widehat r_{\rho_s(\bff),s,n}(\Pi)}
+\lambda\|\bfeta\|^2
\right\}.
\]

The final estimator is
\[
\widehat\tau_{\FM}
=\widehat\tau_{\RCT}
-n^{-1/2}c_{\widehat{\bfeta}}(\widehat{\mathbf Z}_n).
\]

\section{Additional Theory}\label{app:additional}

\subsection{Calibration and fitted measurements}\label{app:calibration-results}

Under the local discrepancy model in Assumption~\ref{ass:structural}, let
$\varphi_{\RCT,n}$ be the trial influence function in \eqref{eq:if}.
Write $\varepsilon_{t,n}=Y-\mu_{t,n}(X)$ on trial arm $t$ and
$\varepsilon_{E,n}=Y^E-\mu_{E,n}(X^E)$ for an external control.

\begin{assumption}[Sampling and moment conditions]\label{ass:calibration}
\begin{enumerate}
\item[(i)] The variance weight satisfies $0<d_-\le d(x)\le d_+<\infty$.
For $a\in\{0,1,E\}$, $\|\sigma_{a,n}^2-\sigma_a^2\|_\infty\to0$.
The conditional $(2+\delta)$th moments of $\varepsilon_{a,n}$ are uniformly
bounded for some $\delta>0$, $\sup_n E|\varphi_{\RCT,n}|^{2+\delta}<\infty$,
and $E\varphi_{\RCT,n}^2\to V$.
\item[(ii)] The structural space $\Gg$ has an orthonormal basis
$\phi_1,\ldots,\phi_k$ of bounded functions in $\Hh$. The directions
$u_1,\ldots,u_K$ in Section~\ref{sec:score-theory} are bounded.
\item[(iii)] Under the cross-fitting scheme in Appendix~\ref{app:impl-nuisance},
$R$ is fixed, $n_r/n\to\pi_r>0$, and $m_r/n_r\to\kappa$
for each $r=1,\ldots,R$. The trial outcome regressions are fitted
on independent training data $\mathcal T_r$ and satisfy
$\|\widehat\mu_{t,r}-\mu_{t,n}\|_{L^2(P_X)}=o_p(1)$
for $t=0,1$.
\end{enumerate}
\end{assumption}

Condition on the training data $\mathcal T$ of one fold and we suppress its
index when there is no ambiguity. For a fitted direction $\widehat u_j$, replace the empirical
average in \eqref{eq:calibration} by expectation over an independent
$X\sim Q_X$, holding $\widehat u_j$, $\widehat q$, and $\widehat d$ fixed.
The resulting Gram matrix and calibration coefficient are
\begin{align}\label{eq:population-calibration}
 \mathbf M^*=\EQ\!\left[
  \frac{\bfphi(X)\bfphi(X)^\top}{\widehat q(X)\widehat d(X)}
 \right],\qquad
 \bm\gamma_j^*=(\mathbf M^*)^{-1}\EQ\!\left[
  \frac{\bfphi(X)\widehat u_j(X)}{\widehat q(X)\widehat d(X)}
 \right].
\end{align}
The corresponding trial and external weights are
\[
 a_j^*(x)=\frac{\widehat u_j(x)-\bfphi(x)^\top\bm\gamma_j^*}{\widehat d(x)},
 \qquad
 w_j^*(x)=\frac{a_j^*(x)}{\widehat q(x)}.
\]

\begin{assumption}[Fitted nuisance conditions]\label{ass:fitted}
On each fold, $\widehat q$ and $\widehat d$ are uniformly
bounded above and away from zero, and the residuals
$\widehat u_j-\bfphi^\top\bm\gamma_j^*$ are uniformly bounded.
With $\|\cdot\|_2=\|\cdot\|_{L^2(P_X)}$, suppose
\[
 \|\widehat q-q\|_2+\|\widehat d-d\|_2
 +\max_{1\le j\le K}\left\|a_j^*-\frac{u_j}{d}\right\|_2=o_p(1).
\]
The trial control regression and density ratio also satisfy
\begin{equation}\label{eq:product-rate}
 \sqrt n\,\|\widehat\mu_0-\mu_{0,n}\|_2\,
            \|\widehat q-q\|_2=o_p(1).
\end{equation}
\end{assumption}

\begin{proposition}[Calibrated score limit]\label{prop:nuisance}
Suppose Assumptions~\ref{ass:consistency}--\ref{ass:structural},
\ref{ass:calibration}, and~\ref{ass:fitted} hold, with $H_{\Gg}>0$.
On each evaluation fold $r$, the calibrated scores in
Appendix~\ref{app:impl-scores} satisfy, for every $1\le j\le K$,
\[
 (\widehat{\mathbf Z}_r)_j
 =\sqrt{p_r}\,\ip{u_j}{f}+N_{n,r}\!\left(\frac{u_j}{d}\right)+o_p(1),
\]
where $p_r=n_r/n$ and $N_{n,r}$ is the fold-specific counterpart of $N_n$ defined in
Appendix~\ref{app:noise}. Consequently, the joint score limit
\eqref{eq:joint-limit} still holds with estimated
measurement directions and nuisance functions.
\end{proposition}

\subsection{Functional minimax approximation}
\label{app:finite-decisions}\label{app:decision-results}%
\label{app:joint-theory}\label{app:unrestricted}

The finite games in \eqref{eq:finite-games} approximate each projected
class $\QG\Ff_{\rho,s}$ by the set $\Ff_{\rho,s}^{(j)}$ in
\eqref{eq:configuration-generation}. For RKHS classes, the unit-radius candidate functions $\mathcal E_j(s)
=\{\nu_{s,p_j}(\bfz):\bfz\in\mathcal Z_j\}$,
where $\nu_{s,p_j}$ and $\mathcal Z_j$ are defined
in Appendix~\ref{app:impl-kernels}.

\begin{assumption}[Discrepancy class approximation]\label{ass:resolution}
\begin{enumerate}
\item[(i)] The index set $\Ss$ is a nonempty compact metric space,
and $C_s^{\Gg}$ is injective on $\Gg^\perp$ for each $s\in\Ss$.
\item[(ii)] The finite, nonempty radius grids $\mathcal R_j$ and class grids
$\mathcal S_j$ are nested in $j$, with unions dense in $[0,\infty)$
and $\Ss$, respectively.
\item[(iii)] The sets $\mathcal E_j(s)$ approximate the unit-radius
classes uniformly in $s$,
\[
 \sup_{s\in\Ss}\ \sup_{f\in\QG\Ff_{1,s}}
       \min_{\nu\in\mathcal E_j(s)}\nH{f-\nu}\longrightarrow0.
\]
\end{enumerate}
\end{assumption}
For Euclidean Gaussian and Mat\'ern kernels, strict positivity of the
spectral density gives the injectivity in (i) when $d$ is bounded away
from zero \citep{Sriperumbudur2011RKHS,Rasmussen2005Gaussian}.

\begin{lemma}[Finite-class risk convergence]\label{prop:configuration-consistency}
Suppose Assumption~\ref{ass:resolution} holds.
\begin{enumerate}
\item[(i)] For each $0\le R<\infty$, let
$M_R=\sup_{s\in\Ss}\sup_{f\in\QG\Ff_{R,s}}|\beta(f)|$.
There are constants $b_j(R)\to0$ such that, for every
$0\le\rho\le R$, $s\in\Ss$, and measurable decision $\delta$
with $|\delta|\le M_R$,
\begin{equation}\label{eq:finite-risk-transfer}
 0\le \sup_{f\in\QG\Ff_{\rho,s}}R_f(\delta)
       -\max_{\nu\in\Ff_{\rho,s}^{(j)}}R_\nu(\delta)
 \le b_j(R).
\end{equation}
\item[(ii)] The finite-class oracle risks converge uniformly over all
radii and classes,
\begin{equation}\label{eq:uniform-configuration-oracle}
 e_j:=\sup_{\rho\ge0,\,s\in\Ss}
       \bigl(r_{\rho,s}-r_{\rho,s}^{(j)}\bigr)\longrightarrow0.
\end{equation}
\end{enumerate}
\end{lemma}

Lemma~\ref{prop:configuration-consistency} controls the approximation
errors in both the numerator and denominator of the adaptation
criterion in \eqref{eq:finite-games}. To account for numerical
errors in solving the finite games, we impose the following condition.

\begin{assumption}[Finite-game accuracy]\label{ass:numerical}
For some deterministic $\gamma_j\downarrow0$, the computed oracle
and adaptive posterior decisions in \eqref{eq:joint-space} satisfy, for every
$(\rho,s)\in\mathcal R_j\times\mathcal S_j$,
\begin{align}
 \max_{\nu\in\Ff_{\rho,s}^{(j)}}R_\nu(\widehat\delta_{\rho,s}^{(j)})
 &\le r_{\rho,s}^{(j)}+\gamma_j,\label{eq:oracle-numerical-accuracy}\\
 \max_{\nu\in\Ff_{\rho,s}^{(j)}}
 \frac{R_\nu(\widehat\delta_{\mathrm{ad}}^{(j)})}{r_{\rho,s}^{(j)}}
 &\le A^{(j)}+\gamma_j.\label{eq:adaptive-numerical-accuracy}
\end{align}
\end{assumption}

\subsection{Consistency and robustness}
\label{app:ridge}\label{app:risk}

At a fixed approximation level, profiling out $\zeta$ in \eqref{eq:program} gives the population ridge objective $\mathcal J$ and its fitted counterpart $\widehat{\mathcal J}_n$:
\[
\begin{aligned}
\mathcal J(\bfeta)
&=\max_{(\bff,s)\in\mathcal D}
\frac{V-2\bm\ell(\bff)^\top\bfeta+\bfeta^\top\bm\Omega(\bff)\bfeta}
{r_{\rho_s(\bff),s}(\Pi)}
+\lambda\|\bfeta\|^2,\\
\widehat{\mathcal J}_n(\bfeta)
&=\max_{(\bff,s)\in\mathcal D}
\frac{\widehat V_n-2\widehat{\bm\ell}_n(\bff)^\top\bfeta+\bfeta^\top\widehat{\bm\Omega}_n(\bff)\bfeta}
{\widehat r_{\rho_s(\bff),s,n}(\Pi)}
+\lambda\|\bfeta\|^2.
\end{aligned}
\]

\begin{proposition}[Correction consistency]\label{prop:sieve}
Fix $J$, finite constraint set $\mathcal D$, and $\lambda>0$. Suppose $\widehat V_n\leq V_+$, $\widehat v_{\Gg,n}\geq v_->0$, and $\widehat r_{\rho_s(\bff),s,n}(\Pi)\geq v_-$ for all $(\bff,s)\in\mathcal D$. Assume $\widehat V_n\pto V$, $\widehat{\bm\ell}_n(\bff)\pto\bm\ell(\bff)$, $\widehat{\bm\Omega}_n(\bff)\pto\bm\Omega(\bff)$, and $\widehat r_{\rho_s(\bff),s,n}(\Pi)\pto r_{\rho_s(\bff),s}(\Pi)$. Suppose also that $\widehat{\bm\alpha}_j\pto\bm\alpha_j$ and $\widehat{\bm\Lambda}_j\pto\bm\Lambda_j$, with $\|\widehat{\bm\alpha}_j\|\leq A_0$ and $c_-I_K\preceq\widehat{\bm\Lambda}_j\preceq c_+I_K$ for all $j\leq J$.

Let $\widehat{\bfeta}$ minimize $\widehat{\mathcal J}_n$ up to an optimization gap $\delta_n\to0$, and let $\bfeta_*$ minimize $\mathcal J$. Then $\|\widehat{\bfeta}-\bfeta_*\|\pto0$ and $E\|\widehat c-c_*\|_\infty^2\to0$. Both corrections are uniformly bounded and Lipschitz, and vanish uniformly as $\|\bfz\|\to\infty$.
\end{proposition}

Proposition~\ref{prop:sieve} establishes the consistency of
the estimated borrowing correction at a fixed approximation level.
The ridge penalty ensures uniqueness of the population minimizer
and boundedness of the fitted coefficients. Moreover, the correction
vanishes as the norm of the discrepancy score vector tends to infinity,
so that the proposed estimator approaches the trial-only estimator.

We next establish robustness of the
proposed estimator under fixed discrepancies.
\begin{proposition}[Robustness under fixed discrepancies]
\label{prop:robustness}
Suppose the fitted Gaussian sieve
correction satisfies the conditions of
Proposition~\ref{prop:sieve} uniformly in $n$.
\begin{enumerate}
\item[(i)] If $\widehat\tau_{\RCT}\pto\tau$, then
$\widehat\tau_{\FM}\pto\tau$.
\item[(ii)] If
$\widehat{\mathbf Z}_n/\sqrt n\pto\mathbf z_*\ne\mathbf0$,
then $\sqrt n(\widehat\tau_{\FM}-\widehat\tau_{\RCT})\pto0$.
If also $\sup_n nE[(\widehat\tau_{\RCT}-\tau)^2]<\infty$, then
\[
nE[(\widehat\tau_{\FM}-\tau)^2]
-nE[(\widehat\tau_{\RCT}-\tau)^2]\longrightarrow0.
\]
\end{enumerate}
\end{proposition}
Proposition~\ref{prop:robustness} establishes consistency
even under misspecification of the structural class, and
first-order equivalence to trial-only estimation when the
selected measurements detect a fixed discrepancy.

\section{Proofs}\label{app:proofs}

\subsection{Calibrated scores and fitted measurements}
\label{prf:score}
\begin{proof}[Proof of Theorem~\ref{thm:score}]
We first work on one evaluation sample conditional on independent training data, and suppress fold indices. Since $u_j\perp\Gg$, its population calibration coefficient is $\bm\gamma_j=\EQ\{\bfphi u_j/(qd)\}=\mathbf0$.

\emph{Score decomposition.}
Let $s_{\mu,n}=\widehat\mu_0-\mu_{0,n}$, $\varepsilon_{E,n}=Y^E-\mu_{E,n}(X^E)$, and
$\varepsilon_{0,n}=Y-\mu_{0,n}(X)$ on the trial control arm. Under \eqref{eq:model}, the external and trial-control residuals satisfy $Y^E-\widehat\mu_0=g+n^{-1/2}f+r_n+\varepsilon_{E,n}-s_{\mu,n}$ and $Y-\widehat\mu_0=\varepsilon_{0,n}-s_{\mu,n}$, respectively. Substituting into \eqref{eq:calibrated-score} gives the exact decomposition:
\begin{equation}\label{eq:calibrated-score-decomposition}
\begin{aligned}
\widehat Z_n(u_j)
&=\sqrt n\,\Qm\!\left[\frac{\widehat a_j}{ q}
       \{g+n^{-1/2}f+r_n+\varepsilon_{E,n}-s_{\mu,n}\}\right]
 -\sqrt n\,\Pn\!\left\{\frac{(1-T)\widehat a_j(\varepsilon_{0,n}-s_{\mu,n})}{1-e}\right\}\\
&=\sqrt n\,\Qm\!\left(\frac{\widehat a_jg}{ q}\right)
 +\Qm\!\left(\frac{\widehat a_jf}{ q}\right)
 +\sqrt n\left\{\Qm\!\left(\frac{\widehat a_j\varepsilon_{E,n}}{ q}\right)
              -\Pn\!\left(\frac{(1-T)\widehat a_j\varepsilon_{0,n}}{1-e}\right)\right\}\\
&\quad+\sqrt n\left\{\Pn\!\left(\frac{(1-T)\widehat a_js_{\mu,n}}{1-e}\right)
              -\Qm\!\left(\frac{\widehat a_js_{\mu,n}}{ q}\right)\right\}
 +\sqrt n\,\Qm\!\left(\frac{\widehat a_jr_n}{ q}\right).
\end{aligned}
\end{equation}
The five terms are the structural term, local signal, outcome noise, regression error, and model remainder.

\emph{Empirical projection.}
By Assumption~\ref{ass:calibration}(ii), $\bfphi$ is bounded and
$\EQ\{\bfphi\bfphi^\top/(qd)\}=I_k$. Since $k$ is fixed,
$E\|\widehat{\mathbf M}-I_k\|_F^2=O(m^{-1})$. On the event
$\mathcal E_n=\{\|\widehat{\mathbf M}-I_k\|_{\op}\leq1/2\}$,
the normal equations give
\[
\widehat{\bm\gamma}_j=\widehat{\mathbf M}^{-1}
   (\Qm-\EQ)\!\left(\frac{\bfphi u_j}{qd}\right),
\]
since $u_j\perp\Gg$. For each $t\in\Hh$,
\begin{equation}\label{eq:basis-moment}
 E\left\|(\Qm-\EQ)\!\left(\frac{\bfphi t}{qd}\right)\right\|^2
 \leq\frac1m\EQ\!\left(\frac{\|\bfphi\|^2t^2}{q^2d^2}\right)
 \leq\frac{C}{m}\nH{t}^2.
\end{equation}
As $\Pr(\mathcal E_n)\to1$, taking $t=u_j$ gives
$\|\widehat{\bm\gamma}_j\|=O_p(m^{-1/2})$ and
$\|\bfphi^\top\widehat{\bm\gamma}_j\|_\infty=O_p(m^{-1/2})$.

\emph{Structural term.}
Since $g\in\Gg$, the first term in \eqref{eq:calibrated-score-decomposition}
is exactly zero by \eqref{eq:balance}.

\emph{Local signal.}
By \eqref{eq:basis-moment}, $\|\Qm(\bfphi f/(qd))\|=O_p(1)$.
Boundedness of $u_j$ and $f\in\Hh$ also give
$(\Qm-\EQ)(u_j f/(qd))=O_p(m^{-1/2})$. Hence
\[
\begin{aligned}
 \Qm\!\left(\frac{\widehat a_j f}{q}\right)
 &=\ip{u_j}f
  +(\Qm-\EQ)\!\left(\frac{u_jf}{qd}\right)
  -\widehat{\bm\gamma}_j^\top\Qm\!\left(\frac{\bfphi f}{qd}\right)\\
 &=\ip{u_j}f+O_p(m^{-1/2}).
\end{aligned}
\]

\emph{Outcome noise.}
The third term in \eqref{eq:calibrated-score-decomposition}
is $N_n(\widehat a_j)$, where $N_n$ is defined
in Appendix~\ref{app:noise}. Substituting
$\widehat a_j=(u_j
-\bfphi^\top\widehat{\bm\gamma}_j)/d$ gives
\[
\begin{aligned}
N_n(\widehat a_j)
&=N_n\left(\frac{u_j}{d}\right)
-\sqrt n\,\widehat{\bm\gamma}_j^\top
\Qm\left(\frac{\bfphi\varepsilon_{E,n}}{qd}\right)+\sqrt n\,\widehat{\bm\gamma}_j^\top
\Pn\left(\frac{(1-T)\bfphi\varepsilon_{0,n}}{(1-e)d}\right).
\end{aligned}
\]

Conditional on the training data and external 
covariates, $\widehat{\bm\gamma}_j$ is constant, and the
$\varepsilon_{E,n,b}$ are independent and mean zero. Thus,
\[
\begin{aligned}
 &\quad E\left[\left\{\sqrt n\,\widehat{\bm\gamma}_j^\top
\Qm\left(\frac{\bfphi\varepsilon_{E,n}}{qd}\right)
\right\}^2
\,\middle|\,\mathcal T,X_1^E,\ldots,X_m^E\right]\\
&=\frac nm\widehat{\bm\gamma}_j^\top
\Qm\left(
\frac{\bfphi\bfphi^\top\sigma_{E,n}^2}{q^2d^2}
\right)\widehat{\bm\gamma}_j\\
&\le C\widehat{\bm\gamma}_j^\top
\widehat{\mathbf M}\widehat{\bm\gamma}_j
\le C\|\widehat{\bm\gamma}_j\|^2=O_p(m^{-1}).
\end{aligned}
\]
The inequalities use boundedness of
$\sigma_{E,n}^2/(qd)$ and
$\|\widehat{\mathbf M}\|_{\op}\le3/2$
on $\mathcal E_n$.

For the trial component, independence of the
trial evaluation sample and $\widehat{\bm\gamma}_j$
gives
\[
\begin{aligned}
&\quad E\left[\left\{\sqrt n\,\widehat{\bm\gamma}_j^\top
\Pn\left(\frac{(1-T)\bfphi\varepsilon_{0,n}}{(1-e)d}\right)
\right\}^2
\,\middle|\,\mathcal T,\widehat{\bm\gamma}_j\right]\\
&=\EP\left\{
\frac{\sigma_{0,n}^2(\bfphi^\top\widehat{\bm\gamma}_j)^2}
{(1-e)d^2}\right\}\\
&\le C\EP\left\{
\frac{(\bfphi^\top\widehat{\bm\gamma}_j)^2}{d}
\right\}
=C\widehat{\bm\gamma}_j^\top
\EP\left(\frac{\bfphi\bfphi^\top}{d}\right)
\widehat{\bm\gamma}_j\\
&=C\widehat{\bm\gamma}_j^\top I_k\widehat{\bm\gamma}_j
=C\|\widehat{\bm\gamma}_j\|^2=O_p(m^{-1}).
\end{aligned}
\]
Thus conditional Chebyshev's inequality yields
$N_n(\widehat a_j)=N_n(u_j/d)+o_p(1)$.

\emph{Regression error.}
Recall that $s_{\mu,n}=\widehat\mu_0-\mu_{0,n}$ and define
\[
\mathbf B_{\mu,n}
=\Qm\left(\frac{\bfphi s_{\mu,n}}{qd}\right)
-\Pn\left(\frac{(1-T)\bfphi s_{\mu,n}}{(1-e)d}\right).
\]
Substituting
$\widehat a_j=(u_j
-\bfphi^\top\widehat{\bm\gamma}_j)/d$
into the regression-error term of
\eqref{eq:calibrated-score-decomposition} gives
\[
\begin{aligned}
&\quad\sqrt n\left\{
\Pn\left(\frac{(1-T)\widehat a_js_{\mu,n}}{1-e}\right)
-\Qm\left(\frac{\widehat a_js_{\mu,n}}q\right)
\right\}\\
&=\sqrt n\,\widehat{\bm\gamma}_j^\top\mathbf B_{\mu,n}
+\sqrt n\left\{
\Pn\left(\frac{(1-T)u_js_{\mu,n}}{(1-e)d}\right)
-\Qm\left(\frac{u_js_{\mu,n}}{qd}\right)
\right\}.
\end{aligned}
\]

Conditional on the training data, trial randomization
and the density-ratio identity give
$E(\mathbf B_{\mu,n}\mid\mathcal T)=\mathbf0$.
By independence of the two samples and the leverage bound,
\[
\begin{aligned}
E(\|\mathbf B_{\mu,n}\|^2\mid\mathcal T)
&\le\frac1m\EQ\left(
\frac{\|\bfphi\|^2s_{\mu,n}^2}{q^2d^2}
\right)
+\frac1n\EP\left(
\frac{\|\bfphi\|^2s_{\mu,n}^2}{(1-e)d^2}
\right)\le\frac{C}{n}\|s_{\mu,n}\|_2^2.
\end{aligned}
\]
Conditional Chebyshev's inequality yields
$\|\mathbf B_{\mu,n}\|=O_p(n^{-1/2}\|s_{\mu,n}\|_2)$.
It follows that
\[
\sqrt n|\widehat{\bm\gamma}_j^\top\mathbf B_{\mu,n}|
\leq\sqrt n\|\widehat{\bm\gamma}_j\|\,\|\mathbf B_{\mu,n}\|
=O_p(m^{-1/2}\|s_{\mu,n}\|_2)=o_p(1).
\]

For the remaining term, the two empirical
averages have the same conditional expectation
$\ip{u_j}{s_{\mu,n}}$.
Independence of the samples and boundedness
of $u_j,q,d$, and $1/(1-e)$
give the conditional second-moment bound
\[
\begin{aligned}
&\quad E\left[\left\{\sqrt n
\left(
\Pn\left(\frac{(1-T)u_js_{\mu,n}}{(1-e)d}\right)
-\Qm\left(\frac{u_js_{\mu,n}}{qd}\right)
\right)\right\}^2\middle|\mathcal T\right]\\
&\le\EP\left(
\frac{u_j^2s_{\mu,n}^2}{(1-e)d^2}
\right)
+\frac nm\EQ\left(
\frac{u_j^2s_{\mu,n}^2}{q^2d^2}
\right)\le C\|s_{\mu,n}\|_2^2=o_p(1).
\end{aligned}
\]
Conditional Chebyshev's inequality shows
that this term is also $o_p(1)$.

\emph{Model remainder.}
By Cauchy--Schwarz, source overlap, and
Assumption~\ref{ass:structural},
$\sqrt n\,\EQ|r_n|
\le\sqrt{nq_+}\|r_n\|_{L^2(P_X)}=o(1)$.
Markov's inequality therefore gives
$\sqrt n\,\Qm|r_n|=o_p(1)$.
Since $\|\widehat a_j/q\|_\infty=O_p(1)$,
\[
\left|\sqrt n\,\Qm\left(
\frac{\widehat a_jr_n}{q}\right)\right|
\le\left\|\frac{\widehat a_j}{q}\right\|_\infty
\sqrt n\,\Qm|r_n|=o_p(1).
\]

Combining these bounds in \eqref{eq:calibrated-score-decomposition} gives
\begin{equation}\label{eq:score-expansion-proof}
 \widehat Z_n(u_j)=\ip{u_j}f+N_n(u_j/d)+o_p(1).
\end{equation}

\emph{Joint convergence.}
For $s_t=\widehat\mu_t-\mu_{t,n}$, $t=0,1$,
the regression remainder of the RCT-AIPW estimator
is $\Pn b$, where
\[
b(X,T)=\left(1-\frac{T}{e(X)}\right)s_1(X)
+\left\{\frac{1-T}{1-e(X)}-1\right\}s_0(X).
\]
Conditional on the training data $\mathcal T$,
randomization gives $E(b\mid X,\mathcal T)=0$ and
$E\{(\sqrt n\,\Pn b)^2\mid\mathcal T\}
\le C(\|s_1\|_2^2+\|s_0\|_2^2)=o_p(1)$.
Writing $\widetilde U_n=\sqrt n(\widehat\tau_{\RCT}-\tau_n)=U_n-\theta$, conditional Chebyshev's inequality therefore yields
$\widetilde U_n=n^{-1/2}\sum_{i=1}^n\varphi_{\RCT,n,i}+o_p(1)$.

For $j=1,\ldots,K$, let $m_j=\ip{u_j}f$.
Fix $c_0,\ldots,c_K\in\R$, and set
$\mathbf c=(c_1,\ldots,c_K)^\top$ and
$a=\sum_{j=1}^K c_j u_j/d$.
The AIPW expansion and \eqref{eq:score-expansion-proof} give
\[
\begin{aligned}
c_0\widetilde U_n+\sum_{j=1}^K c_j\{\widehat Z_n(u_j)-m_j\}
&=\frac1{\sqrt n}\sum_{i=1}^n
\left\{c_0\varphi_{\RCT,n,i}
-\frac{(1-T_i)a(X_i)\varepsilon_{0,n,i}}{1-e(X_i)}
\right\}\\
&\quad+\frac{\sqrt n}{m}\sum_{b=1}^m
\frac{a(X_b^E)\varepsilon_{E,n,b}}{q(X_b^E)}
+o_p(1)
\end{aligned}
\]

Let $B_{n,\ell}$ enumerate the normalized trial
summands for $\ell\le n$ and the normalized external
summands for $\ell>n$, which are independent
and mean zero. By Assumption~\ref{ass:calibration}(i)
and the bounded weights, their unnormalized
$(2+\delta)$th moments are uniformly bounded.
Since $m\asymp n$,
\[
\begin{aligned}
\sum_{\ell=1}^{n+m}E|B_{n,\ell}|^{2+\delta}
&\le C\left\{
n\left(\frac1{\sqrt n}\right)^{2+\delta}
+m\left(\frac{\sqrt n}{m}\right)^{2+\delta}
\right\}\\
&\le C(n^{-\delta/2}+m^{-\delta/2})
\longrightarrow0.
\end{aligned}
\]

Write $\bff=(m_j)_{j=1}^K$ and $\bfh=(\ip{u_j}h)_{j=1}^K$.
Let $S_n=n^{-1/2}\sum_{i=1}^n\varphi_{\RCT,n,i}$
and $\mathbf N_n=(N_n(u_j/d))_{j=1}^K$.
Appendix~\ref{app:noise} establishes that
$\Var(S_n)\to V$,
$\Cov(\mathbf N_n,S_n)\to\bfh$,
and $\Cov(\mathbf N_n)\to(\ip{u_i}{u_j})_{i,j=1}^K=I_K$.
Consequently, the variance of the leading sum satisfies
\[
\begin{aligned}
\Var(c_0S_n+\mathbf c^\top\mathbf N_n)
&=c_0^2\Var(S_n)
+2c_0\mathbf c^\top\Cov(\mathbf N_n,S_n)+\mathbf c^\top\Cov(\mathbf N_n)\mathbf c\\
&\longrightarrow
c_0^2V+2c_0\mathbf c^\top\bfh+\|\mathbf c\|^2.
\end{aligned}
\]
Thus, Lyapunov's theorem, Cram\'er--Wold theorem and Slutsky's theorem yield
\[
\begin{pmatrix}
\widetilde U_n\\
\widehat{\mathbf Z}_n
\end{pmatrix}
\dto
N_{K+1}\left\{
\begin{pmatrix}0\\\bff\end{pmatrix},
\begin{pmatrix}
V&\bfh^\top\\
\bfh&I_K
\end{pmatrix}
\right\}.
\]

Let $(U_0,\mathbf Z_0)$ denote the limiting Gaussian
vector above. Then $\bfeps=\mathbf Z_0-\bff\sim N_K(\mathbf0,I_K)$
and $\Cov(\bfeps,U_0)=\bfh$. Since $u_j\perp\Gg$ and
$h_{\Gg}=\sqrt{H_{\Gg}}\,u_1$, orthonormality gives
\[
\ip{u_j}h=\ip{u_j}{h_{\Gg}}
=\sqrt{H_{\Gg}}\,\mathbf1\{j=1\},
\qquad \|\bfh\|^2=H_{\Gg}.
\]
Consequently,
$\Cov(U_0-\bfh^\top\bfeps,\bfeps)=\mathbf0$
and
$\Var(U_0-\bfh^\top\bfeps)
=V-\|\bfh\|^2=v_{\Gg}$.
By joint Gaussianity, the residual is independent
of $\bfeps$. Hence
\[
\mathbf Z_0=\bff+\bfeps,
\qquad
U_0=\bfh^\top\bfeps+\sqrt{v_{\Gg}}\,\xi,
\]
where $\xi\sim N(0,1)$ is independent of $\bfeps$.

\emph{Cross-fitting.}
Write $p_r=n_r/n$. Applying the same calculation of
\eqref{eq:score-expansion-proof} to fold $r$ gives
\[
\widehat{\mathbf Z}_r
=\sqrt{p_r}\bff+\mathbf N_r+o_p(1),
\]
where $\mathbf N_r=(N_{n,r}(u_j/d))_{j=1}^K$
and $N_{n,r}$ is the fold-specific counterpart
of $N_n$. Aggregating the fold scores yields
\[
\begin{aligned}
\widehat{\mathbf Z}_n
&=\sum_{r=1}^R\sqrt{p_r}
\{\sqrt{p_r}\bff+\mathbf N_r+o_p(1)\}\\
&=\sum_{r=1}^R p_r\bff
+\sum_{r=1}^R\sqrt{p_r}\mathbf N_r+o_p(1)\\
&=\bff+\sum_{r=1}^R\sqrt{p_r}\mathbf N_r+o_p(1).
\end{aligned}
\]
Similarly, the cross-fitted trial estimator satisfies
\[
\sqrt n(\widehat\tau_{\RCT}-\tau_n)
=\sum_{r=1}^R\sqrt{p_r}S_{n,r}+o_p(1),
\]
where $S_{n,r}$ is the trial influence-function
sum on fold $r$, normalized by $\sqrt{n_r}$.
By the preceding joint convergence argument,
\[
\begin{pmatrix}
S_{n,r}\\
\mathbf N_r
\end{pmatrix}
\dto
N_{K+1}\left(
\mathbf0,
\begin{pmatrix}
V&\bfh^\top\\
\bfh&I_K
\end{pmatrix}
\right).
\]
Since $(S_{n,r},\mathbf N_r)$ are independent
across folds and $\sum_{r=1}^R p_r=1$,
their weighted sum has the same limiting
distribution. This establishes \eqref{eq:joint-limit}.

\end{proof}

\label{prf:nuisance}
\begin{proof}[Proof of Proposition~\ref{prop:nuisance}]
Condition on the training data $\mathcal T$ and let
$\Delta\bm\gamma_j=\widehat{\bm\gamma}_j-\bm\gamma_j^*$.
The normal equations in \eqref{eq:population-calibration} give
$\EQ(\bfphi w_j^*)=\mathbf0$. By \eqref{eq:calibration},
\[
\begin{aligned}
\widehat{\mathbf M}\Delta\bm\gamma_j
&=\widehat{\mathbf M}\widehat{\bm\gamma}_j
-\widehat{\mathbf M}\bm\gamma_j^*\\
&=\Qm\left(\frac{\bfphi\widehat u_j}{\widehat q\widehat d}\right)
-\Qm\left(\frac{\bfphi\bfphi^\top}{\widehat q\widehat d}\right)
\bm\gamma_j^*\\
&=\Qm\left\{
\frac{\bfphi(\widehat u_j-\bfphi^\top\bm\gamma_j^*)}
{\widehat q\widehat d}\right\}\\
&=\Qm(\bfphi w_j^*)
=(\Qm-\EQ)(\bfphi w_j^*).
\end{aligned}
\]
The external covariates are conditionally i.i.d. and the integrands are
bounded under Assumptions~\ref{ass:calibration}(ii) and~\ref{ass:fitted}.
Thus
\[
 E\!\left[
    \|\widehat{\mathbf M}-\mathbf M^*\|_F^2
   +\|(\Qm-\EQ)(\bfphi w_j^*)\|^2
   \mid\mathcal T
 \right]\le C/m.
\]
Since $\lambda_{\min}(\mathbf M^*)\ge c$, it follows that
$\|\widehat{\mathbf M}^{-1}\|_{\op}=O_p(1)$ and
$\|\Delta\bm\gamma_j\|=O_p(m^{-1/2})$. The corresponding weight error is
\[
 \widehat a_j(x)-a_j^*(x)
 =-\frac{\bfphi(x)^\top\Delta\bm\gamma_j}{\widehat d(x)}.
\]

By \eqref{eq:calibrated-score-decomposition}, it
suffices to establish the oracle expansion
\eqref{eq:score-expansion-proof}. With fitted nuisances, subtracting the
oracle signal and outcome noise gives
\[
\begin{aligned}
&\quad\widehat Z_n(\widehat u_j)-\ip{u_j}f-N_n(u_j/d)\\
&=\sqrt n\,\Qm\left(\frac{\widehat a_jg}{\widehat q}\right)
+\left\{\Qm\left(\frac{\widehat a_jf}{\widehat q}\right)-\ip{u_j}f\right\}\\
&\quad+\sqrt n\left\{
\Qm\left[\left(\frac{\widehat a_j}{\widehat q}-\frac{u_j}{qd}\right)\varepsilon_{E,n}\right]
-\Pn\left[\frac{1-T}{1-e}\left(\widehat a_j-\frac{u_j}{d}\right)\varepsilon_{0,n}\right]\right\}\\
&\quad+\sqrt n\left\{
\Pn\left(\frac{(1-T)\widehat a_js_{\mu,n}}{1-e}\right)
-\Qm\left(\frac{\widehat a_js_{\mu,n}}{\widehat q}\right)\right\}\\
&\quad+\sqrt n\,\Qm\left(\frac{\widehat a_jr_n}{\widehat q}\right).
\end{aligned}
\]
We show that the structural term, local signal
error, outcome noise difference, regression estimation
error, and model remainder are all $o_p(1)$.

\emph{Structural term.}
Writing $g(x)=\mathbf t^\top\bfphi(x)$ in \eqref{eq:balance} gives
$\sqrt n\,\Qm(\widehat a_jg/\widehat q)=0$.

\emph{Local signal.}
By the change-of-measure identity, orthonormality of the structural basis,
and Bessel's inequality,
\[
\begin{aligned}
\left\|\EQ\left(\frac{\bfphi f}{\widehat q\widehat d}\right)\right\|^2
&=\sum_{\ell\le k}
\left\{\EQ\left(\frac{\phi_\ell f}{\widehat q\widehat d}\right)\right\}^2
=\sum_{\ell\le k}
\left\{\EP\left(\frac{q\phi_\ell f}{\widehat q\widehat d}\right)\right\}^2\\
&=\sum_{\ell\le k}
\ip{\phi_\ell}{\frac{qd}{\widehat q\widehat d}f}^2
\le\left\|\frac{qd}{\widehat q\widehat d}f\right\|_{\Hh}^2\\
&=\EP\left\{\frac{f^2}{d}
\left(\frac{qd}{\widehat q\widehat d}\right)^2\right\}
\le C\nH f^2,
\end{aligned}
\]
where the inequality uses the bounded nuisance ratios.
By the conditional analogue of \eqref{eq:basis-moment},
$\|(\Qm-\EQ)(\bfphi f/(\widehat q\widehat d))\|=O_p(m^{-1/2})$.
Thus $\Delta\bm\gamma_j^\top\Qm(\bfphi f/(\widehat q\widehat d))
=O_p(m^{-1/2})$.
Moreover, boundedness of $w_j^*$ and conditional
Markov's inequality give
$(\Qm-\EQ)(w_j^*f)=O_p(m^{-1/2})$.

By $w_j^*=a_j^*/\widehat q$, the triangle
inequality, and the boundedness conditions in
Assumptions~\ref{ass:calibration}(ii) and
\ref{ass:fitted},
\begin{equation}
\begin{aligned}
\left\|w_j^*-\frac{u_j}{qd}\right\|_{L^2(Q_X)}
&=\left\|\frac{a_j^*-u_j/d}{\widehat q}
+\frac{u_j(q-\widehat q)}{dq\widehat q}
\right\|_{L^2(Q_X)}\\
&\le\left\|\frac{a_j^*-u_j/d}{\widehat q}
\right\|_{L^2(Q_X)}
+\left\|\frac{u_j(q-\widehat q)}{dq\widehat q}
\right\|_{L^2(Q_X)}\\
&\le C\left\|a_j^*-\frac{u_j}{d}
\right\|_{L^2(P_X)}
+C\|\widehat q-q\|_{L^2(P_X)}
=o_p(1).
\end{aligned}
\label{eq:prf-w-convergence}
\end{equation}
By the change-of-measure identity and Cauchy--Schwarz,
\[
\begin{aligned}
|\EQ(w_j^*f)-\ip{u_j}f|
&=\left|\EQ\left\{
\left(w_j^*-\frac{u_j}{qd}\right)f
\right\}\right|\\
&\le\left\|w_j^*-\frac{u_j}{qd}
\right\|_{L^2(Q_X)}\|f\|_{L^2(Q_X)}
=o_p(1).
\end{aligned}
\]
Consequently,
\[
\begin{aligned}
\Qm\left(\frac{\widehat a_jf}{\widehat q}\right)
&=\mathbb Q_m(w_j^*f)
-\Delta\boldsymbol\gamma_j^\top
\mathbb Q_m\left(\frac{\boldsymbol\phi f}{\widehat q\widehat d}\right)\\
&=\EQ(w_j^*f)+(\Qm-\EQ)(w_j^*f)
-\Delta\bm\gamma_j^\top
\Qm\left(\frac{\bfphi f}{\widehat q\widehat d}\right)\\
&=\EQ(w_j^*f)+O_p(m^{-1/2})\\
&=\ip{u_j}f+o_p(1).
\end{aligned}
\]

\emph{Outcome noise.}
Using $\widehat a_j=a_j^*-
\bfphi^\top\Delta\bm\gamma_j/\widehat d$
and $w_j^*=a_j^*/\widehat q$, the term we need to control is 
\[
\begin{aligned}
&\quad \sqrt n\left\{
\Qm\left[
\left(\frac{\widehat a_j}{\widehat q}
-\frac{u_j}{qd}\right)\varepsilon_{E,n}
\right]
-\Pn\left[
\frac{1-T}{1-e}
\left(\widehat a_j-\frac{u_j}{d}\right)
\varepsilon_{0,n}
\right]\right\}\\
&=\sqrt n\,\Qm\left[
\left(w_j^*-\frac{u_j}{qd}\right)
\varepsilon_{E,n}\right]
-\sqrt n\,\Pn\left[
\frac{1-T}{1-e}
\left(a_j^*-\frac{u_j}{d}\right)
\varepsilon_{0,n}\right]\\
&\quad-\sqrt n\,\Delta\boldsymbol\gamma_j^\top
\Qm\left(
\frac{\boldsymbol\phi\varepsilon_{E,n}}{\widehat q\widehat d}
\right)
+\sqrt n\,\Delta\boldsymbol\gamma_j^\top
\Pn\left(
\frac{(1-T)\boldsymbol\phi\varepsilon_{0,n}}
{(1-e)\widehat d}
\right).
\end{aligned}
\]

Conditional on the training data, the first two
terms are zero mean and independent. Their combined
conditional variance is
\[
\begin{aligned}
&\quad\frac nm\EQ\left[
\sigma_{E,n}^2
\left(w_j^*-\frac{u_j}{qd}\right)^2
\right]
+\EP\left[
\frac{\sigma_{0,n}^2}{1-e}
\left(a_j^*-\frac{u_j}{d}\right)^2
\right]\\
&\le C\left\{
\left\|w_j^*-\frac{u_j}{qd}
\right\|_{L^2(Q_X)}^2
+\left\|a_j^*-\frac{u_j}{d}
\right\|_{L^2(P_X)}^2
\right\}
=o_p(1),
\end{aligned}
\]
by Assumption~\ref{ass:fitted} and \eqref{eq:prf-w-convergence}. Since both terms are conditionally
centered, conditional Chebyshev's inequality
shows that each is $o_p(1)$.

The remaining two terms are $o_p(1)$ by the
conditional variance argument in the proof of
Theorem~\ref{thm:score}, since
$\|\widehat{\mathbf M}\|_{\op}=O_p(1)$ and
$\|\Delta\bm\gamma_j\|^2=O_p(m^{-1})=o_p(1)$.

\emph{Regression error.}
Recall that $s_{\mu,n}=\widehat\mu_0-\mu_{0,n}$ and define
\[
\mathbf B_{\mu,n}
=\Qm\left(\frac{\bfphi s_{\mu,n}}
{\widehat q\widehat d}\right)
-\Pn\left(\frac{(1-T)\bfphi s_{\mu,n}}
{(1-e)\widehat d}\right).
\]
Using $\widehat a_j=a_j^*-
\bfphi^\top\Delta\bm\gamma_j/\widehat d$
and $w_j^*=a_j^*/\widehat q$, we obtain
\[
\begin{aligned}
&\quad\sqrt n\left\{
\Pn\left(\frac{(1-T)\widehat a_js_{\mu,n}}{1-e}\right)
-\Qm\left(\frac{\widehat a_js_{\mu,n}}{\widehat q}\right)
\right\}\\
&=\sqrt n\,\Delta\bm\gamma_j^\top\mathbf B_{\mu,n}+\sqrt n\left\{
\Pn\left(\frac{(1-T)a_j^*s_{\mu,n}}{1-e}\right)
-\Qm(w_j^*s_{\mu,n})\right\}
\end{aligned}
\]

For the empirical projection term, trial randomization
and the change-of-measure identity give
\[
E(\mathbf B_{\mu,n}\mid\mathcal T)
=\EQ\left(\frac{\bfphi s_{\mu,n}}{\widehat q\widehat d}\right)
-\EP\left(\frac{(1-T)\bfphi s_{\mu,n}}{(1-e)\widehat d}\right)
=\EP\left\{\frac{\bfphi s_{\mu,n}}{\widehat d}
\left(\frac q{\widehat q}-1\right)\right\}.
\]
By the leverage bound and bounded fitted weights,
Cauchy--Schwarz gives
\[
\begin{aligned}
\|E(\mathbf B_{\mu,n}\mid\mathcal T)\|
&=\left\|\EP\left(\frac{\bfphi s_{\mu,n}(q-\widehat q)}
{\widehat q\widehat d}\right)\right\|
\le\EP\left(\frac{\|\bfphi\||s_{\mu,n}||q-\widehat q|}
{\widehat q\widehat d}\right)\\
&\le C\,\EP(|s_{\mu,n}||\widehat q-q|)
\le C\,\|s_{\mu,n}\|_2\|\widehat q-q\|_2.
\end{aligned}
\]
Similarly, conditional independence of the evaluation
samples and trial randomization yield
\[
\begin{aligned}
E\left\{\|\mathbf B_{\mu,n}
-E(\mathbf B_{\mu,n}\mid\mathcal T)\|^2
\mid\mathcal T\right\}&\le\frac1m\EQ\left(
\frac{\|\bfphi\|^2s_{\mu,n}^2}{\widehat q^2\widehat d^2}
\right)
+\frac1n\EP\left(
\frac{\|\bfphi\|^2s_{\mu,n}^2}{(1-e)\widehat d^2}
\right)\\
&\le C\left\{
\frac1m\EP(qs_{\mu,n}^2)+\frac1n\EP(s_{\mu,n}^2)
\right\}\le\frac{C}{n}\|s_{\mu,n}\|_2^2.
\end{aligned}
\]
Consequently, Cauchy--Schwarz gives
\[
\begin{aligned}
\sqrt n|\Delta\bm\gamma_j^\top\mathbf B_{\mu,n}|
&\le\sqrt n\|\Delta\bm\gamma_j\|
\left\{\|\mathbf B_{\mu,n}
-E(\mathbf B_{\mu,n}\mid\mathcal T)\|
+\|E(\mathbf B_{\mu,n}\mid\mathcal T)\|\right\}\\
&=O_p\left\{
\frac{1}{\sqrt n}\|s_{\mu,n}\|_2
+\|s_{\mu,n}\|_2\|\widehat q-q\|_2
\right\}=o_p(1),
\end{aligned}
\]
by \eqref{eq:product-rate}.

For the population-calibrated term, 
\[
\begin{aligned}
&\quad \sqrt n\left|E\left\{
\Pn\left(\frac{(1-T)a_j^*s_{\mu,n}}{1-e}\right)
-\Qm(w_j^*s_{\mu,n})
\middle|\mathcal T\right\}\right|\\
&=\sqrt n\left|\EP(a_j^*s_{\mu,n})
-\EQ(w_j^*s_{\mu,n})\right|\\
&=\sqrt n\left|\EP\left\{
a_j^*s_{\mu,n}
\left(1-\frac q{\widehat q}\right)\right\}\right|\\
&\le C\sqrt n\,\|s_{\mu,n}\|_2
\|\widehat q-q\|_2=o_p(1),
\end{aligned}
\]
by Cauchy--Schwarz and \eqref{eq:product-rate}.
The conditional variance argument in the proof
of Theorem~\ref{thm:score} applies with fitted
weights, giving a bound of
$C\|s_{\mu,n}\|_2^2=o_p(1)$.
Conditional Chebyshev's inequality therefore
shows that this term is $o_p(1)$.

\emph{Model remainder.} The argument in the proof of Theorem~\ref{thm:score} remains valid with estimated nuisance functions, since $\|\widehat a_j/\widehat q\|_\infty=O_p(1)$.

\end{proof}

\subsection{Finite Gaussian minimax decisions}\label{prf:finite-selection}

\begin{proof}[Proof of Proposition~\ref{prop:finite-selection}]
Fix $j$, write $\mathcal W=\mathcal W_j$ for simplicity, and let $d=\dim(\mathcal W)$.
If $d=0$, all candidate discrepancies are zero and the result is immediate.
Otherwise, choose an orthonormal basis $e_1,\ldots,e_d$ of $\mathcal W$ and set
\(
\mathbf Y=(Z_{\Gg}(e_\ell))_{\ell=1}^d
\)
and
\(
\boldsymbol\nu_i=(\ip{\nu_i}{e_\ell})_{\ell=1}^d
\).
Under discrepancy $\nu_i$, $\mathbf Y\sim N_d(\boldsymbol\nu_i,I_d)$.
For $\mathbf y\in\R^d$, let
$\varphi_i(\mathbf y)=(2\pi)^{-d/2}
\exp\{-\|\mathbf y-\boldsymbol\nu_i\|^2/2\}$
denote its Gaussian density. Write
$R_i=R_{\nu_i}$ and $M=\max_i|\beta_i|$.

Since every candidate discrepancy $\nu_i$ belongs to $\mathcal W$, the measurements along $\mathcal W^\perp$ are independent of $\mathbf Y$ and have the same distribution under all candidates. By conditional Jensen's inequality, averaging over these additional measurements cannot increase the risk under any candidate. Thus, it suffices to consider decisions based on $\mathbf Y$.

\emph{Minimax decisions.}
Consider a finite game with positive normalizers $r_i$. For $\bm\pi\in\Delta_N$, define the prior-weighted risk $\mathcal L_{\bm\pi}(\delta)=\sum_i(\pi_i/r_i)R_i(\delta)$ and its minimum $B(\bm\pi)=\inf_\delta\mathcal L_{\bm\pi}(\delta)$. Write
$p_{\bm\pi}(\mathbf y)=\sum_i(\pi_i/r_i)\varphi_i(\mathbf y)$,
$s_{\bm\pi}(\mathbf y)=\sum_i(\pi_i/r_i)\beta_i\varphi_i(\mathbf y)$,
and $\delta_{\bm\pi}=s_{\bm\pi}/p_{\bm\pi}$. Completing the square gives 
\[
\begin{aligned}
\mathcal L_{\bm\pi}(\delta)
&=\sum_i\frac{\pi_i}{r_i}R_i(\delta)=v_{\Gg}\sum_i\frac{\pi_i}{r_i}
+\sum_i\frac{\pi_i}{r_i}
  E_{\nu_i}\{\delta(\mathbf Y)-\beta_i\}^2\\
&=v_{\Gg}\sum_i\frac{\pi_i}{r_i}
  +\int_{\R^d}\left\{p_{\bm\pi}\delta^2-2s_{\bm\pi}\delta
    +\sum_i\frac{\pi_i}{r_i}\beta_i^2\varphi_i\right\}\,d\mathbf y\\
&=v_{\Gg}\sum_i\frac{\pi_i}{r_i}
  +\int_{\R^d}\left\{\sum_i\frac{\pi_i}{r_i}\beta_i^2\varphi_i
            -\frac{s_{\bm\pi}^2}{p_{\bm\pi}}\right\}\,d\mathbf y
  +\int_{\R^d}p_{\bm\pi}\left(\delta-\frac{s_{\bm\pi}}{p_{\bm\pi}}\right)^2\,d\mathbf y\\
&=B(\bm\pi)+\int_{\R^d}p_{\bm\pi}(\delta-\delta_{\bm\pi})^2\,d\mathbf y.
\end{aligned}
\]
Here $B(\bm\pi)=v_{\Gg}\sum_i(\pi_i/r_i)+\int_{\R^d}g_{\bm\pi}(\mathbf y)\,d\mathbf y$ and
$g_{\bm\pi}(\mathbf y)=\sum_i(\pi_i/r_i)\beta_i^2\varphi_i(\mathbf y)-s_{\bm\pi}(\mathbf y)^2/p_{\bm\pi}(\mathbf y)$.
Since $p_{\bm\pi}>0$, the Bayes decision $\delta_{\bm\pi}$ is unique up to Gaussian null sets. Moreover, $|\delta_{\bm\pi}|\leq M$.

The function $B$ is concave on $\Delta_N$, since for any $\bm\pi,\widetilde{\bm\pi}\in\Delta_N$ and $t\in[0,1]$,
\[
\begin{aligned}
B\{(1-t)\bm\pi+t\widetilde{\bm\pi}\}
&=\inf_\delta\left\{(1-t)\mathcal L_{\bm\pi}(\delta)+t\mathcal L_{\widetilde{\bm\pi}}(\delta)\right\}\\
&\geq(1-t)\inf_\delta\mathcal L_{\bm\pi}(\delta)
+t\inf_\delta\mathcal L_{\widetilde{\bm\pi}}(\delta)\\
&=(1-t)B(\bm\pi)+tB(\widetilde{\bm\pi}).
\end{aligned}
\]

To establish continuity, let $\bm\pi^{(n)}\to\bm\pi$. Since $p_{\bm\pi}$ and $s_{\bm\pi}$ are linear in $\bm\pi$ and $p_{\bm\pi}>0$, we have $g_{\bm\pi^{(n)}}(\mathbf y)\to g_{\bm\pi}(\mathbf y)$ pointwise. Furthermore, using $\delta_{\bm\pi}=s_{\bm\pi}/p_{\bm\pi}$,
\[
\begin{aligned}
0\leq g_{\bm\pi}(\mathbf y)
&=\sum_i\frac{\pi_i}{r_i}\varphi_i(\mathbf y)
(\beta_i-\delta_{\bm\pi}(\mathbf y))^2\\
&\leq\sum_i\frac{\pi_i}{r_i}\beta_i^2\varphi_i(\mathbf y)
\leq M^2\sum_i\frac{\varphi_i(\mathbf y)}{r_i}.
\end{aligned}
\]
The upper bound is independent of $\bm\pi$ and integrable. Dominated convergence theorem yields $B(\bm\pi^{(n)})\to B(\bm\pi)$. Thus $B$ is continuous and concave on the compact simplex $\Delta_N$ and attains its maximum at some $\bm\pi^*$.

For $\bm\pi_t=(1-t)\bm\pi+t\widetilde{\bm\pi}$, write
$w_i=(\widetilde\pi_i-\pi_i)/r_i$,
$p_t=p_{\bm\pi_t}$, $s_t=s_{\bm\pi_t}$, and
$\delta_t=\delta_{\bm\pi_t}=s_t/p_t$.
Since $\dot p_t=\sum_iw_i\varphi_i$ and
$\dot s_t=\sum_iw_i\beta_i\varphi_i$, differentiation gives
\[
\begin{aligned}
\frac{d}{dt}B(\bm\pi_t)
&=v_{\Gg}\sum_i\frac{d}{dt}\left(\frac{\pi_{t,i}}{r_i}\right)
+\int_{\R^d}\left\{
\sum_i\frac{d}{dt}\left(\frac{\pi_{t,i}}{r_i}\right)\beta_i^2\varphi_i
-\frac{d}{dt}\left(\frac{s_t^2}{p_t}\right)
\right\}d\mathbf y\\
&=v_{\Gg}\sum_iw_i+\int_{\R^d}
\left\{\sum_iw_i\beta_i^2\varphi_i
-2\frac{s_t}{p_t}\dot s_t
+\frac{s_t^2}{p_t^2}\dot p_t\right\}d\mathbf y\\
&=v_{\Gg}\sum_iw_i+\int_{\R^d}
\sum_iw_i(\beta_i^2-2\beta_i\delta_t+\delta_t^2)
\varphi_i\,d\mathbf y\\
&=\sum_iw_i\left\{
v_{\Gg}+\int_{\R^d}(\beta_i-\delta_t)^2\varphi_i\,d\mathbf y
\right\}\\
&=\sum_iw_iR_i(\delta_t).
\end{aligned}
\]
Differentiation under the integral is justified by
$|\delta_t|\leq M$, which bounds the differentiated integrand
by $4M^2\sum_i|w_i|\varphi_i$.

Let $\bm\pi^*$ maximize $B$ on $\Delta_N$. For each $i$, consider
the path $\bm\pi_t$ with components
$\pi_{t,k}=(1-t)\pi_k^*+t\mathbf 1\{k=i\}$.
Since $\bm\pi_t\in\Delta_N$ and $B(\bm\pi_t)\leq B(\bm\pi^*)$,
\[
\begin{aligned}
0&\geq\left.\frac{d}{dt}B(\bm\pi_t)\right|_{t=0+}
=\sum_k\frac{\mathbf 1\{k=i\}-\pi_k^*}{r_k}
R_k(\delta_{\bm\pi^*})\\
&=\frac{R_i(\delta_{\bm\pi^*})}{r_i}
-\sum_k\frac{\pi_k^*}{r_k}R_k(\delta_{\bm\pi^*})
=\frac{R_i(\delta_{\bm\pi^*})}{r_i}-B(\bm\pi^*).
\end{aligned}
\]
Consequently,
\[
B(\bm\pi^*)\leq\inf_\delta\max_i\frac{R_i(\delta)}{r_i}
\leq\max_i\frac{R_i(\delta_{\bm\pi^*})}{r_i}\leq B(\bm\pi^*).
\]

For another minimax decision $\widetilde\delta$,
\[
\begin{aligned}
0&\leq\int_{\R^d}p_{\bm\pi^*}(\widetilde\delta-\delta_{\bm\pi^*})^2\,d\mathbf y
=\mathcal L_{\bm\pi^*}(\widetilde\delta)-B(\bm\pi^*)
=\sum_i\pi_i^*\frac{R_i(\widetilde\delta)}{r_i}-B(\bm\pi^*)\\
&\leq\sum_i\pi_i^*\max_k\frac{R_k(\widetilde\delta)}{r_k}-B(\bm\pi^*)
=\max_k\frac{R_k(\widetilde\delta)}{r_k}-B(\bm\pi^*)=0.
\end{aligned}
\]
The last equality follows from the minimax optimality of $\widetilde\delta$. Since $p_{\bm\pi^*}>0$ everywhere, the integral must vanish only if $\widetilde\delta=\delta_{\bm\pi^*}$ almost everywhere. Thus the minimax decision is unique up to Gaussian null sets. The argument applies to each oracle game with $r_i=1$ and to the adaptive game with its oracle-risk normalizers.

\emph{Bayes decision gradients.}
For $\mathbf y\in\R^d$, we define the $\mathcal W$-valued gradient
\begin{equation}
    \nabla\delta_{\bm\pi}(\mathbf y)
=\sum_{\ell=1}^d
\frac{\partial\delta_{\bm\pi}(\mathbf y)}{\partial y_\ell}e_\ell.
\label{eq:W-gradient}
\end{equation}
The likelihood ratios and posterior probabilities are
\[
\begin{aligned}
L_i(\mathbf y)
&=\frac{\varphi_i(\mathbf y)}{\varphi_0(\mathbf y)}
=\exp\{\boldsymbol\nu_i^\top\mathbf y-\nH{\nu_i}^2/2\},
\\
\omega_i(\mathbf y)
&=\frac{(\pi_i/r_i)L_i(\mathbf y)}
{\sum_k(\pi_k/r_k)L_k(\mathbf y)},
\end{aligned}
\]
where $\varphi_0$ is the $N_d(\mathbf0,I_d)$ density.

Since $\delta_{\bm\pi}=\sum_i\beta_i\omega_i$ and
$\partial L_i/\partial y_\ell=L_i\ip{\nu_i}{e_\ell}$,
\[
\begin{aligned}
\frac{\partial\delta_{\bm\pi}}{\partial y_\ell}
&=\sum_i\beta_i\frac{\partial\omega_i}{\partial y_\ell}
=\sum_i\beta_i\frac{\partial}{\partial y_\ell}
\left\{\frac{(\pi_i/r_i)L_i}{\sum_k(\pi_k/r_k)L_k}\right\}\\
&=\sum_i\beta_i\left\{
\frac{(\pi_i/r_i)L_i\ip{\nu_i}{e_\ell}}
{\sum_k(\pi_k/r_k)L_k}
-\frac{(\pi_i/r_i)L_i
\sum_k(\pi_k/r_k)L_k\ip{\nu_k}{e_\ell}}
{\left\{\sum_k(\pi_k/r_k)L_k\right\}^2}
\right\}\\
&=\sum_i\beta_i\omega_i
\left\{\ip{\nu_i}{e_\ell}
-\sum_k\omega_k\ip{\nu_k}{e_\ell}\right\}\\
&=\sum_i\beta_i\omega_i\ip{\nu_i}{e_\ell}
-\delta_{\bm\pi}\sum_k\omega_k\ip{\nu_k}{e_\ell}\\
&=\sum_i\omega_i(\beta_i-\delta_{\bm\pi})\ip{\nu_i}{e_\ell}.
\end{aligned}
\]
Since $\nu_i\in\mathcal W$,
\[
\begin{aligned}
\nabla\delta_{\bm\pi}(\mathbf y)
&=\sum_{\ell=1}^d
\frac{\partial\delta_{\bm\pi}(\mathbf y)}{\partial y_\ell}e_\ell=\sum_{\ell=1}^d\left\{
\sum_i\omega_i(\mathbf y)
(\beta_i-\delta_{\bm\pi}(\mathbf y))
\ip{\nu_i}{e_\ell}\right\}e_\ell\\
&=\sum_i\omega_i(\mathbf y)
(\beta_i-\delta_{\bm\pi}(\mathbf y))
\sum_{\ell=1}^d\ip{\nu_i}{e_\ell}e_\ell\\
&=\sum_i\omega_i(\mathbf y)
(\beta_i-\delta_{\bm\pi}(\mathbf y))\nu_i.
\end{aligned}
\]

Since $\nu_i\in\mathcal W$ and $Z_{\mathcal G}$ is linear,
\[
\boldsymbol\nu_i^\top\mathbf Y
=\sum_{\ell=1}^d
\langle\nu_i,e_\ell\rangle_{\mathcal H}
Z_{\mathcal G}(e_\ell)
=Z_{\mathcal G}\left(
\sum_{\ell=1}^d\langle\nu_i,e_\ell\rangle_{\mathcal H}e_\ell
\right)=Z_{\mathcal G}(\nu_i).
\]
Thus the likelihood ratios, posterior weights, and the
$\mathcal W$-valued gradient are independent of the choice of
orthonormal basis. Moreover, $\delta_{\bm\pi}$ is continuously differentiable on $\R^d$.

\emph{Computing gradient span.}
Let $\mathcal I_{\bm\pi}=\{i:\pi_i>0\}$ denote the active
support and set
$a_i=(\pi_i/r_i)e^{-\|\nu_i\|_{\mathcal H}^2/2}$
for $i\in\mathcal I_{\bm\pi}$. Define
$\mathcal B_{\bm\pi}=\{\nu_i+\nu_{i'}:
i,i'\in\mathcal I_{\bm\pi},\ i<i'\}$ and
\begin{equation}\label{eq:pair-generators}
v_{\bm\pi,b}
=\sum_{\substack{i<i',\ i,i'\in\mathcal I_{\bm\pi}\\
\nu_i+\nu_{i'}=b}}
a_ia_{i'}(\beta_i-\beta_{i'})(\nu_i-\nu_{i'}),
\qquad b\in\mathcal B_{\bm\pi}.
\end{equation}
We show that
\begin{equation}\label{eq:algebraic-gradient-span}
\operatorname{span}\{\nabla\delta_{\bm\pi}(\mathbf y):
\mathbf y\in\R^d\}
=\operatorname{span}\{v_{\bm\pi,b}:b\in\mathcal B_{\bm\pi}\}.
\end{equation}

For $b\in\mathcal W$, write
$\boldsymbol b=(\ip{b}{e_\ell})_{\ell=1}^d$.
Since $\sum_{i\in\mathcal I_{\bm\pi}}\omega_i(\mathbf y)=1$ and
$\omega_i(\mathbf y)=a_ie^{\boldsymbol\nu_i^\top\mathbf y}/
\sum_{k\in\mathcal I_{\bm\pi}}a_ke^{\boldsymbol\nu_k^\top\mathbf y}$,
grouping equal pair sums as in \eqref{eq:pair-generators} gives
\begin{equation}\label{eq:pair-expansion-proof}
\begin{aligned}
\nabla\delta_{\bm\pi}(\mathbf y)
&=\sum_{i\in\mathcal I_{\bm\pi}}
\omega_i(\mathbf y)
\{\beta_i-\delta_{\bm\pi}(\mathbf y)\}\nu_i\\
&=\sum_{i\in\mathcal I_{\bm\pi}}
\omega_i(\mathbf y)
\left\{\sum_{i'\in\mathcal I_{\bm\pi}}
\omega_{i'}(\mathbf y)(\beta_i-\beta_{i'})\right\}\nu_i\\
&=\sum_{i,i'\in\mathcal I_{\bm\pi}}
\omega_i(\mathbf y)\omega_{i'}(\mathbf y)
(\beta_i-\beta_{i'})\nu_i\\
&=\sum_{\substack{i<i',\ i,i'\in\mathcal I_{\bm\pi}}}
\omega_i(\mathbf y)\omega_{i'}(\mathbf y)
(\beta_i-\beta_{i'})(\nu_i-\nu_{i'})\\
&=\frac{
\displaystyle\sum_{\substack{i<i',\ i,i'\in\mathcal I_{\bm\pi}}}
a_ia_{i'}(\beta_i-\beta_{i'})(\nu_i-\nu_{i'})
e^{(\boldsymbol\nu_i+\boldsymbol\nu_{i'})^\top\mathbf y}}
{\displaystyle\left\{\sum_{k\in\mathcal I_{\bm\pi}}
a_ke^{\boldsymbol\nu_k^\top\mathbf y}\right\}^2}\\&=\frac{\displaystyle\sum_{b\in\mathcal B_{\bm\pi}}
v_{\bm\pi,b}e^{\boldsymbol b^\top\mathbf y}}
{\displaystyle\left\{\sum_{k\in\mathcal I_{\bm\pi}}
a_ke^{\boldsymbol\nu_k^\top\mathbf y}\right\}^2}.
\end{aligned}
\end{equation}
Since the denominator is strictly positive,
\[
\operatorname{span}\{\nabla\delta_{\bm\pi}(\mathbf y):
\mathbf y\in\R^d\}
\subseteq
\operatorname{span}\{v_{\bm\pi,b}:b\in\mathcal B_{\bm\pi}\}.
\]

For the reverse inclusion, let $u\in\mathcal W$ be orthogonal to every gradient $\nabla\delta_{\bm\pi}(\mathbf y)$. By \eqref{eq:pair-expansion-proof}, multiplying by the strictly positive denominator gives
\[
0=\sum_{b\in\mathcal B_{\bm\pi}}
\ip{u}{v_{\bm\pi,b}}e^{\boldsymbol b^\top\mathbf y},
\qquad \forall \mathbf y\in\R^d.
\]
Suppose $\mathcal B_{\bm\pi}$ is nonempty and enumerate its distinct elements as $b_1,\ldots,b_L$. Since the vectors $\boldsymbol b_m$ are distinct, we can choose $\boldsymbol\xi\in\R^d$ outside the finitely many hyperplanes
$(\boldsymbol b_m-\boldsymbol b_{m'})^\top\boldsymbol\xi=0$,
so that $\lambda_m=\boldsymbol b_m^\top\boldsymbol\xi$ are pairwise distinct.
Write $c_m=\ip{u}{v_{\bm\pi,b_m}}$. Substituting $\mathbf y=t\boldsymbol\xi$ yields
\[
\sum_{m=1}^L c_me^{t\lambda_m}=0,
\qquad \forall t\in\R.
\]
Differentiating $k$ times and evaluating at $t=0$, we obtain
\[
0=\left.\frac{d^k}{dt^k}
\sum_{m=1}^L c_me^{t\lambda_m}\right|_{t=0}
=\sum_{m=1}^L c_m\lambda_m^k,
\qquad k=0,\ldots,L-1.
\]
These $L$ equations form the linear system
\[
\underbrace{
\begin{pmatrix}
1 & 1 & \cdots & 1\\
\lambda_1 & \lambda_2 & \cdots & \lambda_L\\
\lambda_1^2 & \lambda_2^2 & \cdots & \lambda_L^2\\
\vdots & \vdots & & \vdots\\
\lambda_1^{L-1} & \lambda_2^{L-1} & \cdots & \lambda_L^{L-1}
\end{pmatrix}
}_{V}
\begin{pmatrix}
c_1\\ c_2\\ \vdots\\ c_L
\end{pmatrix}
=
\begin{pmatrix}
0\\ 0\\ \vdots\\ 0
\end{pmatrix}.
\]
The Vandermonde matrix $V$ satisfies
\[
\det V=\prod_{1\leq m<m'\leq L}
(\lambda_{m'}-\lambda_m)\ne0,
\]
since the $\lambda_m$ are pairwise distinct. Hence $V$ is invertible, so $c_m=0$ for every $m$, implying $\ip{u}{v_{\bm\pi,b}}=0$ for all $b\in\mathcal B_{\bm\pi}$.
Thus,
\[
\operatorname{span}\{v_{\bm\pi,b}:b\in\mathcal B_{\bm\pi}\}
\subseteq
\operatorname{span}\{\nabla\delta_{\bm\pi}(\mathbf y):\mathbf y\in\R^d\}.
\]
Together with the previously established inclusion, this proves
\eqref{eq:algebraic-gradient-span}.

\emph{Preservation and minimality.}
Let
\[
\mathcal D_j=\spanop\{
\nabla\delta_{\rho,s}^{(j)}(\mathbf y),
\nabla\delta_{\mathrm{ad}}^{(j)}(\mathbf y):
(\rho,s)\in\mathcal R_j\times\mathcal S_j,\
\mathbf y\in\R^d\},
\]
so that $\mathcal V_j^*=\mathcal V_{j-1}+\mathcal D_j$.
Fix a finite-dimensional $\mathcal V\supseteq\mathcal V_{j-1}$,
let $\Pi$ be its orthogonal projection, and write
$\mathcal U=\mathcal W+\mathcal V$.

We extend the domain of $\delta$ from $\R^d$
to $\mathcal U$ by setting
$\delta(z)=\delta((\ip{z}{e_\ell})_{\ell=1}^d)$
for $z\in\mathcal U$. The gradient of this extension is still the
$\mathcal W$-valued gradient in~\ref{eq:W-gradient}, evaluated at
$\mathbf y=(\ip{z}{e_\ell})_{\ell=1}^d$.
The minimax decisions on $\mathcal W$ remain optimal on $\mathcal U$, since the additional observations are independent, parameter-free Gaussian noise.

If $\mathcal V_j^*\subseteq\mathcal V$, every relevant
minimax decision $\delta$ satisfies
$\nabla\delta(z)\in\mathcal V$ for all $z\in\mathcal U$.

For $z\in\mathcal U$, let
$z_t=\Pi z+t(I-\Pi)z$, $t\in[0,1]$.
Then $z_0=\Pi z$, $z_1=z$, and
$\dot z_t=(I-\Pi)z\in\mathcal V^\perp$.
By the fundamental theorem of calculus and the multivariable chain rule,
\[
\begin{aligned}
\delta(z)-\delta(\Pi z)
&=\delta(z_1)-\delta(z_0)
=\int_0^1\frac{d}{dt}\delta(z_t)\,dt\\
&=\int_0^1
\left\langle\nabla\delta(z_t),
\frac{dz_t}{dt}\right\rangle_{\mathcal H}\,dt\\
&=\int_0^1
\left\langle\nabla\delta\{\Pi z+t(I-\Pi)z\},
(I-\Pi)z\right\rangle_{\mathcal H}\,dt=0.
\end{aligned}
\]
Thus $\delta(z)=\delta(\Pi z)$, so the minimax
decisions depend only on the measurements in $\mathcal V$.

For every $(\rho,s)\in\mathcal R_j\times\mathcal S_j$,
\[
\begin{aligned}
r_{\rho,s}^{(j)}
&\leq r_{\rho,s}^{(j)}(\Pi)
\leq\max_{\nu\in\Ff_{\rho,s}^{(j)}}R_\nu(\delta_{\rho,s}^{(j)})
=r_{\rho,s}^{(j)}.
\end{aligned}
\]
The oracle denominators now agree in the full and restricted games, so
\[
\begin{aligned}
A^{(j)}
&\leq A^{(j)}(\Pi)
\leq\max_{\substack{(\rho,s)\in\mathcal R_j\times\mathcal S_j\\
\nu\in\Ff_{\rho,s}^{(j)}}}
\frac{R_\nu(\delta_{\mathrm{ad}}^{(j)})}
{r_{\rho,s}^{(j)}(\Pi)}
=A^{(j)}.
\end{aligned}
\]

Conversely, suppose
$r_{\rho,s}^{(j)}(\Pi)=r_{\rho,s}^{(j)}$ for every
$(\rho,s)\in\mathcal R_j\times\mathcal S_j$ and
$A^{(j)}(\Pi)=A^{(j)}$, for some $\mathcal V\supseteq\mathcal V_{j-1}$.
Let $\delta$ be any oracle or adaptive minimax decision
in the full game, and let $\widetilde\delta$ be a minimizer
of the corresponding restricted game.
Since the minimax values and oracle normalizers agree,
$\widetilde\delta$ is also minimax in the full game.
By uniqueness,
\[
\delta(z)=\widetilde\delta(\Pi z)
\quad\text{for Lebesgue-almost every }z\in\mathcal U.
\]
For any $u\in\mathcal U\cap\mathcal V^\perp$ and $t\in\R$,
we have $\Pi(z+tu)=\Pi z$. Since translations preserve
Lebesgue null sets,
\[
\delta(z+tu)
=\widetilde\delta\{\Pi(z+tu)\}
=\widetilde\delta(\Pi z)
=\delta(z)
\]
for almost every $z\in\mathcal U$.
By continuity of $\delta$, this equality holds for every
$z\in\mathcal U$ and $t\in\R$. Differentiating at $t=0$ gives
\[
\begin{aligned}
0
&=\left.\frac{d}{dt}\delta(z+tu)\right|_{t=0}
=\left.\left\langle\nabla\delta(z+tu),
\frac{d}{dt}(z+tu)\right\rangle_{\mathcal H}\right|_{t=0}\\
&=\left.\ip{\nabla\delta(z+tu)}{u}\right|_{t=0}
=\ip{\nabla\delta(z)}{u}.
\end{aligned}
\]
Since $\nabla\delta(z)\in\mathcal W\subseteq\mathcal U$
and $\mathcal U=\mathcal V\oplus
(\mathcal U\cap\mathcal V^\perp)$, we conclude that
$\nabla\delta(z)\in\mathcal V$.
Applying this argument to every oracle and adaptive minimax
decision yields $\mathcal D_j\subseteq\mathcal V$, and hence
$\mathcal V_j^*=\mathcal V_{j-1}+\mathcal D_j\subseteq\mathcal V$. This proves minimality of $\mathcal V_j^*$.

\end{proof}

\subsection{Functional minimax approximation}\label{prf:unrestricted}
\begin{proof}[Proof of Lemma~\ref{prop:configuration-consistency}]
\phantomsection\label{prf:configuration-consistency}\label{prf:configuration-construction}
Write $K_{\rho,s}=\QG\Ff_{\rho,s}$,
and $\beta(f)=\ip{h_{\Gg}}{f}$. Let $P_f$ denote the distribution of
$Z_{\Gg}$ under discrepancy $f$, with expectation $E_f$.
Then $R_f(a)=v_{\Gg}+E_f\{a-\beta(f)\}^2$.

\emph{Projected ellipsoids.}
Let $T_s=(C_s^{\Gg})^{1/2}$. For $u\in\Gg^\perp$, $\QG u=u$ and
$\nH{C_s^{1/2}u}^2=\ip{u}{C_su}=\ip{u}{C_s^{\Gg}u}=\nH{T_su}^2$.
The support function of a set $K$ at $u$ is $\sup_{f\in K}\ip{u}{f}$.
Since $K_{\rho,s}=\rho\QG C_s^{1/2}B_{\Hh}$,
\[
\begin{aligned}
\sup_{f\in K_{\rho,s}}\ip{u}{f}
&=\rho\sup_{z\in B_{\Hh}}\ip{u}{\QG C_s^{1/2}z}
 =\rho\sup_{z\in B_{\Hh}}\ip{C_s^{1/2}u}{z}\\
&=\rho\nH{C_s^{1/2}u}=\rho\nH{T_su}
 =\sup_{f\in\rho T_sB_{\Gg^\perp}}\ip{u}{f}.
\end{aligned}
\]
Both sets are weakly compact and convex as bounded linear images of
closed Hilbert space unit balls. Equality of their support functions
and the separating hyperplane theorem give
$K_{\rho,s}=\rho T_sB_{\Gg^\perp}$, proving \eqref{eq:image}.

For the measurement directions $u_1,\ldots,u_K$ and
$u=\sum_{k=1}^K t_ku_k$, the same calculation gives
\[
\begin{aligned}
\sup_{\mathbf f\in\Ff_{\rho,s}^{\Pi}}\mathbf t^\top\mathbf f
&=\rho\nH{T_su}=\rho\{\ip{u}{C_s^{\Gg}u}\}^{1/2}\\
&=\rho\left\{\sum_{k,\ell=1}^K t_kt_\ell\ip{u_k}{C_s^{\Gg}u_\ell}\right\}^{1/2}
 =\rho(\mathbf t^\top\mathbf C_{s,\Pi}\mathbf t)^{1/2}.
\end{aligned}
\]
This is the support function of $\rho\mathbf C_{s,\Pi}^{1/2}B_{\R^K}$,
giving the ellipsoid following \eqref{eq:finite}.

\emph{(ii) Bounded radii.}
Fix $0\leq R<\infty$. For $0\leq\rho\leq R$, let
$\rho_j=\max(\mathcal R_j\cap[0,\rho])$ and choose
$s_j\in\mathcal S_j$ nearest to $s$.
For nonempty sets $A,B\subseteq\Gg^\perp$, define the
Hausdorff distance
\[
d_H(A,B)=\max\left\{
\sup_{x\in A}\inf_{y\in B}\nH{x-y},
\sup_{y\in B}\inf_{x\in A}\nH{x-y}
\right\}.
\]
For $t\in\{s,s_j\}$, the ellipsoid representation gives
\[
\begin{aligned}
\sup_{f\in K_{\rho,s}}\inf_{w\in K_{\rho_j,t}}\nH{f-w}
&=\sup_{z\in B_{\Gg^\perp}}\inf_{y\in B_{\Gg^\perp}}
  \nH{\rho T_sz-\rho_jT_ty}\\
&\leq\sup_{z\in B_{\Gg^\perp}}\nH{\rho T_sz-\rho_jT_tz}
 =\|\rho T_s-\rho_jT_t\|_{\op}.
\end{aligned}
\]
Interchanging the two sets gives the same bound for the reverse distance.

Let $\eta_j$ be the unit-radius covering error in
Assumption~\ref{ass:resolution}(iii). Since
$\rho_j\mathcal E_j(t)\subseteq\Ff_{\rho_j,t}^{(j)}\subseteq K_{\rho_j,t}$,
\[
\begin{aligned}
d_H(K_{\rho_j,t},\Ff_{\rho_j,t}^{(j)})
&=\sup_{z\in B_{\Gg^\perp}}\min_{w\in\Ff_{\rho_j,t}^{(j)}}\nH{\rho_jT_tz-w}\\
&\leq\sup_{z\in B_{\Gg^\perp}}\min_{\nu\in\mathcal E_j(t)}\nH{\rho_jT_tz-\rho_j\nu}\\
&=\rho_j\sup_{z\in B_{\Gg^\perp}}\min_{\nu\in\mathcal E_j(t)}\nH{T_tz-\nu}
 \leq\rho_j\eta_j.
\end{aligned}
\]

Continuity of the positive square root implies that $s\mapsto T_s$
is operator-norm continuous. By compactness of $\Ss$, it is uniformly
continuous and $D=\sup_{s\in\Ss}\|T_s\|_{\op}<\infty$.
The triangle inequality then gives
\begin{equation}\label{eq:configuration-mesh}
\begin{aligned}
d_H(K_{\rho,s},\Ff_{\rho_j,t}^{(j)})
&\leq d_H(K_{\rho,s},K_{\rho_j,t})+d_H(K_{\rho_j,t},\Ff_{\rho_j,t}^{(j)})\\
&\leq\|\rho T_s-\rho_jT_t\|_{\op}+\rho_j\eta_j\\
&=\|(\rho-\rho_j)T_s+\rho_j(T_s-T_t)\|_{\op}+\rho_j\eta_j\\
&\leq(\rho-\rho_j)\|T_s\|_{\op}+\rho_j\|T_s-T_t\|_{\op}+\rho_j\eta_j\\
&\leq D(\rho-\rho_j)+R\|T_s-T_t\|_{\op}+R\eta_j.
\end{aligned}
\end{equation}
By Assumption~\ref{ass:resolution}(i)--(ii) and uniform continuity
of $s\mapsto T_s$ on $\Ss$,
$\sup_{0\leq\rho\leq R}(\rho-\rho_j)\to0$ and
$\sup_{s\in\Ss}\|T_s-T_{s_j}\|_{\op}\to0$.
Together with $\eta_j\to0$ by Assumption~\ref{ass:resolution}(iii),
we obtain, for both $t=s$ and $t=s_j$,
\[
d_H(K_{\rho,s},\Ff_{\rho_j,t}^{(j)})
\leq\epsilon_j(R)
:=D\sup_{0\leq\rho\leq R}(\rho-\rho_j)
+R\sup_{s\in\Ss}\|T_s-T_{s_j}\|_{\op}
+R\eta_j\longrightarrow0.
\]

By the Cauchy--Schwarz inequality,
$M_R=\sup_{s\in\Ss}\sup_{f\in K_{R,s}}|\beta(f)|
\leq RD\nH{h_{\Gg}}<\infty$.
Consider $|\delta|\leq M_R$ and $f,w\in\Gg^\perp$ with
$|\beta(f)|,|\beta(w)|\leq M_R$.
For $\ell_f=\{\delta-\beta(f)\}^2$, we have $0\leq\ell_f\leq4M_R^2$.
In the Gaussian experiment \eqref{eq:gaussian}, write
$L_f=dP_f/dP_0=\exp\{Z_{\Gg}(f)-\nH{f}^2/2\}$.
Since $E_f\{Z_{\Gg}(u)\}=\ip{f}{u}$,
\[
\begin{aligned}
\KL(P_f,P_w)
&=E_f\left(\log\frac{dP_f}{dP_w}\right)=E_f\left(\log\frac{L_f}{L_w}\right)\\
&=E_f\left\{Z_{\Gg}(f-w)-\frac12\nH{f}^2
+\frac12\nH{w}^2\right\}\\
&=\ip{f}{f-w}-\frac12\nH{f}^2+\frac12\nH{w}^2\\
&=\frac12\{\nH{f}^2-2\ip{f}{w}+\nH{w}^2\}
=\frac12\nH{f-w}^2.
\end{aligned}
\]
By Pinsker's inequality,
$d_{\mathrm{TV}}(P_f,P_w)
\leq\sqrt{\KL(P_f,P_w)/2}=\nH{f-w}/2$.
Hence
\begin{equation}\label{eq:bounded-radius-risk}
\begin{aligned}
|R_f(\delta)-R_w(\delta)|
&=|E_f\ell_f-E_w\ell_w|
 \leq|E_f\ell_f-E_w\ell_f|+E_w|\ell_f-\ell_w|\\
&\leq4M_R^2d_{\mathrm{TV}}(P_f,P_w)
 +|\beta(f)-\beta(w)|E_w|2\delta-\beta(f)-\beta(w)|\\
&\leq2M_R^2\nH{f-w}+4M_R|\ip{h_{\Gg}}{f-w}|\\
&\leq(2M_R^2+4M_R\nH{h_{\Gg}})\nH{f-w}=:L_R\nH{f-w}.
\end{aligned}
\end{equation}

By \eqref{eq:configuration-generation},
$\Ff_{\rho,s}^{(j)}=\Ff_{\rho_j,s}^{(j)}\subseteq K_{\rho,s}$,
so the difference in \eqref{eq:finite-risk-transfer} is nonnegative.
Using \eqref{eq:configuration-mesh} with $t=s$ gives
\[
\begin{aligned}
\sup_{f\in K_{\rho,s}}R_f(\delta)-\max_{\nu\in\Ff_{\rho,s}^{(j)}}R_\nu(\delta)
&=\sup_{f\in K_{\rho,s}}\min_{\nu\in\Ff_{\rho,s}^{(j)}}
  \{R_f(\delta)-R_\nu(\delta)\}\\
&\leq L_R\sup_{f\in K_{\rho,s}}\min_{\nu\in\Ff_{\rho,s}^{(j)}}\nH{f-\nu}\\
&=L_Rd_H(K_{\rho,s},\Ff_{\rho,s}^{(j)})
 \leq L_R\epsilon_j(R)=:b_j(R).
\end{aligned}
\]
This proves \eqref{eq:finite-risk-transfer}.

\emph{(iii) Oracle risks.}
Write $r(K)=\inf_a\sup_{f\in K}R_f(a)$.
For nonempty sets $K,K'\subseteq\bigcup_{s\in\Ss}K_{R,s}$,
$|\beta(f)|\leq M_R$ on both sets. Thus clipping decisions
to $[-M_R,M_R]$ does not increase squared error, and the
infima defining $r(K)$ and $r(K')$ may be restricted to
$|a|\leq M_R$. Hence
\begin{equation}\label{eq:oracle-equicontinuity}
\begin{aligned}
|r(K)-r(K')|
&=\left|\inf_{|a|\leq M_R}\sup_{f\in K}R_f(a)
-\inf_{|a|\leq M_R}\sup_{w\in K'}R_w(a)\right|\\
&\leq\sup_{|a|\leq M_R}\left|\sup_{f\in K}R_f(a)
-\sup_{w\in K'}R_w(a)\right|\\
&=\sup_{|a|\leq M_R}\max\Bigl\{
\sup_{f\in K}\inf_{w\in K'}\{R_f(a)-R_w(a)\},\sup_{w\in K'}\inf_{f\in K}\{R_w(a)-R_f(a)\}\Bigr\}\\
&\leq L_R\max\left\{
\sup_{f\in K}\inf_{w\in K'}\nH{f-w},
\sup_{w\in K'}\inf_{f\in K}\nH{f-w}\right\}\\
&=L_Rd_H(K,K').
\end{aligned}
\end{equation}
In particular, $0\leq r_{\rho,s}-r_{\rho,s}^{(j)}\leq b_j(R)$ for $\rho\leq R$.

For large radii, we use a one-dimensional normal submodel.
If $h_{\Gg}=0$, then $r_{\rho,s}=r_{\rho,s}^{(j)}=v_{\Gg}=V$, so (ii) is immediate.
Suppose $h_{\Gg}\ne0$. Fix $s$ and $u=T_sz$ with $\nH{u}=1$.
Since $tu\in K_{R,s}$ for $|t|\leq R/\nH{z}$, the submodel
$f=tu$ gives $Y=Z_{\Gg}(u)\sim N(t,1)$ and
$\beta(tu)=t\ip{h_{\Gg}}{u}$. 

Since $L_{tu}=\exp(tY-t^2/2)$ depends only on $Y$,
$Y$ is sufficient for $t$ and $E_{tu}(a\mid Y)=E_0(a\mid Y)$.
For $\ip{h_{\Gg}}{u}\ne0$, let
$\delta_0(Y)=E_0(a\mid Y)/\ip{h_{\Gg}}{u}$.
Conditioning on $Y$ and applying Jensen's inequality therefore gives
\[
\begin{aligned}
r_{R,s}
&=\inf_a\sup_{f\in K_{R,s}}R_f(a)
\geq\inf_a\sup_{f=tu,\,|t|\leq R/\nH{z}}R_f(a)\\
&=v_{\Gg}+\inf_a\sup_{f=tu,\,|t|\leq R/\nH{z}}
E_f\left[E_f\{(a-\beta(f))^2\mid Y\}\right]\\
&\geq v_{\Gg}+\inf_a\sup_{f=tu,\,|t|\leq R/\nH{z}}
E_f\left[\{E_f(a\mid Y)-t\ip{h_{\Gg}}{u}\}^2\right]\\
&=v_{\Gg}+\ip{h_{\Gg}}{u}^2\inf_{\delta_0}\sup_{|t|\leq R/\nH{z}}
E_t\{\delta_0(Y)-t\}^2\\
&=v_{\Gg}+\ip{h_{\Gg}}{u}^2\inf_{\delta_0}\sup_{|t|\leq R/\nH{z}}
R_t(\delta_0)
=v_{\Gg}+\ip{h_{\Gg}}{u}^2r_{\mathrm{BNM}}(R/\nH{z}).
\end{aligned}
\]
The lower bound also holds when $\ip{h_{\Gg}}{u}=0$ since $r_{R,s}\geq v_{\Gg}$.

Since $T_s$ is self-adjoint and injective by
Assumption~\ref{ass:resolution}(i),
$\overline{\operatorname{ran}(T_s)}=(\ker T_s)^\perp=\Gg^\perp$.
Also, $r_{R,s}$ is nondecreasing in $R$ and bounded above by
the constant risk $V=v_{\Gg}+\nH{h_{\Gg}}^2$ of $Z_{\Gg}(h_{\Gg})$.
By \cite{Bickel1981Minimax}, $r_{\mathrm{BNM}}(b)\uparrow1$ as $b\to\infty$.
Hence
\[
\begin{aligned}
V\geq\lim_{R\to\infty}r_{R,s}
&\geq v_{\Gg}+\liminf_{R\to\infty}\sup_{\nH{T_sz}=1}
\ip{h_{\Gg}}{T_sz}^2r_{\mathrm{BNM}}(R/\nH{z})\\
&\geq v_{\Gg}+\sup_{\nH{T_sz}=1}
\ip{h_{\Gg}}{T_sz}^2\lim_{R\to\infty}r_{\mathrm{BNM}}(R/\nH{z})\\
&=v_{\Gg}+\sup_{u\in\operatorname{ran}(T_s),\,\nH{u}=1}\ip{h_{\Gg}}{u}^2\\
&=v_{\Gg}+\sup_{u\in\Gg^\perp,\,\nH{u}=1}\ip{h_{\Gg}}{u}^2
=v_{\Gg}+\nH{h_{\Gg}}^2=V.
\end{aligned}
\]

For fixed $R$, \eqref{eq:oracle-equicontinuity} gives
$|r_{R,s}-r_{R,t}|\leq RL_R\|T_s-T_t\|_{\op}$,
so $s\mapsto r_{R,s}$ is continuous.
Since $\Ss$ is compact and $r_{R,s}\uparrow V$ for each $s\in\Ss$,
Dini's theorem gives uniform convergence along integer radii.
By monotonicity, $0\leq V-r_{R,s}\leq V-r_{\lfloor R\rfloor,s}$,
and hence
\begin{equation}\label{eq:oracle-tail}
\omega(R):=V-\inf_{s\in\Ss}r_{R,s}
=\sup_{s\in\Ss}(V-r_{R,s})\longrightarrow0.
\end{equation}

For $\rho\geq R$, nesting of the finite classes in the radius gives
\[
r_{\rho,s}-r_{\rho,s}^{(j)}
\leq V-r_{R,s}^{(j)}
=(V-r_{R,s})+(r_{R,s}-r_{R,s}^{(j)})\leq\omega(R)+b_j(R).
\]
Combining this with the bound for $\rho\leq R$, this gives
$0\leq e_j\leq\omega(R)+b_j(R)$.
Letting $j\to\infty$ at fixed $R$ and then $R\to\infty$ proves
\eqref{eq:uniform-configuration-oracle}.
\end{proof}

\begin{proof}[Proof of Theorem~\ref{thm:selection-limit}]
\phantomsection\label{prf:selection-limit}
Use the notation of the preceding proof and let
$\mathcal A_j=\sigma\{Z_{\Gg}(u):u\in\mathcal V_j\}$.
By the factorization in the proof of Proposition~\ref{prop:finite-selection},
the computed decisions in \eqref{eq:joint-space} are $\mathcal A_j$-measurable.

\emph{Oracle risks.}
Fix $0\leq R<\infty$, $\rho\leq R$, and $s\in\Ss$, and choose
$(\rho_j,s_j)$ as in \eqref{eq:configuration-mesh}.
The computed oracle decision $\widehat a=\widehat\delta_{\rho_j,s_j}^{(j)}$
is a posterior mean of $\beta(\nu)$, $\nu\in\Ff_{\rho_j,s_j}^{(j)}$,
so $|\widehat a|\leq M_R$. By \eqref{eq:oracle-equicontinuity} and
\eqref{eq:configuration-mesh},
$|r_{\rho_j,s_j}^{(j)}-r_{\rho,s}|\leq b_j(R)$.
For each $f\in K_{\rho,s}$, choose
$\nu_f=\arg\min_{\nu\in\Ff_{\rho_j,s_j}^{(j)}}\nH{f-\nu}$.
Applying \eqref{eq:bounded-radius-risk}, \eqref{eq:configuration-mesh},
and \eqref{eq:oracle-numerical-accuracy} gives
\[
\begin{aligned}
r_{\rho,s}(\Pi_j)
&=\inf_{\delta:\,\mathcal A_j\text{-measurable}}
\sup_{f\in K_{\rho,s}}R_f(\delta)
\leq\sup_{f\in K_{\rho,s}}R_f(\widehat a)\\
&=\sup_{f\in K_{\rho,s}}
\{R_{\nu_f}(\widehat a)+R_f(\widehat a)-R_{\nu_f}(\widehat a)\}\\
&\leq\sup_{f\in K_{\rho,s}}
\{R_{\nu_f}(\widehat a)+L_R\nH{f-\nu_f}\}\\
&\leq\max_{\nu\in\Ff_{\rho_j,s_j}^{(j)}}R_\nu(\widehat a)
+L_R\sup_{f\in K_{\rho,s}}
\min_{\nu\in\Ff_{\rho_j,s_j}^{(j)}}\nH{f-\nu}\\
&\leq\max_{\nu\in\Ff_{\rho_j,s_j}^{(j)}}R_\nu(\widehat a)
+L_Rd_H(K_{\rho,s},\Ff_{\rho_j,s_j}^{(j)})\\
&\leq r_{\rho_j,s_j}^{(j)}+\gamma_j+L_R\epsilon_j(R)
\leq r_{\rho,s}+\gamma_j+2b_j(R).
\end{aligned}
\]

For $\rho\geq R$, the decision $Z_{\Gg}(h_{\Gg})$ is available because
$h_{\Gg}\in\mathcal V_j$, so
$r_{\rho,s}(\Pi_j)-r_{\rho,s}\leq V-r_{R,s}\leq\omega(R)$.
Every selected decision is feasible in the full experiment. Hence
\[
0\leq d_j:=\sup_{\rho,s}\{r_{\rho,s}(\Pi_j)-r_{\rho,s}\}
\leq\max\{\gamma_j+2b_j(R),\,\omega(R)\}.
\]
Letting $j\to\infty$ and then $R\to\infty$ gives $d_j\to0$.

\emph{Finite-game adaptation regret.}
For each grid pair,
$r_{\rho,s}/r_{\rho,s}^{(j)}
=1+(r_{\rho,s}-r_{\rho,s}^{(j)})/r_{\rho,s}^{(j)}\leq1+e_j/v_{\Gg}$.
Since $\Ff_{\rho,s}^{(j)}\subseteq K_{\rho,s}$,
\[
\begin{aligned}
A^{(j)}
&=\inf_a\max_{(\rho,s)\in\mathcal R_j\times\mathcal S_j}
   \max_{\nu\in\Ff_{\rho,s}^{(j)}}\frac{R_\nu(a)}{r_{\rho,s}^{(j)}}\\
&\leq\inf_a\max_{(\rho,s)\in\mathcal R_j\times\mathcal S_j}
   \left\{\frac{r_{\rho,s}}{r_{\rho,s}^{(j)}}
          \sup_{f\in K_{\rho,s}}\frac{R_f(a)}{r_{\rho,s}}\right\}\\
&\leq(1+e_j/v_{\Gg})\inf_a\sup_{\rho,s}\sup_{f\in K_{\rho,s}}
      \frac{R_f(a)}{r_{\rho,s}}=(1+e_j/v_{\Gg})A.
\end{aligned}
\]
Thus $\limsup_j A^{(j)}\leq A$.

Take a subsequence along which $A^{(j)}\to A_*:=\liminf_j A^{(j)}$
and write $\widehat\delta_j=\widehat\delta_{\mathrm{ad}}^{(j)}$.
At radius zero, $\Ff_{0,s}^{(j)}=\{0\}$ and $r_{0,s}^{(j)}=v_{\Gg}$,
so \eqref{eq:adaptive-numerical-accuracy} gives
\[
E_0\widehat\delta_j^2
=R_0(\widehat\delta_j)-v_{\Gg}\leq(A^{(j)}+\gamma_j)r_{0,s}^{(j)}-v_{\Gg}
=v_{\Gg}(A^{(j)}+\gamma_j-1).
\]
The trial-only decision gives $A\leq V/v_{\Gg}$.
Since $\{\widehat\delta_j\}$ is bounded in
$L^2(P_0)$, there exists a further subsequence converging weakly
to some $\delta_*\in L^2(P_0)$, written as
$\widehat\delta_j\rightharpoonup\delta_*$ in $L^2(P_0)$.
For $\mathcal A_\infty=\sigma(\bigcup_j\mathcal A_j)$, the subspace
$L^2(\mathcal A_\infty,P_0)$ is weakly closed and contains every
$\widehat\delta_j$, so $\delta_*$ is $\mathcal A_\infty$-measurable.

To pass the risk bounds to the weak limit, we first establish the
following joint lower semicontinuity property:
\begin{equation}\label{eq:decision-risk-liminf}
f_m\to f\text{ in }\Gg^\perp,\quad
a_m\rightharpoonup a\text{ in }L^2(P_0)
\quad\Longrightarrow\quad
R_f(a)\leq\liminf_{m\to\infty}R_{f_m}(a_m).
\end{equation}
Write $L_f=dP_f/dP_0=\exp\{Z_{\Gg}(f)-\nH{f}^2/2\}$ and
$\|X\|_{2,f}=(E_fX^2)^{1/2}$.
By Pinsker's inequality,
\[
\|\sqrt{L_{f_m}}-\sqrt{L_f}\|_{2,0}^2
\leq E_0|L_{f_m}-L_f|
=2d_{\mathrm{TV}}(P_{f_m},P_f)
\leq\nH{f_m-f}\longrightarrow0.
\]
For bounded $b$ with $\|b\|_{2,0}\leq1$,
$b\sqrt{L_{f_m}}\to b\sqrt{L_f}$ in $L^2(P_0)$.
Since $a_m-\beta(f_m)\rightharpoonup a-\beta(f)$,
\[
\begin{aligned}
\left|E_0\!\left[b\sqrt{L_f}\{a-\beta(f)\}\right]\right|
&=\lim_m\left|E_0\!\left[b\sqrt{L_{f_m}}
\{a_m-\beta(f_m)\}\right]\right|\\
&\leq\liminf_m\|b\|_{2,0}
\|\sqrt{L_{f_m}}\{a_m-\beta(f_m)\}\|_{2,0}\\
&\leq\liminf_m\|\sqrt{L_{f_m}}\{a_m-\beta(f_m)\}\|_{2,0}\\
&=\liminf_m\left[E_0\{L_{f_m}(a_m-\beta(f_m))^2\}\right]^{1/2}\\
&=\liminf_m\left[E_{f_m}\{(a_m-\beta(f_m))^2\}\right]^{1/2}\\
&=\liminf_m\{R_{f_m}(a_m)-v_{\Gg}\}^{1/2}.
\end{aligned}
\]
Taking the supremum over $b$ and squaring proves
\eqref{eq:decision-risk-liminf} by $L^2$ duality.

Fix $f\in K_{\rho,s}$ and $\rho\leq R$.
By \eqref{eq:configuration-mesh}, we can choose
$\nu_j\in\Ff_{\rho_j,s_j}^{(j)}$ with $\nH{\nu_j-f}\leq\epsilon_j(R)$.
Since $r_{\rho_j,s_j}^{(j)}\to r_{\rho,s}$,
\eqref{eq:decision-risk-liminf} and
\eqref{eq:adaptive-numerical-accuracy} give, along this subsequence,
\[
R_f(\delta_*)\leq\liminf_j R_{\nu_j}(\widehat\delta_j)
\leq\lim_j\{(A^{(j)}+\gamma_j)r_{\rho_j,s_j}^{(j)}\}=A_*r_{\rho,s}.
\]
Taking suprema gives
$A\leq\sup_{\rho,s}\sup_{f\in K_{\rho,s}}R_f(\delta_*)/r_{\rho,s}\leq A_*$.
Consequently, $A^{(j)}\to A$ and $R_f(\delta_*)\leq A r_{\rho,s}$
for every $f\in K_{\rho,s}$.

\emph{Adaptation regret on the selected measurements.}
For any fixed $s\in\Ss$, the bound $r_{\rho,s}\leq V$ gives
$R_f(\delta_*)\leq AV$ on
$\bigcup_{\rho\geq0}K_{\rho,s}=\operatorname{ran}(T_s)$.
For any $f\in\Gg^\perp$, choose $f_m\in\operatorname{ran}(T_s)$
with $f_m\to f$. By \eqref{eq:decision-risk-liminf},
$R_f(\delta_*)\leq\liminf_mR_{f_m}(\delta_*)\leq AV$.

For every $j$, let $a_j=E_0(\delta_*\mid\mathcal A_j)$.
Since $\mathcal A_j$ increases to $\mathcal A_\infty$, the $L^2$
martingale convergence theorem gives
$a_j\to E_0(\delta_*\mid\mathcal A_\infty)=\delta_*$ in $L^2(P_0)$.

The selected measurements have the same distribution under $P_f$ and
$P_{\Pi_j f}$, and $\beta(\Pi_j f)=\beta(f)$ because $\Pi_jh_{\Gg}=h_{\Gg}$.
Since $L_{\Pi_j f}$ is $\mathcal A_j$-measurable,
\[
E_{\Pi_j f}(\delta_*\mid\mathcal A_j)
=\frac{E_0(L_{\Pi_j f}\delta_*\mid\mathcal A_j)}{E_0(L_{\Pi_j f}\mid\mathcal A_j)}
=\frac{L_{\Pi_j f}E_0(\delta_*\mid\mathcal A_j)}{L_{\Pi_j f}}=a_j.
\]
Conditional Jensen's inequality therefore gives, for every $f\in\Gg^\perp$,
\[
\begin{aligned}
R_f(a_j)
&=R_{\Pi_j f}(a_j)
 =v_{\Gg}+E_{\Pi_j f}\!\left[\{E_{\Pi_j f}(\delta_*-\beta(f)\mid\mathcal A_j)\}^2\right]\\
&\leq v_{\Gg}+E_{\Pi_j f}\!\left[E_{\Pi_j f}\{(\delta_*-\beta(f))^2\mid\mathcal A_j\}\right]\\
&=v_{\Gg}+E_{\Pi_j f}\{\delta_*-\beta(f)\}^2=R_{\Pi_j f}(\delta_*)\leq AV.
\end{aligned}
\]

For $\rho\leq R$ and $f\in K_{\rho,s}$, $\nH{f}\leq RD$ and
$|\beta(f)|\leq M_R$. At the shift $2f$, both $a=a_j$ and $a=\delta_*$
satisfy $\|a-\beta(2f)\|_{2,2f}^2=R_{2f}(a)-v_{\Gg}\leq AV-v_{\Gg}$.
Using $L_f^2=\exp\{2Z_{\Gg}(f)-\nH{f}^2\}=e^{\nH{f}^2}L_{2f}$
and $\beta(2f)=2\beta(f)$, we obtain
\[
\begin{aligned}
|R_f(a_j)-R_f(\delta_*)|&=\left|E_f\{(a_j-\beta(f))^2
-(\delta_*-\beta(f))^2\}\right|\\
&=\left|E_0\!\left[(a_j-\delta_*)L_f
       \{a_j+\delta_*-2\beta(f)\}\right]\right|\\
&\leq \|a_j-\delta_*\|_{2,0}
       \left[E_0\!\left\{L_f^2(a_j+\delta_*-2\beta(f))^2\right\}\right]^{1/2}\\
&=\|a_j-\delta_*\|_{2,0}\,e^{\nH{f}^2/2}
       \|a_j+\delta_*-2\beta(f)\|_{2,2f}\\
&\leq \|a_j-\delta_*\|_{2,0}\,e^{\nH{f}^2/2}
       \bigl\{\|a_j-\beta(2f)\|_{2,2f}
       +\|\delta_*-\beta(2f)\|_{2,2f}+2|\beta(f)|\bigr\}\\
&\leq 2e^{R^2D^2/2}\{\sqrt{AV-v_{\Gg}}+M_R\}
       \|a_j-\delta_*\|_{2,0}\longrightarrow0.
\end{aligned}
\]
The bound is uniform over $\rho\leq R$, $s\in\Ss$, and $f\in K_{\rho,s}$.
Thus $R_f(a_j)\leq A r_{\rho,s}+o(1)$ on these classes.
For $\rho>R$, $R_f(a_j)\leq AV$ and $r_{\rho,s}\geq V-\omega(R)$.
Since $r_{\rho,s}(\Pi_j)\geq r_{\rho,s}\geq v_{\Gg}$,
\[
\begin{aligned}
\sup_{\rho\leq R,\,s\in\Ss}\sup_{f\in K_{\rho,s}}\frac{R_f(a_j)}{r_{\rho,s}(\Pi_j)}
&\leq\sup_{\rho\leq R,\,s\in\Ss}\frac{A r_{\rho,s}+o(1)}{r_{\rho,s}(\Pi_j)}
 \leq A+o(1),\\
\sup_{\rho>R,\,s\in\Ss}\sup_{f\in K_{\rho,s}}\frac{R_f(a_j)}{r_{\rho,s}(\Pi_j)}
&\leq\frac{AV}{\inf_{s\in\Ss}r_{R,s}}=\frac{AV}{V-\omega(R)}.
\end{aligned}
\]

The bound $r_{\rho,s}(\Pi_j)\leq r_{\rho,s}+d_j
\leq(1+d_j/v_{\Gg})r_{\rho,s}$ and feasibility of selected decisions
also give $A\leq(1+d_j/v_{\Gg})A(\Pi_j)$.
Combining the bounds yields
\[
\frac{A}{1+d_j/v_{\Gg}}\leq A(\Pi_j)
\leq\max\left\{A+o(1),\,\frac{AV}{V-\omega(R)}\right\}.
\]
Letting $j\to\infty$ and then $R\to\infty$ proves
\eqref{eq:unrestricted-convergence}.
\end{proof}

\subsection{Consistency and robustness}\label{prf:stability}

\begin{proof}[Proof of Proposition~\ref{prop:sieve}]

Since the Gaussian risks are nonnegative and the zero correction has fitted risk $\widehat V_n$, approximate optimality gives
\[
\lambda\|\widehat{\bfeta}\|^2
\leq\widehat{\mathcal J}_n(\widehat{\bfeta})
\leq\inf_{\bfeta}\widehat{\mathcal J}_n(\bfeta)+\delta_n
\leq\widehat{\mathcal J}_n(\mathbf0)+\delta_n
\leq V_+/v_-+\delta_n.
\]
Similarly, $\lambda\|\bfeta_*\|^2\leq\mathcal J(\bfeta_*)\leq\mathcal J(\mathbf0)\leq V_+/v_-$. Since $\delta_n\to0$ is deterministic, $\sup_n\delta_n<\infty$. Thus both coefficient vectors lie in the fixed ball $\{\bfeta:\|\bfeta\|\leq M\}$, where $M^2=(V_+/v_-+\sup_n\delta_n)/\lambda$.

For any $(\mathbf f,s)\in\mathcal D$, the quadratic risk representation yields
\[
\begin{aligned}
|\widehat R_{\mathbf f,n}(\widehat c_{\boldsymbol\eta,n})-R_{\mathbf f}(c_{\boldsymbol\eta})|&\leq|\widehat V_n-V|
+2|(\widehat{\boldsymbol\ell}_n-\boldsymbol\ell)^\top\boldsymbol\eta|
+|\boldsymbol\eta^\top(\widehat{\boldsymbol\Omega}_n-\boldsymbol\Omega)\boldsymbol\eta|\\
&\leq|\widehat V_n-V|
+2M\|\widehat{\boldsymbol\ell}_n-\boldsymbol\ell\|
+M^2\|\widehat{\boldsymbol\Omega}_n-\boldsymbol\Omega\|_{\mathrm{op}}
\xrightarrow{p}0.
\end{aligned}
\]
Since $\mathcal D$ is finite, the assumed convergence of the fitted quantities implies uniform convergence of the ridge objectives on this ball:
\[
\sup_{\|\bfeta\|\leq M}
|\widehat{\mathcal J}_n(\bfeta)-\mathcal J(\bfeta)|\pto0.
\]

The normalized quadratic risks are convex in $\bfeta$, and the ridge penalty makes $\mathcal J$ $2\lambda$-strongly convex with a unique minimizer $\bfeta_*$. Hence, by strong convexity, uniform convergence, and $o_p(1)$-approximate optimality,
\[
\begin{aligned}
\lambda\|\widehat{\bfeta}-\bfeta_*\|^2
&\leq\mathcal J(\widehat{\bfeta})-\mathcal J(\bfeta_*)\\
&\leq\widehat{\mathcal J}_n(\widehat{\bfeta})
-\widehat{\mathcal J}_n(\bfeta_*)
+2\sup_{\|\bfeta\|\leq M}
|\widehat{\mathcal J}_n(\bfeta)-\mathcal J(\bfeta)|
=o_p(1).
\end{aligned}
\]
Therefore, $\|\widehat{\bfeta}-\bfeta_*\|\pto0$.

Next, write $\widehat g_j=g_{\widehat{\bm\Lambda}_j,\widehat{\bm\alpha}_j}$ and $g_j=g_{\bm\Lambda_j,\bm\alpha_j}$. The the bounds on the basis parameters give
$|g_{\bm\Lambda,\bm\alpha}(\bfz)|\leq A_0\|\bfz\|e^{-c_-\|\bfz\|^2/2}$.
For any vector $\mathbf a$ and symmetric matrix $H$, differentiation gives
\[
\begin{aligned}
|D_{\bm\alpha}g_{\bm\Lambda,\bm\alpha}(\bfz)[\mathbf a]|
&=\left|\left.\frac{d}{dt}g_{\bm\Lambda,\bm\alpha+t\mathbf a}(\bfz)\right|_{t=0}\right|
=|\mathbf a^\top\bfz|e^{-\bfz^\top\bm\Lambda\bfz/2}\\
&\leq\|\mathbf a\|\|\bfz\|e^{-c_-\|\bfz\|^2/2},\\
|D_{\bm\Lambda} g_{\bm\Lambda,\bm\alpha}(\bfz)[H]|
&=\left|\left.\frac{d}{dt}g_{\bm\Lambda+tH,\bm\alpha}(\bfz)\right|_{t=0}\right|
=\frac12|\bm\alpha^\top\bfz|\,|\bfz^\top H\bfz|e^{-\bfz^\top\bm\Lambda\bfz/2}\\
&\leq\frac{A_0}{2}\|H\|_{\mathrm{op}}\|\bfz\|^3e^{-c_-\|\bfz\|^2/2}.
\end{aligned}
\]
Since $\widehat{\bm\Lambda}_j,\bm\Lambda_j\succeq c_-I_K$, we have
$(1-t)\bm\Lambda_j+t\widehat{\bm\Lambda}_j\succeq c_-I_K$
for every $t\in[0,1]$. The mean-value theorem implies
there exists $t_*\in(0,1)$ such that
\[
\begin{aligned}
\left|e^{-\bfz^\top\widehat{\bm\Lambda}_j\bfz/2}
-e^{-\bfz^\top\bm\Lambda_j\bfz/2}\right|
&=\left|\left.\frac{d}{dt}
e^{-\bfz^\top[(1-t)\bm\Lambda_j+t\widehat{\bm\Lambda}_j]\bfz/2}
\right|_{t=t_*}\right|\\
&=\frac12\left|\bfz^\top(\widehat{\bm\Lambda}_j-\bm\Lambda_j)\bfz\right|
e^{-\bfz^\top[(1-t_*)\bm\Lambda_j+t_*\widehat{\bm\Lambda}_j]\bfz/2}\\
&\leq\frac12\|\widehat{\bm\Lambda}_j-\bm\Lambda_j\|_{\mathrm{op}}
\|\bfz\|^2e^{-c_-\|\bfz\|^2/2}.
\end{aligned}
\]
Applying the triangle and Cauchy--Schwarz inequalities gives
\[
\begin{aligned}
|\widehat g_j(\bfz)-g_j(\bfz)|&=\left|(\widehat{\bm\alpha}_j^\top\bfz)e^{-\bfz^\top\widehat{\bm\Lambda}_j\bfz/2}
-(\bm\alpha_j^\top\bfz)e^{-\bfz^\top\bm\Lambda_j\bfz/2}\right|\\
&=\Big|((\widehat{\bm\alpha}_j-\bm\alpha_j)^\top\bfz)
e^{-\bfz^\top\widehat{\bm\Lambda}_j\bfz/2}
+(\bm\alpha_j^\top\bfz)
\left(e^{-\bfz^\top\widehat{\bm\Lambda}_j\bfz/2}
-e^{-\bfz^\top\bm\Lambda_j\bfz/2}\right)\Big|\\
&\leq|(\widehat{\bm\alpha}_j-\bm\alpha_j)^\top\bfz|
e^{-\bfz^\top\widehat{\bm\Lambda}_j\bfz/2}
+|\bm\alpha_j^\top\bfz|
\left|e^{-\bfz^\top\widehat{\bm\Lambda}_j\bfz/2}
-e^{-\bfz^\top\bm\Lambda_j\bfz/2}\right|\\
&\leq\|\widehat{\bm\alpha}_j-\bm\alpha_j\|
\|\bfz\|e^{-c_-\|\bfz\|^2/2}
+\frac{A_0}{2}\|\widehat{\bm\Lambda}_j-\bm\Lambda_j\|_{\mathrm{op}}
\|\bfz\|^3e^{-c_-\|\bfz\|^2/2}.
\end{aligned}
\]
Since
\[
\sup_{r\geq0}re^{-c_-r^2/2}=\frac1{\sqrt{ec_-}},
\qquad
\sup_{r\geq0}r^3e^{-c_-r^2/2}
=\left(\frac3{ec_-}\right)^{3/2},
\]
taking the supremum over $\bfz$ yields
\[
\begin{aligned}
\|\widehat g_j-g_j\|_\infty
&=\sup_{\bfz}|\widehat g_j(\bfz)-g_j(\bfz)|\\
&\leq\|\widehat{\bm\alpha}_j-\bm\alpha_j\|
\sup_{r\geq0}re^{-c_-r^2/2}
+\frac{A_0}{2}\|\widehat{\bm\Lambda}_j-\bm\Lambda_j\|_{\mathrm{op}}
\sup_{r\geq0}r^3e^{-c_-r^2/2}\\
&=\frac{\|\widehat{\bm\alpha}_j-\bm\alpha_j\|}{\sqrt{ec_-}}
+\frac{A_0}{2}\left(\frac3{ec_-}\right)^{3/2}
\|\widehat{\bm\Lambda}_j-\bm\Lambda_j\|_{\mathrm{op}}
\pto0.
\end{aligned}
\]
Moreover, since $J$ is fixed, we obtain $\max_{j\leq J}\|\widehat g_j-g_j\|_\infty\pto0$.

Further applying the triangle and Cauchy--Schwarz inequalities gives
\[
\begin{aligned}
\|\widehat c-c_*\|_\infty
&=\sup_{\bfz}\left|\sum_{j=1}^J(\widehat\eta_j-\eta_{*,j})\widehat g_j(\bfz)
+\sum_{j=1}^J\eta_{*,j}\{\widehat g_j(\bfz)-g_j(\bfz)\}\right|\\
&\leq\sum_{j=1}^J|\widehat\eta_j-\eta_{*,j}|\|\widehat g_j\|_\infty
+\sum_{j=1}^J|\eta_{*,j}|\|\widehat g_j-g_j\|_\infty\\
&\leq\max_j\|\widehat g_j\|_\infty\sum_{j=1}^J|\widehat\eta_j-\eta_{*,j}|
+\max_j\|\widehat g_j-g_j\|_\infty\sum_{j=1}^J|\eta_{*,j}|\\
&\leq\max_j\|\widehat g_j\|_\infty
\left(\sum_{j=1}^J1^2\right)^{1/2}
\left(\sum_{j=1}^J|\widehat\eta_j-\eta_{*,j}|^2\right)^{1/2}\\
&\quad+\max_j\|\widehat g_j-g_j\|_\infty
\left(\sum_{j=1}^J1^2\right)^{1/2}
\left(\sum_{j=1}^J|\eta_{*,j}|^2\right)^{1/2}\\
&=\sqrt J\|\widehat{\bfeta}-\bfeta_*\|\max_j\|\widehat g_j\|_\infty
+\sqrt J\|\bfeta_*\|\max_j\|\widehat g_j-g_j\|_\infty\\
&\leq\frac{A_0\sqrt J}{\sqrt{ec_-}}\|\widehat{\bfeta}-\bfeta_*\|
+\sqrt J M\max_j\|\widehat g_j-g_j\|_\infty
\pto0.
\end{aligned}
\]

Next, the bounds on the coefficients and basis functions yield
\[
\begin{aligned}
|\widehat c(\bfz)|
&=\left|\sum_{j=1}^J\widehat\eta_j\widehat g_j(\bfz)\right|
\leq\sum_{j=1}^J|\widehat\eta_j|\,|\widehat g_j(\bfz)|\leq A_0\|\bfz\|e^{-c_-\|\bfz\|^2/2}\sum_{j=1}^J|\widehat\eta_j|\\
&\leq A_0\sqrt J\|\widehat{\bfeta}\|\|\bfz\|e^{-c_-\|\bfz\|^2/2}\leq A_0\sqrt J M\|\bfz\|e^{-c_-\|\bfz\|^2/2}.
\end{aligned}
\]
Since
\[
\sup_{r\geq0}re^{-c_-r^2/2}=\frac1{\sqrt{ec_-}},
\qquad
\lim_{r\to\infty}re^{-c_-r^2/2}=0,
\]
we obtain
\[
\|\widehat c\|_\infty\leq B:=\frac{A_0\sqrt J M}{\sqrt{ec_-}},
\qquad
\sup_{\|\bfz\|\geq R}|\widehat c(\bfz)|
\leq A_0\sqrt J M\sup_{r\geq R}re^{-c_-r^2/2}
\longrightarrow0
\]
as $R\to\infty$. The same bounds hold for $c_*$, establishing uniform boundedness and redescending behavior.

To establish the Lipschitz bound, differentiating the basis function with respect to $\bfz$ gives
\[
\begin{aligned}
\nabla g_{\bm\Lambda,\bm\alpha}(\bfz)
=\{\bm\alpha-(\bm\alpha^\top\bfz)\bm\Lambda\bfz\}
e^{-\bfz^\top\bm\Lambda\bfz/2}.
\end{aligned}
\]
Using $\|\bm\alpha\|\leq A_0$ and $c_-I_K\preceq\bm\Lambda\preceq c_+I_K$,
\[
\begin{aligned}
\|\nabla g_{\bm\Lambda,\bm\alpha}(\bfz)\|
&\leq A_0(1+c_+\|\bfz\|^2)e^{-c_-\|\bfz\|^2/2}.
\end{aligned}
\]
Consequently,
\[
\begin{aligned}
\|\nabla\widehat c(\bfz)\|
&=\left\|\sum_{j=1}^J\widehat\eta_j\nabla\widehat g_j(\bfz)\right\|
\leq\sum_{j=1}^J|\widehat\eta_j|\|\nabla\widehat g_j(\bfz)\|\\
&\leq A_0(1+c_+\|\bfz\|^2)e^{-c_-\|\bfz\|^2/2}
\sum_{j=1}^J|\widehat\eta_j|\\
&\leq A_0\sqrt J M(1+c_+\|\bfz\|^2)e^{-c_-\|\bfz\|^2/2}\\
&\leq A_0\sqrt J M\left(1+\frac{2c_+}{ec_-}\right),
\end{aligned}
\]
where the last inequality follows from
\[
\sup_{r\geq0}e^{-c_-r^2/2}=1,
\qquad
\sup_{r\geq0}r^2e^{-c_-r^2/2}=\frac{2}{ec_-}.
\]

For any $\bfz,\mathbf w\in\mathbb R^K$, the fundamental theorem of calculus and Cauchy--Schwarz give
\[
\begin{aligned}
|\widehat c(\bfz)-\widehat c(\mathbf w)|
&=\left|\int_0^1\frac{d}{dt}
\widehat c\{\mathbf w+t(\bfz-\mathbf w)\}\,dt\right|\\
&=\left|\int_0^1
\nabla\widehat c\{\mathbf w+t(\bfz-\mathbf w)\}^\top
(\bfz-\mathbf w)\,dt\right|\\
&\leq\int_0^1
\left|\nabla\widehat c\{\mathbf w+t(\bfz-\mathbf w)\}^\top
(\bfz-\mathbf w)\right|\,dt\\
&\leq\int_0^1
\|\nabla\widehat c\{\mathbf w+t(\bfz-\mathbf w)\}\|
\|\bfz-\mathbf w\|\,dt\\
&=A_0\sqrt J M\left(1+\frac{2c_+}{ec_-}\right)
\|\bfz-\mathbf w\|.
\end{aligned}
\]
The same bound applies to \(c_*\), so both corrections are globally Lipschitz with the common constant \(L=A_0\sqrt J M(1+2c_+/(ec_-))\).

Finally, $\|\widehat c\|_\infty,\|c_*\|_\infty\leq B$ implies
$\|\widehat c-c_*\|_\infty\leq2B$. For any $t>0$, splitting the expectation gives
\[
\begin{aligned}
E\|\widehat c-c_*\|_\infty^2
&=E\left[\|\widehat c-c_*\|_\infty^2
\mathbf1\{\|\widehat c-c_*\|_\infty\leq t\}\right]+E\left[\|\widehat c-c_*\|_\infty^2
\mathbf1\{\|\widehat c-c_*\|_\infty>t\}\right]\\
&\leq t^2+4B^2\Pr\{\|\widehat c-c_*\|_\infty>t\}.
\end{aligned}
\]
Since $\|\widehat c-c_*\|_\infty\pto0$, for each fixed $t>0$,
\[
0\leq\limsup_{n\to\infty}E\|\widehat c-c_*\|_\infty^2
\leq t^2.
\]
Letting $t\downarrow0$ proves
$E\|\widehat c-c_*\|_\infty^2\to0$.
\end{proof}

\label{prf:robustness}
\begin{proof}[Proof of Proposition~\ref{prop:robustness}]
Under the conditions of Proposition~\ref{prop:sieve},
the Gaussian-sieve correction satisfies
\[
|\widehat c(\mathbf z)|
\leq C\|\mathbf z\|e^{-c_-\|\mathbf z\|^2/2}
\leq B:=\frac{C}{\sqrt{e c_-}},
\]
where $C,c_->0$ are independent of $n$.

For (i), the estimator definition gives
\[
|\widehat\tau_{\FM}-\widehat\tau_{\RCT}|
=n^{-1/2}|\widehat c(\widehat{\mathbf Z}_n)|
\leq B/\sqrt n\longrightarrow0.
\]
Thus, consistency of $\widehat\tau_{\RCT}$ implies
$\widehat\tau_{\FM}\pto\tau$.

For (ii), the condition
$\widehat{\mathbf Z}_n/\sqrt n\pto\mathbf z_*\ne\mathbf0$
implies $\|\widehat{\mathbf Z}_n\|\to\infty$
in probability. Since the derived envelope vanishes
at infinity, for any $\epsilon>0$, choose $R>0$
such that $Ct e^{-c_-t^2/2}\leq\epsilon$ for all
$t>R$. Then
\[
\Pr\{|\widehat c(\widehat{\mathbf Z}_n)|>\epsilon\}
\leq\Pr(\|\widehat{\mathbf Z}_n\|\leq R)
\longrightarrow0,
\]
so $\widehat c(\widehat{\mathbf Z}_n)\pto0$. 
Consequently,
\[
\sqrt n(\widehat\tau_{\FM}-\widehat\tau_{\RCT})
=-\widehat c(\widehat{\mathbf Z}_n)\pto0.
\]

Moreover,
\[
\begin{aligned}
E\{\widehat c(\widehat{\mathbf Z}_n)^2\}
&=E\left[
\widehat c(\widehat{\mathbf Z}_n)^2
\mathbf1\{\|\widehat{\mathbf Z}_n\|\leq R\}
\right]
+E\left[
\widehat c(\widehat{\mathbf Z}_n)^2
\mathbf1\{\|\widehat{\mathbf Z}_n\|>R\}
\right]\\
&\leq B^2\Pr(\|\widehat{\mathbf Z}_n\|\leq R)
+\epsilon^2\Pr(\|\widehat{\mathbf Z}_n\|>R)\\
&\leq B^2\Pr(\|\widehat{\mathbf Z}_n\|\leq R)
+\epsilon^2.
\end{aligned}
\]
Taking $n\to\infty$ and then $\epsilon\downarrow0$
yields $E\{\widehat c(\widehat{\mathbf Z}_n)^2\}\to0$.

Finally, expanding the squared errors and applying
Cauchy--Schwarz yields
\[
\begin{aligned}
&\quad\left|nE(\widehat\tau_{\FM}-\tau)^2
-nE(\widehat\tau_{\RCT}-\tau)^2\right|\\
&=\left|nE\left[
\left\{\widehat\tau_{\RCT}-\tau
-n^{-1/2}\widehat c(\widehat{\mathbf Z}_n)\right\}^2
\right]
-nE(\widehat\tau_{\RCT}-\tau)^2\right|\\
&=\left|nE\left[
(\widehat\tau_{\RCT}-\tau)^2
-2n^{-1/2}(\widehat\tau_{\RCT}-\tau)
\widehat c(\widehat{\mathbf Z}_n)
+n^{-1}\widehat c(\widehat{\mathbf Z}_n)^2
\right]
-nE(\widehat\tau_{\RCT}-\tau)^2\right|\\
&=\left|
-2\sqrt n E\{(\widehat\tau_{\RCT}-\tau)
\widehat c(\widehat{\mathbf Z}_n)\}
+E\{\widehat c(\widehat{\mathbf Z}_n)^2\}
\right|\\
&\leq 2\sqrt n
\left|E\{(\widehat\tau_{\RCT}-\tau)
\widehat c(\widehat{\mathbf Z}_n)\}\right|
+E\{\widehat c(\widehat{\mathbf Z}_n)^2\}\\
&\leq
2\{nE(\widehat\tau_{\RCT}-\tau)^2\}^{1/2}
\{E\widehat c(\widehat{\mathbf Z}_n)^2\}^{1/2}
+E\widehat c(\widehat{\mathbf Z}_n)^2
\longrightarrow0.
\end{aligned}
\]

\end{proof}

\section{Additional Experiments}\label{app:experiments}

\subsection{Estimator details}\label{app:estimator-details}

\paragraph{Nuisance fitting.} All estimators use the same five cross-fitting folds and Gaussian-weighted
local polynomial regression for nonparametric nuisance estimation.
Within each training fold, we select the polynomial degree and bandwidth
jointly by cross-validation. We use squared prediction error for continuous outcome
means and log loss for binary source membership. Appendix~\ref{app:impl-nuisance} contains the implementation details on
nuisance estimation for the proposed method.

\paragraph{Proposed estimator.} We calibrate the discrepancy measurements against 
$\Gg=\spanop\{1,X\}$ and consider a family of Mat\'ern
kernels indexed by $\Ss=\{1.5,2.5\}\times\{2,4\}$,
where $s=(\nu,\ell)$ specifies the smoothness parameter
and length scale, respectively. For simplicity, we consider approximation level \(j=1\) and construct the finite discrepancy classes using sections of each Mat\'ern kernel at three landmarks, \(-1.5,0,1.5\). In the orthonormal basis of each section span, we use the coefficient grid $\mathcal Z_1=0.5\mathbb Z^3\cap B_{\R^3}$.
All kernels use the RKHS radius grid
$\mathcal R_1=\{0,1,2,4,8,16,32,64,128,256\}$.

\paragraph{Ablation study.} Scalar minimax fits its correction using only the borrowing-bias score. The estimator without structural calibration sets \(\mathcal G=\{0\}\) when selecting measurement directions and computing held-out scores. The estimator without functional adaptation uses all selected scores but fits its correction for a fixed Mat\'ern class with \((\nu,\ell)=(1.5,2)\) and the radius \(\rho=1\).

\paragraph{Baseline estimators.}
Partial regression estimates the linear control-mean discrepancy by regressing residualized control outcomes on residualized source membership and its interaction with covariate $X$. It subtracts the fitted discrepancy from external outcomes before fitting the pooled control
regression. A-TMLE estimates the pooled conditional treatment contrast by linear projection and subtracts a targeted bias correction based on a linear working model for the control-mean discrepancy. Following the outcome calibration procedure of \cite{Yang2026Improving}, we subtract the fitted linear discrepancy from the external control
outcomes prior to influence-based ranking and selection. BE uses the same adjusted outcomes to compute its borrowing weights.

  \subsection{Additional results}\label{app:experiment-results}
\vfill
  \begin{figure}[H]
  \centering
  \includegraphics[width=\linewidth]{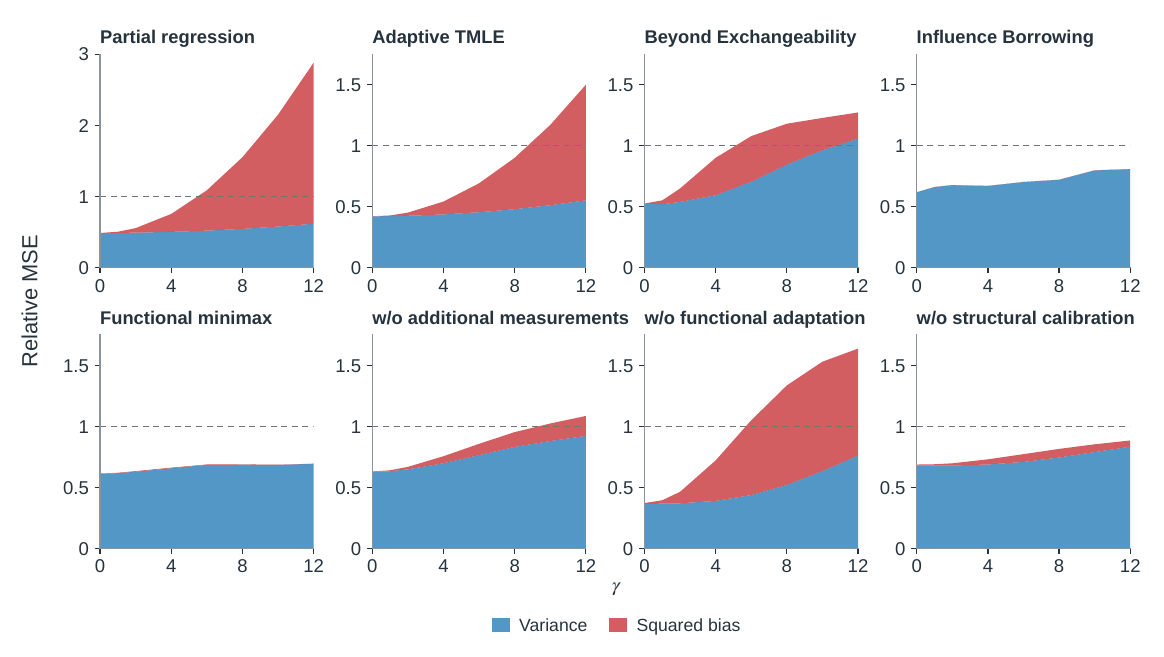}
  \caption{Bias--variance decomposition on simulations without covariate shift over 100 Monte Carlo replications. Variance and squared bias are standardized by the MSE of RCT-AIPW.}\label{fig:bias-variance}
\end{figure}
\vfill
\newpage

\begin{figure}[p]
  \centering
  \includegraphics[width=\linewidth]{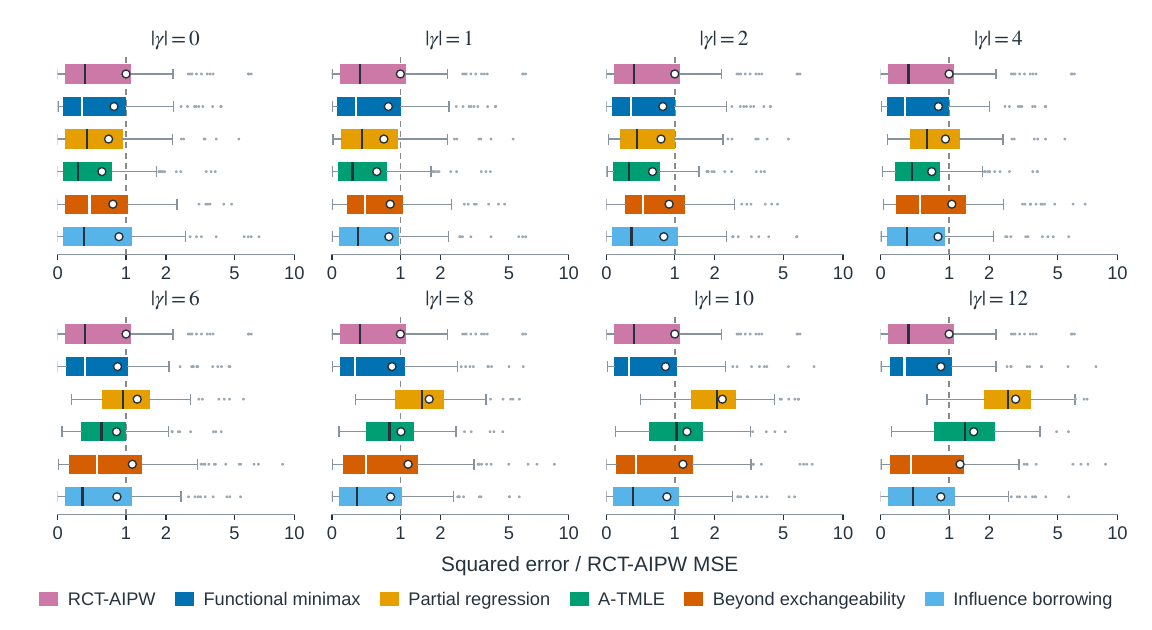}
  \caption{Estimator comparison on simulations with covariate shift over 100 Monte Carlo replications. Boxplots show squared errors divided by the MSE of the RCT-AIPW estimator, where circles mark the mean.}\label{fig:comparison-shift}
\end{figure}

\begin{figure}[p]
  \centering
  \includegraphics[width=\linewidth]{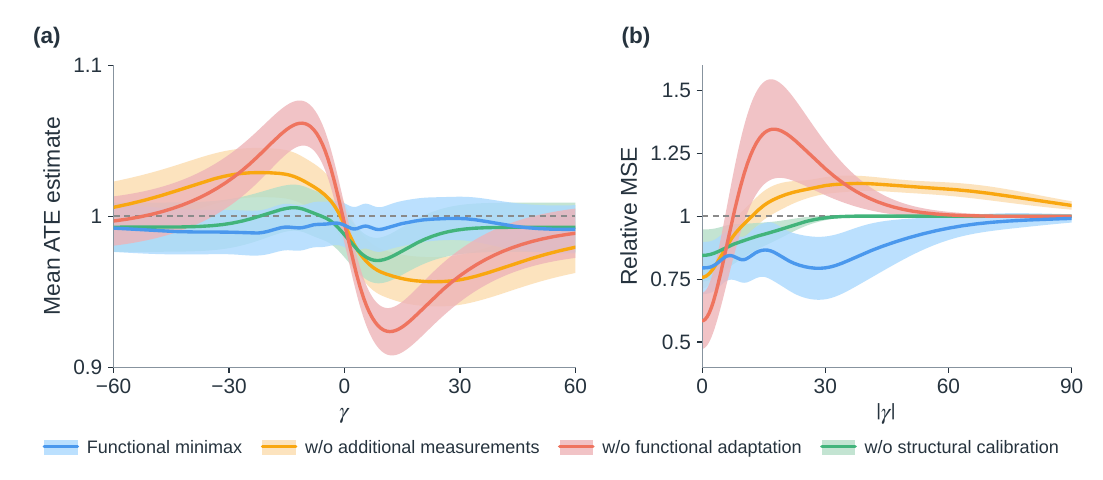}
  \caption{Ablation study on simulations with covariate shift over 200 Monte Carlo replications. (a) Mean ATE estimates, where dashed line is the true ATE. (b) MSE relative to RCT-AIPW. Bands are 95\% Monte Carlo intervals.}\label{fig:ablation-shift}
\end{figure}
\end{document}